\documentclass{amsart}
\pdfoutput=1

\usepackage{amssymb}
\usepackage{amsthm, amsfonts, amsmath}
\usepackage{bbm}
\usepackage{mathrsfs}

\usepackage{verbatim} 
\usepackage{cite}
\usepackage[normalem]{ulem}

\usepackage{pmboxdraw}
\usepackage{graphicx}
\usepackage{color} 
\usepackage[colorlinks=true, citecolor=blue, filecolor=black, linkcolor=black, urlcolor=black]{hyperref}
\usepackage{subcaption}
\usepackage{mathtools}

\allowdisplaybreaks
\usepackage{tikz}
\usetikzlibrary{arrows.meta}
\usepackage{pgfplots}
\pgfplotsset{compat=1.18}
\usepackage{enumitem}

\usepackage{xcolor}
\definecolor{roadmapAux}{RGB}{243,246,248}
\definecolor{roadmapMain}{RGB}{235,242,248}
\definecolor{roadmapStatistics}{RGB}{238,246,242}
\definecolor{roadmapFinal}{RGB}{245,240,230}

\usepackage{todonotes}

\newcommand{\RN}[1]{%
	\textup{\uppercase\expandafter{\romannumeral#1}}%
}

\def\sm{\setminus}

\def\wh{\widehat}
\def\wt{\widetilde}

\def\Re{ \mathrm{Re}}

\def\EE{\mathcal{E}}
\def\FF{\mathcal{F}}
\def\LL{\mathcal{L}}

\def\VV{\mathcal{V}}

\def\ZZ{\mathcal{Z}}

\def\AA{\mathcal{A}}
\def\BB{\mathcal{B}}
\def\SS{\mathcal{S}}
\def\UU{\mathcal{U}}

\def\C{\mathbb{C}}
\def\D{\mathbb{D}}

\def\P{\mathbf{P}}
\def\R{\mathbb{R}}

\def\A{\mathbb{A}}
\def\T{\mathbb{T}}

\def\n{\mathbf{n}}
\def\t{\mathbf{t}}

\def\k{\mathrm{k}}

\newcommand{\erfc}{\operatorname{erfc}}

\newcommand{\re}{\operatorname{Re}}
\newcommand{\im}{\operatorname{Im}}
\newcommand{\ud}{\, \mathrm{d}}
\newcommand{\interior}{\operatorname{Int}}
\newcommand{\exterior}{\operatorname{Ext}}
\newcommand{\supp}{\operatorname{supp}}

\newcommand{\ds}{\displaystyle}
\newcommand{\dist}{\operatorname{dist}}
\newcommand{\Tr}{\operatorname{Tr}}
\newcommand{\Pol}{\operatorname{Pol}}
\newcommand{\area}{\operatorname{area}}

\newcommand{\one}{\mathbbm{1}}

\newcommand{\ang}[1]{\langle#1\rangle}

\renewcommand{\det}{\operatorname{det}}

\theoremstyle{plain}
\newtheorem{thm}{Theorem}[section]

\newtheorem{cor}[thm]{Corollary}
\newtheorem{lem}[thm]{Lemma}

\newtheorem{prop}[thm]{Proposition}

\theoremstyle{remark}
\newtheorem{rem}{Remark}[section]

\theoremstyle{definition}
\newtheorem{prob}{Problem}[section]
  
\newtheoremstyle{assumption}
  {6pt}
  {6pt}
  {\normalfont}
  {}
  {}
  {.}
  {0.5em}
  {}

\theoremstyle{assumption}
\newtheorem{assum}{Assumption}

\numberwithin{equation}{section}

\begin{document}

\title[Free energy expansion for determinantal Coulomb gases]{Free energy expansion for determinantal Coulomb gases \\ with general external potentials}
\author{Sung-Soo Byun}
\address{Department of Mathematical Sciences and Research Institute of Mathematics, Seoul National University, Seoul 08826, Republic of Korea;
School of Mathematics, Korea Institute for Advanced Study, 85 Hoegi-ro, Dongdaemun-gu, Seoul 02455, Republic of Korea} 
\email{sungsoobyun@snu.ac.kr}

\author{Haakan Hedenmalm} 
\address{Department of Mathematics and Computer Sciences, St. Petersburg State University, St. Petersburg, Russia; 
Beijing Institute for Mathematical Sciences and Applications (BIMSA), Huairou District, Beijing 101408, China; 
Department of Mathematics and Statistics, University of Reading, U.~K.;
Department of Mathematics, University of Aveiro, Portugal}
\email{haakan00@gmail.com}

\author{Aron Wennman}
\address{Department of Mathematics, KU Leuven, Celestijnenlaan 200B, B-3001 Leuven, Belgium}
\email{aron.wennman@kuleuven.be}

\author{Eui Yoo}
\address{Department of Mathematical Sciences, Seoul National University, Seoul 08826, Republic of Korea}
\email{yysh0227@snu.ac.kr}

\date{\today}

\begin{abstract}  
We consider determinantal Coulomb gases in the complex plane with a general external potential $Q:\mathbb{C}\to\mathbb{R}$, whose partition function is given by
$$
\mathcal{Z}_N(Q)
:=
\int_{\mathbb{C}^N}
\prod_{1\le j<k\le N}|z_j-z_k|^2
\prod_{j=1}^N e^{-NQ(z_j)}
\frac{\mathrm{d}^2z_j}{\pi}.
$$ 
Under mild regularity and non-degeneracy assumptions on $Q$, with the associated droplet assumed to be connected, but not necessarily simply connected, we establish the free energy expansion 
$$
\log \mathcal{Z}_N(Q)
=
C_1N^2+C_2N\log N+C_3N+C_4\log N+C_5+O(N^{-1}),
\qquad N\to\infty,
$$
with all coefficients given explicitly in terms of $Q$ and its equilibrium measure.
Moreover, we show that the expansion continues to arbitrary order in powers of $1/N$. 
The first three coefficients $C_1,C_2,C_3$ coincide with the general asymptotics established by Lebl\'e and Serfaty.
The two remaining coefficients exhibit a fundamentally different feature. The coefficient $C_4$ is purely topological, determined by the Euler characteristic of the droplet and thus invariant under small perturbations of the potential, whereas $C_5$ encodes its conformal geometry, most notably through the Liouville action or the spectral determinant. In particular, our result provides a rigorous proof of the prediction of Wiegmann and Zabrodin.
\end{abstract}

\maketitle
\tableofcontents

\newpage
\section{Introduction} \label{Section_intro}

Two-dimensional Coulomb gases \cite{Fo10,Se26,BF25} form a fundamental class of interacting particle systems at the interface of probability, statistical mechanics, potential theory and complex analysis. Given an external potential $Q:\C\to\R$, the $N$-particle Coulomb gas $\boldsymbol{z}=\{z_j\}_{j=1}^N \subset \C$ at inverse temperature $\beta=2$ is defined by
\begin{equation}\label{def of Coulomb gas jpdf}
    \ud \mathbb{P}_N(\boldsymbol{z}) := \frac{1}{\ZZ_{N}(Q)}\prod_{1\le j<k\le N}|z_j-z_k|^2 \prod_{j=1}^N e^{-NQ(z_j)}\ud A(z_j),
\end{equation}  
where $\ud A = \ud^2 z / \pi$ is the area measure on the complex plane. Here, the normalising constant $\ZZ_N(Q)$
is the \textit{partition function} and we refer to $\log \ZZ_N(Q)$ as the \textit{free energy}.

The large-$N$ asymptotic expansion of the free energy is a fundamental and longstanding problem in the theory of Coulomb gases. 
Over the past three decades, successive developments \cite{JMP94,TF99,ZW06,CFTW15} have led to the prediction that the free energy admits an asymptotic expansion of the form: as $N \to \infty,$
\begin{equation} \label{free energy gen conjectural form}
    \log \mathcal{Z}_N(Q)
    =C_1N^2+C_2N\log N+C_3N+C_4\log N+C_5+O(N^{-1}). 
\end{equation} 
Here, we restrict ourselves to the regular regime, excluding anomalous singular cases. The precise regularity assumptions will be specified in  Assumption~\ref{Assumption of Q in main} below.  
We refer to \cite[Section 5.3]{BF25} and \cite[Section 9.3]{Se26} for further references and a detailed exposition of this prediction. Such a precise free energy expansion is of fundamental importance beyond the asymptotic analysis of the partition function itself. In particular, it plays a central role in the study of the law of large numbers, fluctuations and large deviations of Coulomb gases; see e.g. \cite{AHM11,AHM15,HM13,RV07,Se26}.
It also arises naturally in the study of large deviations for integrable probability models, providing a further motivation for understanding the expansion to high precision; see e.g. \cite{BCMS25}. 
 
The first three coefficients $C_1,C_2,C_3$ in \eqref{free energy gen conjectural form} have been established for general external potentials at general inverse temperature $\beta>0$ in the seminal work of Lebl\'e and Serfaty \cite{LS17} (cf.~\cite{SS15}).
We also refer to~\cite{BBNY19,AS21,Se23} for subsequent developments providing quantitative error estimates.
The nature of the remaining coefficients $C_4$ and $C_5$, however, is fundamentally different from that of $C_1,C_2,C_3$: they encode global topological and conformal geometric features of the macroscopic equilibrium configuration. 

There has recently been substantial progress towards understanding these finer terms in \eqref{free energy gen conjectural form}.
The free energy expansion through the constant order has been established for radially symmetric potentials \cite{BKS23,BKSY25,ACC26}.
Beyond radial symmetry, the first non-trivial examples were obtained in \cite{BSY25}, followed by further developments in various settings in \cite{Rou25,BCMS25,BYY26,LW26,AS26}. 
We refer to Remark~\ref{Rem_related work} for further related results.
These results for non-radially symmetric potentials, however, are restricted to particular classes of external potentials with special algebraic structures.
Consequently, the free energy expansion \eqref{free energy gen conjectural form} for a general external potential has remained largely open, leaving a substantial gap between the general predictions and the available rigorous theory.
The purpose of the present work is to close this gap by establishing the expansion \eqref{free energy gen conjectural form} for general external potentials. 

\subsection{Main results}

Let us be more precise in introducing our results. 
The macroscopic behaviour of the Coulomb gas is governed by the equilibrium measure associated with the external potential $Q$. 
It is characterised as the unique minimiser of the weighted logarithmic energy
\begin{align} \label{def of log energy}
    I_Q[\mu]
    :=\int_{\mathbb{C}^2}\log \frac{1}{|z- w|}\ud \mu(z)\ud \mu(w) + \int_\mathbb{C}Q(z) \ud \mu(z)
\end{align}
among probability measures on $\mathbb{C}$. 
We denote this minimiser by $\mu_Q$, and refer to it as the equilibrium measure.
Under suitable regularity and non-degeneracy assumptions on $Q$, the equilibrium measure $\mu_Q$ is absolutely continuous with respect to the area measure and takes the form
\begin{align} \label{eq for Frostman}
    \ud\mu_Q = \Delta Q \cdot \one_S \ud A, \qquad (\Delta := \partial \bar{\partial}=\tfrac14 (\partial_x^2+\partial_y^2)),
\end{align}
where $S\equiv S_Q= \supp \mu_Q$ is a compact subset of the complex plane, referred to as the \textit{droplet}.  

The equilibrium measure is characterised through the associated Euler--Lagrange condition. 
To formulate it, define the equilibrium potential
\begin{equation}\label{def of check Q main}
    \check{Q}(z)
    := \int_S \log |z-w|^2\,\Delta Q(w) \ud A(w)
    +\ell,
\end{equation}
where $\ell$ is the modified Robin constant, chosen so that $\check{Q}=Q$ on $S$. 
The Euler--Lagrange condition then reads
\begin{equation} 
\label{eq:EL condition}
    \check{Q}(z)
    \begin{cases}
        = Q(z), &\textup{for } z\in S,
        \smallskip 
        \\
        \le Q(z), &\textup{for } z\in\C\setminus S,
    \end{cases}
\end{equation}
quasi-everywhere; see \cite{ST97}.  

We now introduce the notation needed to state our main result. Define
\begin{equation} \label{def of sigma conformal factor main}
    \sigma:=\frac{1}{2}\log\Delta Q,
\end{equation}
on a neighbourhood of $S$, so that $e^{2\sigma}|\mathrm{d} z|^2=\Delta Q\,|\mathrm{d} z|^2$ is the conformal metric induced by the equilibrium density. We denote by $\sigma^H$ the function on $\C$ which agrees with $\sigma$ on $S$ and is harmonic and bounded on $\C\sm S$ with boundary values $\sigma|_{\partial S}$. We further write $\ud s=|\mathrm{d}z|$ for the arclength measure on $\partial S$ and $\partial_n$ for the outward normal derivative. 
The notation $\partial_n(\sigma^H)$ on $\partial S$ refers to the one-sided normal derivative taken from $\C\sm S$.
Let $\kappa$ be the signed curvature of $\partial S$, with the convention
\begin{equation} \label{eq for GB thm}
    \int_{\partial S}\kappa\,\ud s=2\pi\chi,
\end{equation} 
where $\chi\equiv\chi(S)$ is the Euler characteristic of $S$.

Next, we recall the Liouville action associated with the droplet. Let
\[
    \wh{\C}:=\C\cup\{\infty\},\qquad \D:=\{z\in\C:|z|<1\},
    \qquad
    \D^*:=\{z\in\wh{\C}:|z|>1\},
    \qquad
    \T:= \{z\in \C: |z|=1\}.
\] 
For a conformal map $\psi$ from $\D$ onto an interior Jordan domain, we define
\begin{equation}\label{def of Liouville action int}
    \SS_{\rm int}[\psi]
    := \int_{\D}\Big|\frac{\psi''(w)}{\psi'(w)}\Big|^2\ud A(w)
    +4\log|\psi'(0)|.
\end{equation}
Note that this quantity is invariant under pre-composition with conformal automorphisms of $\D$.
For a conformal map $\psi$ from $\D^*$ onto an exterior Jordan domain, normalised by $\psi(\infty)=\infty$ and $\psi'(\infty)>0,$  
we define
\begin{equation}\label{def of Liouville action}
    \SS_{\rm ext}[\psi]
    :=
    \int_{\D^*}\Big|\frac{\psi''(w)}{\psi'(w)}\Big|^2\ud A(w)
    -4\log|\psi'(\infty)|.
\end{equation}  
Suppose that the connected droplet $S$ has bounded complementary components $\Omega_1,\ldots,\Omega_d$ and an unbounded complementary component $\Omega_\infty$. We define the \emph{Liouville action} of the droplet by
\begin{equation}\label{def of Liouville action domain}
    \LL[S]
    :=
    \SS_{\rm ext}[\psi_\infty] + \sum_{j=1}^d\SS_{\rm int}[\psi_j],
\end{equation}
where $\psi_\infty:\D^* \to\Omega_\infty$ and $\psi_j:\D\to\Omega_j$ are the corresponding conformal maps. 
In what follows, we omit the subscripts and simply write $\SS$ for either $\SS_{\rm int}$ or $\SS_{\rm ext}$ whenever no confusion arises.
  
Our results apply to a general external potential $Q$ subject to the following assumptions.

\begin{assum}\label{Assumption of Q in main}
The external potential $Q:\C\to\R$ satisfies the following conditions.
\begin{enumerate}
    \item[(A1)] (Global admissibility) \label{assump_A1} $Q$ is of class $C^2$ and satisfies the growth condition
    \begin{equation*}
        \liminf_{z\to\infty}
        \frac{Q(z)}{\log|z|^2}>1.
    \end{equation*} 
    \item[(A2)] (Non-degenerate bulk) \label{assump_A2} $Q$ is real-analytic and strictly subharmonic in a neighbourhood of $S$, ensuring that the equilibrium density in \eqref{eq for Frostman} is strictly positive on the droplet.
\smallskip 
   \item[(A3)] (Non-degenerate boundary) \label{assump_A3}
The boundary $\partial S$ consists of finitely many disjoint real-analytic regular Jordan curves.
\smallskip 
\item[(A4)] (Non-degenerate exterior) \label{assump_A4}
We have $Q>\check Q$ on $\C\sm S$.
\end{enumerate}
\end{assum} 

Condition~\textup{(A1)} is standard in logarithmic potential theory, whereas \textup{(A2)}--\textup{(A4)} constitute off-criticality assumptions. We refer to Remark~\ref{Rem_conditions for Q} below for a detailed exposition on these conditions. 
 
We are now ready to state our main result. 

\begin{thm}[Free energy expansion]\label{thm: free energy exp}
Suppose that the external potential $Q$ satisfies \textup{Assumption~\ref{Assumption of Q in main}} and that the droplet $S$ is connected. Then, as $N \to \infty$, we have 
\begin{align}
\begin{split}
\label{eq: free energy exp}
    \log \ZZ_N(Q) &= -I_Q[\mu_Q] N^2 + \frac{1}{2}N \log N  + \Big(\frac{\log (2\pi)}{2} -1  -\int_\C  \sigma \ud \mu_Q \Big) N 
    \\
    &\quad + \frac{6-\chi}{12}\log N + \Big(\frac{\log (2\pi)}{2} + \chi\zeta'(-1) + \FF_0\Big) + O(N^{-1}), 
\end{split}
\end{align} 
where $\zeta$ is the Riemann zeta function and 
\begin{equation}
    \FF_0=\FF_0[Q] := \frac{1}{24}\LL[S] - \frac{1}{12\pi} \int_{\partial S} \sigma \kappa\ud s + \frac{1}{3} \int_{S}|\partial\sigma |^2  \ud A -\frac{1}{8\pi}\int_{\partial S} \sigma \partial_n (\sigma^H) \ud s - \frac{1}{16\pi}\int_{\partial S} \partial_n \sigma  \ud s.\label{def:F0}
\end{equation}
Moreover, the expansion~\eqref{eq: free energy exp} continues to all orders in powers of $1/N$. 
\end{thm}

As mentioned above, the expansion in Theorem~\ref{thm: free energy exp} up to the order $N$ was established in \cite[Corollary~1.1]{LS17}. The coefficient of the logarithmic term is purely topological, depending on the external potential only through the Euler characteristic $\chi$ of the droplet. This topological dependence was conjectured in the 1990s \cite{JMP94,TF99} based on several prototypical examples. 
  
The constant-order term has received particular attention in the physics literature. The contribution $\FF_0$ in \eqref{def:F0} was predicted in the seminal work \cite{ZW06} using conformal field theory, combining an effective-action approach with an order-by-order analysis of the Ward identities and the associated conformal anomaly of the stress--energy tensor; see also \cite{WZ06}. 
While the analysis of \cite{ZW06} provides the underlying prediction and its conformal geometric interpretation, its implementation within a rigorous mathematical framework is far from immediate. Our proof takes a fundamentally different approach: it combines and further develops recent advances in the asymptotic analysis of planar orthogonal polynomials \cite{HW21,Hed24, HW24} (see also~\cite{Hub26} for related results under finite regularity assumptions) and deformation methods for the free energy \cite{BYY26,BSY25}. For related work on the Wiegmann--Zabrodin conjecture, see also~\cite{AS26}.
 
It is worth emphasising that the expansion in integer powers of $1/N$ is a non-trivial feature of the determinantal case, since for general $\beta>0$ the free energy is expected to admit an expansion in powers of $1/\sqrt{N}$; cf. \cite{CFTW15}.
The coefficient of $N^{-1}$ may also admit a geometric interpretation and encode further information about short-distance physics, as suggested by related studies of Coulomb gases on closed surfaces~\cite{Kle14,CLW15}.  
 
\begin{rem}[Generality of the potential class] \label{Rem_conditions for Q}
Let us comment on the scope of the assumptions in
Theorem~\ref{thm: free energy exp}.
\begin{itemize}
    \item Condition~\textup{(A1)} consists of standard assumptions from logarithmic potential theory \cite{ST97} that ensure a well-posed equilibrium problem. Such assumptions are standard in the literature on determinantal Coulomb gases; see e.g.~\cite{AHM11,HW21}. 
    \smallskip
    \item Condition~\textup{(A2)} excludes degeneracies of the equilibrium density in the bulk. If $\Delta Q$ vanishes inside the droplet, the conformal factor in \eqref{def of sigma conformal factor main} becomes singular and the expansion \eqref{eq: free energy exp} is no longer expected to persist in its present form. A particular instance was studied in \cite{By25a}, where such an interior degeneracy modifies the coefficient of $\log N$. Another critical regime, in which the potential is radial and the equilibrium density vanishes along a circle in the interior of the droplet, was studied in~\cite{AL25}.
    \smallskip
    \item Condition~\textup{(A3)} imposes regularity on the boundary of the droplet. Under (A2), the classical theory of Sakai~\cite{Sa91, Sa93} guarantees that the boundary of the droplet is a finite union of real-analytic Jordan curves with at most a finite number of singularities, including double points and cusps; see also \cite{HS02,LM16,MR25}.  
    These are analogous, respectively, to the Type~II and Type~III singularities of Hermitian random matrix models in the terminology of \cite{KM00}. Near such critical configurations, different scaling laws involving Painlev\'e transcendents are expected to emerge; see \cite[Remark~2.7]{BYY26} for a related discussion.
    \smallskip
    \item Condition~\textup{(A4)} rules out additional contact between $Q$ and $\check Q$ outside the droplet, corresponding to the birth of a new component and thus to the two-dimensional analogue of a Type~I singularity, or a birth-of-a-cut transition, in Hermitian random matrix models. 
    \smallskip
    \item Finally, the connectedness assumption in Theorem~\ref{thm: free energy exp} also appears to be essential. For disconnected droplets, additional oscillatory contributions are expected at constant order, as in multi-cut one-dimensional log-gases \cite{CFWW25, CGM15, BG24}, and have also been observed for certain classes of two-dimensional Coulomb gases \cite{ACC26,By25a}; see also \cite[Remark~2.5]{BYY26}.
\end{itemize}
 
While the precise class of potentials for which the prediction is expected to hold is not made explicit in \cite{ZW06}, the discussion above shows that the degeneracies excluded by \textup{(A2)}--\textup{(A4)} can genuinely alter the structure of the free energy expansion. In this sense, Assumption~\ref{Assumption of Q in main}, together with the connectedness of the droplet, describes a natural regular regime in which \eqref{eq: free energy exp} is expected to hold in its stated form.  
\end{rem}

\begin{rem}[Hele-Shaw case]\label{rem:Hele-Shaw free energy}
An important special case arises when the equilibrium measure has constant density, or equivalently when $\Delta Q$ is constant on a neighbourhood of the droplet. We refer to such potentials as \emph{Hele-Shaw type potentials}. The constant-density structure makes these ensembles particularly amenable to asymptotic analysis. Indeed, the previously known non-radially symmetric examples in \cite{BSY25,Rou25,BYY26} belong to this class. 
In the Hele-Shaw case, the conformal factor $\sigma$ is constant and the coefficients in Theorem~\ref{thm: free energy exp} simplify considerably. In particular, all derivative terms in $\FF_0$ vanish and the Gauss--Bonnet identity \eqref{eq for GB thm} gives
\begin{equation}
\label{eq:F0 for Hele-Shaw}
    \FF_0 
    = \frac{1}{24}\LL[S] -
    \frac{\sigma\chi}{6}.
\end{equation}
\end{rem}

\begin{rem}[Related work] \label{Rem_related work} Free energy expansions and related asymptotics have also been studied for Coulomb gases in a variety of other settings. Here, we briefly mention some closely related works.

For one-dimensional log-gases, analogous free energy expansions were established considerably earlier, reflecting the availability of more developed analytic tools in the one-dimensional setting. At general inverse temperature, such expansions are known in both the one-cut and multi-cut regular regimes \cite{BG13,BG24}. In the determinantal case, precise asymptotics have also been obtained in the presence of Fisher--Hartwig singularities and hard edges \cite{Ch19,CG21,CFWW25}. Critical equilibrium measures lead to different free energy asymptotics: interior and edge singularities were studied in \cite{BI05} and \cite{DDL26}, respectively, with Painlev\'e transcendents arising in both cases.

Turning to the two-dimensional setting, Coulomb gases supported on Jordan curves or arcs have been studied in \cite{WZ22,CJ25,JW26,Joh22,CJV26,EW26}, which are closely connected with Grunsky operators and spectral determinants. Related problems for Coulomb gases confined to Jordan domains, including the effects of boundary singularities and connections with Loewner energy, have been investigated in \cite{JV26}; see also \cite{KMWY26}.  

A further direction concerns hard-wall constraints and discontinuous weights. Precise free energy expansions in the presence of hard walls, as well as large gap asymptotics, have been obtained in \cite{AFLS25,Ch24,BP26,No26a}. Closely related results include precise asymptotics for disc counting statistics and weights with jump discontinuities along circles \cite{Ch22,ACCL24}, as well as for circular root-type and jump-type singularities \cite{BC25,No26}.

Another extensively studied class of perturbations is given by fixed-strength point insertions, which arise in the study of moments of characteristic polynomials in non-Hermitian ensembles \cite{WW19,DS22,DMMS25,BDHK25}. Such asymptotics are closely connected with Gaussian multiplicative chaos \cite{BDHK25}; related developments for i.i.d. random matrices can be found in \cite{CL26}.

Finally, free energy expansions have also been studied on geometries without boundary. On compact Riemann surfaces, they arise naturally in connection with integer quantum Hall states and the Quillen metric \cite{KMMW17}, and geometric versions of the Wiegmann--Zabrodin conjecture have recently been established in this setting \cite{SY25,Bo25}. Related expansions for Coulomb systems on the surface of a cylinder are studied in \cite{SF26}.
\end{rem}

\subsection{Comparison with the Wiegmann--Zabrodin conjecture and spectral determinants}

We now explain in detail how our free energy expansion relates to the prediction in~\cite{ZW06}. 
Although the droplet is assumed in~\cite{ZW06} only to be connected, their explicit formulae for the subleading terms are developed in the simply connected setting.
We therefore begin by comparing our result with their prediction for a simply connected droplet and subsequently discuss the additional topological contributions that arise in the
multiply connected case.
 
In~\cite{ZW06}, the authors present the large-$N$ expansion in terms of a semiclassical parameter $\hbar$ as
\begin{equation}\label{eq: ZW expansion}
    \log \mathcal{Z}_N(Q) 
    = c(N) +\hbar^{-2}F_0^{\rm ZW} +\hbar^{-1}F_{1/2}^{\rm ZW} +F_1^{\rm ZW} +O(\hbar),
\end{equation}
where $N\hbar=t_0$ is kept fixed and $c(N)$ collects normalisation terms independent of the external potential. 
To compare \eqref{eq: ZW expansion} with our expansion, we specialise their parameters to the determinantal case\footnote{Unlike the convention commonly used in the random matrix literature, the parameter $\beta$ in~\cite{ZW06} corresponds to one half of the usual inverse temperature.
Thus, the determinantal case corresponds to $\beta=1$, rather than $\beta=2$.} and unit total mass: $\beta=1$, $\hbar=N^{-1}$ and $t_0=1$. 
Their external potential $W$ is then identified with $-Q$. 
We also recall that \cite{ZW06} uses the Lebesgue area measure $\ud^2z$, whereas our convention is $\ud A=\ud^2z/\pi$. 
In what follows, we translate the formulae of~\cite{ZW06} directly into our notation.

Under these identifications, $F_{1/2}^{\rm ZW}$ corresponds to the order-$N$ contribution in our expansion, whereas $F_1^{\rm ZW}$ corresponds to the potential-dependent part of the constant-order term.
Our main interest here is the latter. 
Specialising the formula immediately preceding \cite[Eq.~(5.27)]{ZW06} to the determinantal case, with the coefficient of the zero mode fixed by the explicit calculation for radially symmetric potentials in \cite[Appendix~C]{ZW06}, gives
\begin{equation}\label{eq: ZW decomposition}
    F_1^{\rm ZW} = -\frac18 I^{(0)} +\frac12 I^{(1)} +\frac1{12}\bigl(I^{(2)}-I^{(3)}\bigr).
\end{equation}

The functional $I^{(0)}$ is the zero-mode contribution.
In our notation, the form consistent with Eqs.~(5.26)--(5.28) and the radial computation in Appendix~C of~\cite{ZW06} is
\begin{equation}\label{eq: ZW I0}
    I^{(0)} = 2\int_S\Delta\sigma\,\ud A = \frac{1}{2\pi} \int_{\partial S}\partial_n\sigma\,\ud s.
\end{equation}
The functional $I^{(1)}$, introduced in~\cite[Eq.~(5.20)]{ZW06}, is a Dirichlet-energy contribution associated with the variation of the equilibrium density. 
In our notation,
\begin{equation}\label{eq: ZW I1}
    I^{(1)}
    = \frac14\int_S|\nabla \sigma|^2\,\ud A - \frac{1}{4\pi} \int_{\partial S} \sigma\,\partial_n(\sigma^H)\,\ud s.
\end{equation}
In particular, $I^{(1)}$ vanishes when the equilibrium density is constant. 
The conformal-geometric contribution is encoded in $I^{(2)}$.
For a simply connected droplet, let $ \psi $ be the normalised exterior conformal map and write $\phi=\log|\psi'|$. 
By~\cite[Eq.~(5.22)]{ZW06}, Green's formula applied to the
harmonic function $\phi$ in $\D^*$, and the normalisation of $\psi$,
we have
\begin{equation}\label{eq: ZW I2}
    I^{(2)}
     =
    -\frac{1}{2\pi} \int_{\T} \bigl(\phi\,\partial_n\phi+2\phi\bigr)\ud s = \frac12\,\SS_{\rm ext}[\psi] = \frac12\,\LL[S],
\end{equation}
where the last identity uses the simple connectivity of $S$. 
Finally, $I^{(3)}$, introduced in \cite[Eq.~(5.25)]{ZW06}, is the metric contribution associated with the Polyakov--Alvarez structure. 
In our notation,
\begin{equation}\label{eq: ZW I3}
    I^{(3)}
    = \frac12\int_S|\nabla \sigma|^2\,\ud A +
    \frac1{\pi} \int_{\partial S}\kappa\sigma\,\ud s.
\end{equation} 
Substituting \eqref{eq: ZW I0}--\eqref{eq: ZW I3} into
\eqref{eq: ZW decomposition} and using
$|\nabla\sigma|^2=4|\partial\sigma|^2$, we arrive precisely at $F_1^{\rm ZW}=\FF_0.$ Thus, for a simply connected droplet, Theorem~\ref{thm: free energy exp} agrees with the prediction in \cite{ZW06}.

\begin{rem}[Multiply connected droplets]
The multiply connected case is not explicitly developed in \cite{ZW06}. In this respect, Theorem~\ref{thm: free energy exp} provides a rigorous extension of the Wiegmann--Zabrodin prediction beyond the simply connected setting and makes the resulting topological dependence explicit. In particular, the Euler characteristic $\chi=\chi(S)$ enters through the coefficient $(6-\chi)/12$ of $\log N$ and the universal constant-order contribution $\chi\zeta'(-1)$, while the conformal-geometric contribution is described by the full Liouville action $\LL[S]$, incorporating all boundary components.
\end{rem}

\begin{rem}[Zeta-regularised spectral determinants]
\label{rem: spectral determinants}

The Liouville action admits an interpretation in terms of spectral determinants. The relevant relation is the Polyakov--Alvarez conformal anomaly formula, which describes the variation of the zeta-regularised determinant of the Laplacian under a conformal change of metric.

We first recall the case for a bounded domain. Let $D\subset\C$ be a bounded domain with smooth boundary and let $u$ be smooth on $\overline D$. We denote by $\Delta_{D,u}$ the Dirichlet Laplace--Beltrami operator associated with the conformal metric $e^{2u}|\mathrm{d}z|^2$ and write $\Delta_D:=\Delta_{D,0}$ for the Euclidean case. 
If $\{\lambda_j\}_{j\geq1}$ are the eigenvalues of $-\Delta_{D,u}$, counted with multiplicities, its spectral zeta function and zeta-regularised determinant are defined by
\begin{equation}\label{eq: spectral zeta definition}
    \zeta_{D,u}(s)
    := \sum_{j=1}^{\infty}\lambda_j^{-s},
    \qquad
    \det_\zeta(-\Delta_{D,u})
    := \exp\bigl(-\zeta_{D,u}'(0)\bigr),
\end{equation}
where the series, initially defined for $\Re \,s>1$, is understood at $s=0$ through its meromorphic continuation; see e.g. \cite[Section~2]{Dub09}.

For a planar domain with the Euclidean reference metric, the Polyakov--Alvarez formula reads
\begin{equation}\label{eq: PA bounded metric}
    -\frac12 \log\frac{\det_\zeta(-\Delta_{D,u})}{\det_\zeta(-\Delta_D)}
    = \frac{1}{24\pi}\int_D|\nabla u|^2\,\ud^2z +\frac{1}{12\pi}
    \int_{\partial D}\kappa u\,\ud s  +\frac{1}{8\pi}\int_{\partial D}\partial_nu\,\ud s;
\end{equation}
see \cite[Proposition~2.3(1)]{Dub09}.
Here $\kappa$ is the signed curvature and $\partial_n$ denotes the outward normal derivative. 
In particular, if $D$ is simply connected and $\psi:\D\to D$ is a conformal map, \cite[Proposition~2.3(2)]{Dub09} gives
\begin{equation}\label{eq: PA interior Liouville}
\begin{split}
    -\frac12 \log\frac{\det_\zeta(-\Delta_D)}{\det_\zeta(-\Delta_\D)}
    &=
    \frac{1}{12\pi}
    \bigg( \frac12\int_\D|\nabla\log|\psi'||^2\,\ud^2w +\int_{\partial\D}\log|\psi'| \ud s \bigg) 
    =\frac1{24}\SS_{\rm int}[\psi].
\end{split}
\end{equation}
Thus, for bounded simply connected domains, the Liouville action is precisely a relative zeta-regularised determinant of Dirichlet Laplacians.

For exterior domains, the situation is more subtle, as the Laplacian has continuous spectrum and the usual spectral zeta function~\eqref{eq: spectral zeta definition} is no longer directly available.
Although a suitable regularised determinant can be defined in this setting \cite[Section~2, Definition~2.3]{HZ99}, the corresponding exterior analogue of the Polyakov--Alvarez formula, proposed in~\cite[Section~4.1, Eqs.~(4.11)--(4.13)]{ZW06}, has, to our knowledge, not been established with the normalisation required here.
We therefore use it only as a formal spectral interpretation. 

More precisely, let $\Omega$ be an exterior Jordan domain and let $\psi:\D^*\to \Omega$ be the normalised exterior conformal map. 
For a
sufficiently regular $u$ bounded at infinity, as an analogue of \eqref{eq: PA bounded metric} and \eqref{eq: PA interior Liouville}, we formally write
\begin{equation}\label{eq: PA exterior formal}
\begin{split}
    -\frac12 \log\frac{\det_\zeta(-\Delta_{\Omega,u})}{\det_\zeta(-\Delta_{\D^*})}
    &= \frac1{24}\SS_{\rm ext}[\psi] +\frac{1}{24\pi}\int_\Omega|\nabla u|^2\,\ud^2z -\frac{1}{12\pi}\int_{\partial \Omega}\kappa u\,\ud s -\frac{1}{8\pi}\int_{\partial \Omega}\partial_nu\,\ud s.
\end{split}
\end{equation}
In \eqref{eq: PA exterior formal}, $\det_\zeta$ is merely notation for a suitably regularised exterior determinant; we do not assert that this normalisation agrees with the determinant constructed in~\cite{HZ99}.

We now apply these identities to $\C\sm S=\Omega_1\cup\cdots\cup\Omega_d\cup\Omega_\infty.$ 
Applying \eqref{eq: PA bounded metric} and \eqref{eq: PA interior Liouville} to the bounded complementary components and \eqref{eq: PA exterior formal} to $\Omega_\infty$, we obtain
\begin{equation*}
    -\frac12 
    \bigg(\sum_{k=1}^{d}\log \frac{\det_\zeta(-\Delta_{\Omega_k,\sigma^H})}{\det_\zeta(-\Delta_\D)}
         + \log \frac{\det_\zeta(-\Delta_{\Omega_\infty,\sigma^H})} {\det_\zeta(-\Delta_{\D^*})} \bigg)
    =\frac1{24}\LL[S]
    +\frac{1}{24\pi}
        \int_{\C\sm S}|\nabla\sigma^H|^2\,\ud^2z
    -\frac{1}{12\pi}
        \int_{\partial S}\kappa\sigma\,\ud s.
\end{equation*}
Then, by Green's formula, we have
\begin{equation} 
\label{eq:F0 spectral det}
\begin{split}
    \FF_0
    &=-\frac12
    \bigg(
        \sum_{k=1}^{d} \log\frac{\det_\zeta(-\Delta_{\Omega_k,\sigma^H})}{\det_\zeta(-\Delta_\D)}
        + \log \frac{\det_\zeta(-\Delta_{\Omega_\infty,\sigma^H})}{\det_\zeta(-\Delta_{\D^*})}
    \bigg) 
    +\frac{1}{12\pi} \int_\C|\nabla\sigma^H|^2\,\ud^2z
    -\frac{1}{16\pi} \int_{\partial S}\partial_n\sigma\,\ud s.
\end{split}
\end{equation} 
In this form, the term $\FF_0$ naturally combines spectral data of the complementary domains with the Dirichlet energy of the harmonic extension $\sigma^H$ and a local boundary contribution.  
\end{rem}

In the course of proving our main result, we also obtain several results of independent interest, notably a uniform asymptotic expansion of the one-point density (Theorem~\ref{thm:global one-point function}) and an explicit asymptotic expansion of linear statistics (Corollary~\ref{Cor_linear stat explicit}).
An overview of the proof strategy and how these results enter the main argument is given in Subsection~\ref{subsec:outline}.

The rest of the paper is organised as follows.
In Section~\ref{sec:preliminaries}, we collect the necessary preliminaries and establish several conformal geometric identities.
Section~\ref{sec:density expansion} forms the core of the paper: we introduce the main ingredients, state the intermediate results, and combine them to prove Theorem~\ref{thm: free energy exp} for simply connected droplets.
The proofs of these intermediate results are given in Section~\ref{sec:density proof}; see also Figure~\ref{fig:proof-roadmap} for a schematic overview of their dependencies and proof structure.
Throughout these sections, we restrict our attention to simply connected droplets.
Finally, Section~\ref{sec:main multiply} extends the analysis to multiply connected droplets.

\medskip 

\noindent \textbf{Acknowledgements} SSB and EY were supported by the National Research Foundation of Korea Grants (RS-2025-00516909, RS-2026-25607520 and RS-2026-25518141). HH was supported by the Ministry of Science and Higher Education of the Russian Federation under agreement 075-15-2025-013, as well as the hospitality of BIMSA. AW was supported by Odysseus Grant G0DDD23N from Research Foundation Flanders (FWO). 

\medskip 

\noindent \textbf{AI use disclosure} The authors declare that generative AI (GPT-6 Astra) tools were used solely for proofreading, language polishing, and editorial revision of the manuscript. All mathematical arguments and proofs were independently developed and written by the authors.

\section{Preliminaries}
\label{sec:preliminaries}

In this section, we review the necessary background on the obstacle problem, planar orthogonal polynomials and conformal geometry. We also derive several Taylor expansions near the boundary of the droplet that will be needed in the analysis of the moving front equations.

For simplicity of presentation, we work throughout with the unbounded complementary component of a connected droplet; in particular, the simply connected case is covered directly by this setting. The corresponding modifications for the bounded complementary components of a multiply connected droplet will be discussed in Section~\ref{sec:main multiply}.

\subsection{Conformal geometric preliminaries}
\label{subsec: conformal}

Given a Jordan curve $\Gamma$, we denote by $\interior\Gamma$ and $\exterior\Gamma$ the bounded and unbounded components of $\C\sm\Gamma$, respectively.
Let $\psi: \D^* \to \exterior \Gamma$ be a conformal map onto a simply connected exterior domain $\Omega$, normalised by $\psi(\infty)=\infty$ and $\psi'(\infty)>0$. Denote by $\phi=\psi^{-1}$ its inverse.
The outward unit normal and positively oriented unit tangent vectors along $\Gamma$ are given by
\begin{equation} \label{def of unit normal}
    \n(z) = \frac{\phi(z)\overline{\phi'(z)}}{|\phi'(z)|}, \qquad \t (z) = i\n(z)=i\frac{\phi(z)\overline{\phi'(z)}}{|\phi'(z)|}.
\end{equation}
Accordingly, the normal and tangential derivatives along $\Gamma$ are given by
\begin{equation} \label{def of partial n s}
    \partial_n = \n \partial +\bar{\n}\bar{\partial}, 
    \qquad \partial_s= \t \partial + \bar{\t}\bar{\partial} = i(\n\partial  - \bar{\n}\bar{\partial}),
\end{equation}
respectively.
The signed curvature $\kappa$ of $\Gamma$ is given by
\begin{equation} \label{def of kappa curvature}
    \kappa(z) = -i \partial_s \log \n(z)= |\phi'(z)| \Big(1-\re \frac{\phi(z)\phi''(z)}{\phi'(z)^2}\Big).
\end{equation}
We further denote by $N_\phi$ and $\{\phi,z\}$ the pre-Schwarzian and Schwarzian derivatives of $\phi$, defined by
\begin{equation}
\label{def of (pre) Schwarzian}
    N_\phi := (\log \phi')'= \frac{\phi''}{\phi'}, \qquad \{\phi,z\} := N_\phi' -\frac{1}{2}N_\phi^2 = \frac{\phi'''}{\phi'}-\frac{3}{2}\frac{\phi''^2}{\phi'^2},
\end{equation}
respectively. 

For $C^2$-smooth real-valued functions $f$ and $g$, we shall frequently use Green's identities  
\begin{equation}
    \int_{\interior \Gamma} f\Delta g \ud A = \frac{1}{4\pi} \int_\Gamma f \partial_n g \ud s -\int_{\interior\Gamma} \re (\partial f \cdot \bar{\partial} g) \ud A,
\end{equation}
and
\begin{equation} \label{eq: Green second identity}
    \int_{\interior \Gamma} (f\Delta g - g\Delta f)\ud A =\frac{1}{4\pi}\int_\Gamma (f\partial_n g-g\partial_nf) \ud s.
\end{equation}

Assume that $\Gamma$ is real-analytic and regular, and let $\{\psi_t\}_{t\in(-\epsilon,\epsilon)}$ be a smooth family of normalised exterior conformal maps with $\psi_0=\psi$. The normal velocity of the induced deformation of $\Gamma$ is defined by  
\begin{equation}
\label{def of normal velocity}
    v_n(z) = \partial_t\psi_t(\phi(z))\Big|_{t=0} \cdot \n(z), \quad z\in \Gamma.
\end{equation}
Thus, the infinitesimal deformation is determined, up to reparametrisation of the boundary, by the scalar normal velocity $v_n$. Conversely, any real-analytic function $v_n$ on $\Gamma$ can be realised locally as the normal velocity of such a deformation.

In view of the deformation approach to the free energy (see Subsection~\ref{subsec:outline} for details), a key ingredient in our analysis is the variational formula for the Liouville action $\SS$ in \eqref{def of Liouville action}. 
For a deformation with normal velocity $v$, it reads 
\begin{equation}
    \label{eq:Liouville variational}
    D_v \SS[\psi] :=\frac{\ud }{\ud t}\SS[\psi_t]\Big|_{t=0} 
    = \frac{2}{\pi}\int_\Gamma \Bigl(\re (\n^2(z) \{\phi,z\}) - \kappa(z)^2\Bigr) v(z) \ud s(z); 
\end{equation}
see~\cite[Proposition 3.1]{BYY26} for a proof. 

We note that the Liouville action considered here may be viewed as a one-sided counterpart of the universal Liouville action in Teichm\"uller theory \cite{TT03,TT06,MP26b}, which is closely related to the loop Loewner energy in random conformal geometry \cite{Wa19b,Wa19c}.
Notably, Loewner energy also arises in the constant-order terms of partition-function asymptotics for Coulomb gases supported on Jordan curves or confined to Jordan domains \cite{CJ25,Joh22,JV26,JW26,CJV26}.
Related variational formulas appear in several other contexts; see e.g.~\cite{GV06,SW24,MP26b}.

\subsection{Obstacle problem and Taylor expansion of functions near the boundary}
\label{subsec:obstacle and Taylor}

In this subsection, we examine the assumptions on the external potential $Q$ in Assumption~\ref{Assumption of Q in main} from the perspective of logarithmic potential theory. We begin by recalling some basic notions and results, following primarily \cite{HM13}; see also \cite[Section~2]{HW21}. We then derive several Taylor expansions near the boundary of the droplet that will be needed for the asymptotic analysis of the one-point density in Section~\ref{sec:density expansion}.

We begin by introducing the notion of $\tau$-admissibility.
For $\tau>0$, an external potential $Q:\C\to\R$ is said to be \emph{$\tau$-admissible} if it is of class $C^2$ and satisfies the growth condition
\begin{equation}
\label{def of growth cond}
    \liminf_{z\to\infty}\frac{Q(z)}{\log |z|^2} >\tau.
\end{equation}
Thus, Condition~\textup{(A1)} in Assumption~\ref{Assumption of Q in main} is precisely the $1$-admissibility of $Q$.

Given a $\tau$-admissible external potential $Q$, we define the $\tau$-droplet $S_\tau$ as the droplet associated with the rescaled potential $\tau^{-1}Q$. Equivalently, $S_\tau$ is the support of the minimiser of the weighted logarithmic energy $I_Q[\mu]$ in \eqref{def of log energy} over positive measures $\mu$ of total mass $\tau$. Thus, $\tau$ represents the total charge of the equilibrium measure. As $\tau$ increases, the droplets $S_\tau$ form an increasing family, whose boundaries evolve according to the associated weighted Laplacian growth. 
We say that a $\tau$-admissible potential $Q$ is \emph{off-critical} if Conditions~\textup{(A2)}--\textup{(A4)} in Assumption~\ref{Assumption of Q in main} hold with $S$ replaced by $S_\tau$ and $\check{Q}$ replaced by $\check{Q}_\tau$.

An alternative and often more effective approach to studying equilibrium measures is through the associated obstacle problem.
For $\tau>0$, let $\operatorname{SH}_\tau(\C)$ denote the class of subharmonic functions $q$ on $\C$ satisfying the growth condition 
\begin{equation}
\label{def of SH tau}
    q(z)\le\tau\log|z|^2+O(1),\qquad z\to\infty.
\end{equation}
Given a $\tau$-admissible external potential $Q$, the solution to the associated obstacle problem is defined by 
\begin{equation}
\label{def of obstacle problem}
    \check{Q}_\tau(z)
    :=\sup\Bigl\{q(z):
    q\in\operatorname{SH}_\tau(\C),\;
    q\le Q\text{ on }\C\Bigr\}.
\end{equation}
It is well known that $\check Q_\tau$ is of class $C^{1,1}$, is harmonic on the non-coincidence set $\{\check Q_\tau<Q\}$, and satisfies
\[
    \check{Q}_\tau(z) = \tau\log |z|^2 + O(1), \qquad z\to \infty.
\]
Moreover, $\check Q_\tau$ coincides with the equilibrium potential associated with $Q$ and total mass $\tau$. In particular, under the regularity assumptions above, it admits the representation
\begin{equation}
\label{def of EL condition}
    \check{Q}_\tau(z) = \int_{S_\tau} \log |z-w|^2 \Delta Q(w) \ud A(w) +\ell_\tau \begin{cases}
        = Q(z), &\text{for } z\in S_\tau, \smallskip\\
        \le Q(z), &\text{for }z\in \C\sm S_\tau,
    \end{cases}
\end{equation}
with the equality understood quasi-everywhere.
Finally, Condition~\textup{(A4)} in Assumption~\ref{Assumption of Q in main}, with $S$ and $\check Q$ replaced by $S_\tau$ and $\check Q_\tau$, respectively, ensures that the coincidence set $\{\check Q_\tau=Q\}$ is precisely the droplet $S_\tau$.

Assume that $Q$ is a $\tau$-admissible off-critical external potential with connected $\tau$-droplet $S_\tau$.
Let $\Omega$ denote the unbounded complementary component of $S_\tau$, and let $\Gamma=\partial\Omega$ be the outer boundary of the droplet.
We write $\psi_\tau:\D^*\to\Omega$ for the normalised exterior conformal map and $\phi_\tau=\psi_\tau^{-1}$ for its inverse.
For a continuous function $f$ on $\Gamma$, let $\P_\tau f$ denote its Poisson extension to $\Omega$, which is harmonic in $\Omega$ and bounded at infinity.

We introduce the function
\begin{equation}\label{def of breve Q}
    \breve Q_\tau(z)
    :=
    \P_\tau Q(z)+2\tau\log|\phi_\tau(z)|,
    \qquad z\in\Omega.
\end{equation}
By construction, $\breve Q_\tau=Q$ on $\Gamma$, and $\breve Q_\tau$ extends harmonically across $\Gamma$ to a neighbourhood of the boundary.
Moreover, by the Euler--Lagrange characterisation, $\breve Q_\tau=\check Q_\tau$ on $\overline\Omega$.
Since $Q-\breve Q_\tau$ vanishes quadratically along $\Gamma$, the off-criticality assumptions ensure the existence of a unique real-analytic function $V_\tau$ in a neighbourhood of $\Gamma$ satisfying
\begin{equation}\label{def of Vtau}
    V_\tau^2=Q-\breve Q_\tau,
\end{equation}
with $V_\tau>0$ on the exterior side of $\Gamma$.

\begin{rem}
The Taylor expansion of $V=V_\tau$ near the droplet boundary plays a central role in the asymptotic analysis of determinantal Coulomb gases.
For instance, its importance was recognised in \cite{LR16}, where the quadratic vanishing of $Q-\breve{Q}$ was related to the universal error function behaviour at the edge, and higher-order density asymptotics were obtained for the elliptic Ginibre ensemble.
This was subsequently developed into a general framework for edge universality and higher-order asymptotics of planar orthogonal polynomials and the one-point density \cite{HW21,HW20,Hed24,HW24}. 
In particular, the Taylor coefficients of $V$ enter the division problems arising in the iterative construction. Recent applications to higher-order edge density asymptotics can be found in \cite{Ch26,Am25}.

The connection with free energy expansions was developed in \cite{BSY25,BYY26}, where precise orthogonal-polynomial asymptotics were combined with deformation methods. In particular, \cite{BYY26} obtained the subleading $1/N$ correction for Hele-Shaw potentials by exploiting the Taylor expansion of $V$ in the first step of the iterative scheme.
\end{rem}

For the remainder of this subsection, we suppress the dependence on $\tau$. Fix $z_0\in\Gamma$ and let $\gamma(s)$ be a counter-clockwise arclength parametrisation of $\Gamma$ with $\gamma(0)=z_0$.
We then introduce local coordinates near $z_0$ given by
\[
    z=\gamma(s)+x\n(\gamma(s)),
\]
where $s$ and $x$ vary in sufficiently small neighbourhoods of $0$. 

\begin{lem} Let $V$ be given by \eqref{def of Vtau}. Then as $(s,x)\to(0,0)$, we have 
\begin{align}
\label{eq:Taylor V prelim}
    V(\gamma(s) + x\n(\gamma(s))) = \sqrt{2\Delta Q(z_0)} x+ \frac{\partial_n\Delta Q(z_0)- \kappa(z_0)\Delta Q(z_0)}{3\sqrt{2\Delta Q(z_0)}}x^2+\frac{\partial_s \Delta Q(z_0)}{\sqrt{2\Delta Q(z_0)}}sx+O ((s^2+x^2)^{3/2}).
\end{align}
\end{lem}

\begin{proof}

The argument is similar to that of \cite[Lemma~2.1]{AKMW20}, but we work directly in boundary normal coordinates.

Let $R=V^2=Q-\breve Q$. Since $\breve Q$ is harmonic near $\Gamma$, and $Q$ and $\breve Q$ agree to first order on $\Gamma$, we have
$$
\Delta R=\Delta Q,
\qquad
R=\partial_nR=0 \quad \text{on }\Gamma.
$$
Thus we have 
$$
R(\gamma(s)+x\n(\gamma(s)))
=x^2\bigl(R_1+R_2s+R_3x+O(s^2+x^2)\bigr),
$$
where $R_1,R_2,R_3$ are constants depending on $z_0$.

Since
\[
    \partial_s(\gamma(s)+x\n(\gamma(s)))
    =(1+x\kappa(\gamma(s)))\t(s),
\]
the normalised Laplacian in these coordinates is
$$
    4\Delta= \partial_x^2 +\frac{1}{(1+x\kappa(\gamma(s)))^2}\partial_s^2 +\frac{\kappa(\gamma(s))}{1+x\kappa(\gamma(s))}
    \partial_x
    -\frac{x(\partial_s\kappa)(\gamma(s))}{(1+x\kappa(\gamma(s)))^3}\partial_s.
$$ 
Applying this operator, we have 
\begin{align*}
    4\Delta R
    &= 2R_1 + 2R_2s + (2R_1\kappa(z_0) + 6R_3)x  + O(s^2+x^2). 
\end{align*} 
Comparing with the Taylor expansion of $4\Delta Q$ yields 
\begin{equation*}
    R_1 = 2\Delta Q(z_0), \quad R_2 = 2\partial_s \Delta Q(z_0), \quad R_3 = \frac{2}{3}(\partial_n\Delta Q(z_0) - \kappa(z_0)\Delta Q(z_0)).
\end{equation*}
Since $R_1>0$, taking the square root gives
$$
V(\gamma(s)+x\n(\gamma(s)))
=x\Big(
\sqrt{R_1}
+\frac{R_2s+R_3x}{2\sqrt{R_1}}
+O(s^2+x^2)
\Big),
$$
which gives \eqref{eq:Taylor V prelim}.
\end{proof}

We also use the local parametrisation
\[
    (X,Y)\mapsto z_0+X\n(z_0)+Y\t(z_0),
\]
where $(X,Y)$ ranges over a neighbourhood of $(0,0)$.
The following Taylor expansions will be used in later sections. 

\begin{lem}[Taylor expansion of $V$]
\label{lem:Taylor V}
In the coordinates $z=z_0+X\n(z_0)+Y\t(z_0)$, we have, as $(X,Y)\to(0,0)$,
\begin{equation}
\label{eq:Taylor V general}
    \frac{V(z)}{\sqrt{2\Delta Q(z_0)}} = X  -\kappa(z_0)\Big(\frac{X^2}{6}-\frac{Y^2}{2}\Big)+ \frac{\partial_n\Delta Q(z_0)}{6\Delta Q(z_0)}X^2 +\frac{\partial_s\Delta Q(z_0)}{2\Delta Q(z_0)}XY + O((X^2+Y^2)^{3/2}).
\end{equation}
If $\Delta Q\equiv 1$ in a neighbourhood of $\Gamma$, then 
\begin{equation}
\label{eq:Taylor V Hele-Shaw}
    \frac{V(z)}{\sqrt{2}} =
    X -\kappa(z_0)\Big(\frac{X^2}{6}-\frac{Y^2}{2}\Big)
    +\kappa(z_0)^2\Big(\frac{1}{9}X^3 -\frac{2}{3}XY^2\Big)
    -\partial_s\kappa(z_0)\Big(\frac{X^2Y}{6}-\frac{Y^3}{6}\Big)
    +O((X^2+Y^2)^2).
\end{equation}
\end{lem}

\begin{proof}
Using $\partial_s\n=\kappa\t$ and $\partial_s\t=-\kappa\n$, we obtain the change of coordinates between $z=\gamma(s)+x\n(\gamma(s))$ and $z=z_0+X\n(z_0)+Y\t(z_0)$,
\[
    s = Y- \kappa(z_0) XY + O((X^2+Y^2)^{3/2}), \qquad  x = X+\frac{\kappa(z_0)}{2}Y^2+O((X^2+Y^2)^{3/2}).
\]
Substituting these expressions into \eqref{eq:Taylor V prelim} yields \eqref{eq:Taylor V general}.

When $\Delta Q\equiv 1$ near $\Gamma$, \eqref{eq:Taylor V Hele-Shaw} follows from the signed square-root expansion in \cite[Eq.~(5.14)]{BYY26}, written in the coordinates $z-z_0=\n(z_0)(X+iY)$.
See also \cite[Eq.~(39)]{LR16} for the corresponding expansion of $V^2$.
\end{proof}

Finally, we record the Taylor expansions of $\log|\phi|$ and $|\phi'|$ near the boundary. Related computations can be found in \cite[Appendix C]{LR16}.

\begin{lem}[Taylor expansions of $\log |\phi|$ and $|\phi'|$]\label{lem:Taylor conformal}
In the coordinates $z=z_0+X\n(z_0)+Y\t(z_0)$, we have, as $(X,Y)\to(0,0)$,
\begin{align}
\label{eq:Taylor log phi}
\begin{split}
    \log |\phi(z)|&=
    |\phi'(z_0)|X -\frac{1}{2}|\phi'(z_0)|\kappa(z_0)(X^2-Y^2) +\partial_s|\phi'|(z_0)XY\\
    &\quad +
    \frac{|\phi'(z_0)|}{6}
    \re \bigg(\n^2\Big(\frac{\phi'''}{\phi'}-3 \frac{\phi''}{\phi} + 2\frac{\phi'^2}{\phi^2}\Big)\bigg)(z_0)(X^3-3XY^2)\\
    &\quad +\frac{|\phi'(z_0)|}{6}
    \im \bigg(\n^2\Big(\frac{\phi'''}{\phi'}-3 \frac{\phi''}{\phi} + 2\frac{\phi'^2}{\phi^2}\Big)\bigg)(z_0)(Y^3-3X^2Y) 
    +O((X^2+Y^2)^2).
\end{split}
\end{align}
Moreover, 
\begin{align}
\label{eq:Taylor phi'}
\begin{split}
    |\phi'(z)| 
    &=  |\phi'(z_0)| + |\phi'(z_0)|(|\phi'(z_0)|-\kappa(z_0))X+\partial_s|\phi'|(z_0)Y\\
    &\quad +\frac{|\phi'(z_0)|}{2}\re \bigg(\n^2\Big(\frac{\phi'''}{\phi'}-\frac{1}{2}\frac{\phi''^2}{\phi'^2}\Big)\bigg)(z_0)(X^2-Y^2) 
    -|\phi'(z_0)|\im \bigg(\n^2\Big(\frac{\phi'''}{\phi'}-\frac{1}{2}\frac{\phi''^2}{\phi'^2}\Big)\bigg)(z_0)XY\\
    &\quad+ \frac{1}{4}\frac{|\phi''(z_0)|^2}{|\phi'(z_0)|}(X^2+Y^2) +O((X^2+Y^2)^{3/2}).
\end{split}
\end{align}
\end{lem}

\begin{proof}
Recall from \eqref{def of unit normal}, \eqref{def of partial n s} and \eqref{def of kappa curvature} that, on $\Gamma$,
\[
    \n=\frac{\phi\overline{\phi'}}{|\phi'|},
    \qquad
    \t=i\n,
    \qquad
    \partial_s=i(\n\partial-\bar{\n}\bar{\partial}),
\]
and we have 
\begin{equation*}
    \kappa(z)=-i\partial_s\log \n (z)= |\phi'(z)|\Big(1-\re \frac{\phi(z)\phi''(z)}{\phi'(z)^2}\Big),\qquad 
    -\partial_s\log |\phi'|(z)
    =|\phi'(z)|\im \frac{\phi(z)\phi''(z)}{\phi'(z)^2}.
\end{equation*}
In the derivative identities below, all quantities are evaluated at $z_0$, and we suppress this argument. 

Choosing a local holomorphic branch of $\log\phi$, we obtain
$$
\n\partial\log\phi =|\phi'|, \qquad  \n^2\partial^2\log\phi =|\phi'|^2\Big(\frac{\phi\phi''}{\phi'^2}-1\Big)
    =-|\phi'|\kappa-i\partial_s|\phi'|
$$
and 
$$
\n^3\partial^3\log\phi
   =|\phi'|\n^2\Big(
        \frac{\phi'''}{\phi'}
        -3\frac{\phi''}{\phi}
        +2\frac{\phi'^2}{\phi^2} \Big). 
$$  
Since $|\phi(z_0)|=1$ and
$z-z_0=\n(z_0)(X+iY)$, the holomorphic Taylor expansion gives
\[
    \log|\phi(z)|
    =
    \re\bigg(
        \sum_{j=1}^3
        \frac{(X+iY)^j}{j!}
        \n(z_0)^j(\partial^j\log\phi)(z_0)
    \bigg)
    +O((X^2+Y^2)^2).
\]
Substituting the preceding identities yields
\eqref{eq:Taylor log phi}.

The second expansion \eqref{eq:Taylor phi'} follows also from similar computations.  
\end{proof}

\subsection{Determinantal structure and auxiliary estimates}\label{subsec:determinantal}

We first recall the determinantal structure of the ensemble \eqref{def of Coulomb gas jpdf} in terms of planar orthogonal polynomials and introduce notation for its correlation kernel and one-point function; see e.g. \cite{AHM11,HW21,AKM19,BF25}. We then collect the one-point estimates and localisation lemma needed in the subsequent analysis.

Let $\Pol_M$ denote the space of all polynomials of degree less than $M$.
Given a $\tau$-admissible external potential $Q$, where $\tau=M/N$, let $\mathrm{K}_{M,N}(z,w)$ denote the polynomial Bergman kernel of $\Pol_M$ associated with the weight $e^{-NQ}\ud A$. In other words, $\mathrm{K}_{M,N}$ is the reproducing kernel of $\Pol_M$ equipped with the inner product
\begin{equation}\label{eq:Pol inner product}
    \langle f,g\rangle_{NQ}= \int_\C f(z)\overline{g(z)}e^{-NQ(z)}\ud A(z).
\end{equation}
The monic orthogonal polynomials $\{P_{j,N}\}_{j=0}^{M-1}$ are characterised by
\begin{equation}
\label{def of monic OPs}
    \int_\C P_{j,N}(z) \overline{P_{k,N}(z)}e^{-NQ(z)}\ud A(z) = h_{j,N}\delta_{j,k}, \quad j,k=0,\ldots,M-1,
\end{equation}
where $P_{j,N}$ is a monic polynomial of degree $j$. We refer to $h_{j,N}=\|P_{j,N}\|^2_{NQ}$ as the squared norm of $P_{j,N}$. It then follows from the orthogonality of the polynomials that
\begin{equation}\label{eq:reproducing kernel}
    \mathrm{K}_{M,N}(z,w) = \sum_{j=0}^{M-1} \frac{P_{j,N}(z)\overline{P_{j,N}(w)}}{h_{j,N}}.
\end{equation}

For generality, we extend the definition \eqref{def of Coulomb gas jpdf} to the $M$-point joint probability density
\begin{equation}
\label{def of Coulomb gas jpdf MN}
    \ud \mathbb{P}_{M,N}(z):= \frac{1}{\ZZ_{M,N}(Q)} \prod_{1\le j<k\le M} |z_j-z_k|^2 \prod_{j=1}^M e^{-NQ(z_j)}\ud A(z_j),
\end{equation}
where $\ZZ_{M,N}(Q)$ is the normalising constant, which is finite whenever
$Q$ is $\tau$-admissible with $\tau=M/N$.
Furthermore, the normalised one-point density associated with \eqref{def of Coulomb gas jpdf MN} is given by
\begin{align} \label{def of rho MN}
    \rho_{M,N}(z)\ud A(z) := \frac{M}{N}\int_{\C^{M-1}} \ud\mathbb{P}_{M,N}(z,z_2,\ldots, z_M) = \frac{1}{N} \mathrm{K}_{M,N}(z,z) e^{-NQ(z)}\ud A(z).
\end{align}
In particular, $\rho_{M,N}$ is nonnegative on $\C$ and has total mass $\tau=M/N$. When $M=N$, we use the abbreviations $\mathrm{K}_N= \mathrm{K}_{N,N}$ and $\rho_{N}=\rho_{N,N}$.

Let $\tau=M/N$, and let $Q$ be a $\tau$-admissible off-critical external potential with $\tau$-droplet $S_\tau$. Standard weighted Bergman kernel estimates, based on local $L^2$-bounds and the maximum principle for weighted polynomials, yield
\begin{equation}
\label{eq:density bound}
    \rho_{M,N}(z)
    \le Ce^{-N(Q-\check{Q}_\tau)(z)},
    \qquad z\in\C,
\end{equation}
where $C>0$ depends only on $Q$ and $\tau$; see e.g. \cite[Section 3.5]{AHM10}, \cite[Lemma 4.1]{AHM15} and \cite[Section 3.4]{AKM19}.

The finite-$N$ analogue of the equilibrium potential is defined by
\begin{equation}
\label{def of N equilibrium potential}
    \UU_{M,N}(z) := \int_\C \log |z-w|^2 \rho_{M,N}(w)\ud A(w),
\end{equation}
which plays an important role in our subsequent asymptotic analysis.
As $M,N\to\infty$ with $M/N\to\tau$, we have $\UU_{M,N}\to \check{Q}_\tau-\ell_\tau$, where $\ell_\tau$ is the modified Robin constant associated with the $\tau$-admissible potential $Q$.

We end this subsection with a localisation lemma, which states that restricting the particles to a compact set $K$ leaves the free energy unchanged up to an exponentially small error, provided that the droplet is contained in $\interior K$.
An analogous statement for Hermitian random matrix models can be found in \cite[Section 2]{BG13}.

Recall that the trace $\Tr f$ of a function $f$ defined on the complex plane is given by
\begin{equation}\label{def of trace}
    (\Tr f)(z_1,\ldots, z_M) = \sum_{j=1}^M f(z_j).
\end{equation} 

\begin{lem}
[Localisation lemma]
\label{lem:localisation}
Assume that $Q$ is a $1$-admissible off-critical external potential with its droplet $S$.
Let $K$ be a compact set such that $S \subset \interior K$.
Define a localised potential
\begin{equation}
    Q_K(z)
    := \begin{cases}
        Q(z), &\textup{if } z\in K, \smallskip \\
        +\infty, &\textup{if } z\in\C\sm K.
    \end{cases}
\end{equation}
Then the equilibrium measure of $Q_K$ is identical to that of $Q$, i.e.
\begin{equation}\label{eq:equilibrium Q_K}
    \ud \mu_{Q_K}(z) = \ud\mu_Q(z) = \Delta Q \cdot \one_S \ud A(z).
\end{equation}
Moreover, there exist constants $C,\delta>0$ such that the following comparison estimate holds:
\begin{equation}\label{eq:partition comparison}
    1-Ce^{-\delta N}\le \frac{\ZZ_N(Q_K)}{\ZZ_N(Q)}\le 1.
\end{equation}
If $f$ is a bounded measurable function on the complex plane, its linear statistic satisfies
\begin{equation}
\label{eq:linear stat localisation}
    \mathbb{E}_N \bigl[\Tr f\bigr] = \mathbb{E}_N \bigl[\Tr (f\cdot \mathbbm{1}_K)\bigr] + O(e^{-\delta N}),
\end{equation}
for some constant $\delta>0$.
\end{lem}

\begin{proof}
Since $Q_K\ge Q$ and $Q_K=Q$ on $\supp\mu_Q\subset K$, the measure $\mu_Q$ also minimises the $Q_K$-weighted logarithmic energy. 
Uniqueness of the minimiser gives \eqref{eq:equilibrium Q_K}. 

Let $A_N=\{ (z_1,\ldots, z_N) \in K^N\}$.
Since $\dist(S,\C\sm K)>0$, it follows from \cite[Theorem~2]{Am21}
(applied with $t=\varepsilon N$ for sufficiently small fixed
$\varepsilon>0$) that 
\[
    \mathbb P_N(A_N^c)\le Ce^{-\delta_0N}
\]
for some $C,\delta_0>0$. 
Then \eqref{eq:partition comparison} follows from the identity
\[
    \frac{\ZZ_N(Q_K)}{\ZZ_N(Q)}=\mathbb P_N(A_N). 
\]
On the other hand, for bounded measurable $f$, 
$$
    \Big|\mathbb E_N[\Tr f]
    -\mathbb E_N[\Tr(f\cdot\one_K)]\Big| \le N\|f\|_\infty\,\mathbb P_N(A_N^c) \le CN\|f\|_\infty e^{-\delta_0N}.
$$  
Absorbing the factor $N$ into the exponential proves
\eqref{eq:linear stat localisation} with any $0<\delta<\delta_0$. 
\end{proof}

\subsection{Weighted Laplacian growth}
\label{subsec:weighted Laplacian growth}

Intuitively, increasing the number of particles $M$ while keeping the weight $e^{-NQ}\ud A$ fixed causes the droplet to expand, while leaving the bulk density unchanged to leading order. The additional mass accumulates near the boundary, as reflected in the increment of the one-point function,
\[
    \rho_{M+1,N}(z) - \rho_{M,N}(z)=\frac{1}{N} \frac{|P_{M,N}(z)|^2}{h_{M,N}} e^{-NQ(z)}. 
\]
More precisely, as $M,N\to\infty$ with $M=\tau N + O(1)$, the probability measures $h_{M,N}^{-1}|P_{M,N}|^2e^{-NQ}\ud A$ converge weakly to the harmonic measure of
$\wh{\C}\sm S_\tau$ viewed from infinity, as established in \cite{AHM11}.

Now suppose that $Q$ is a $\tau_0$-admissible off-critical external potential with a simply connected $\tau_0$-droplet.
By stability of the off-critical regime (cf.~\cite{SS18}), there exists $\epsilon_0>0$ such that $Q$ remains $\tau$-admissible and off-critical, with connected droplet $S_\tau$, for every $\tau\in I_0 =(\tau_0-\epsilon_0,\tau_0+\epsilon_0)$.
The droplets form a nested family:
\[
  S_\tau\subseteq \interior S_{\tau'}, \qquad \tau,\tau'\in I_0,\quad \tau<\tau'.
\]
Let $\Omega_\tau$ denote the unbounded component of $\C\sm S_\tau$, let $\Gamma_\tau=\partial\Omega_\tau$, and let $\phi_\tau:\Omega_\tau\to\D^*$ be the normalised conformal map.
The exterior domains $\{\Omega_\tau\}_{\tau\in I_0}$ evolve according to \emph{weighted Laplacian growth} with a sink at infinity.
In particular, each point $z_{\tau_0}\in\Gamma_{\tau_0}$ can be continued along a smooth trajectory $\{z_\tau\}_{\tau\in I_0}$ satisfying
\begin{equation}
\label{def of weighted growth}
    z_\tau\in \Gamma_\tau, \qquad z_\tau = z_{\tau_0} + (\tau-\tau_0)\frac{|\phi_{\tau_0}'(z_{\tau_0})|}{2\Delta Q(z_{\tau_0})}\n(z_{\tau_0}) + O((\tau-\tau_0)^2),
\end{equation} 
as $\tau\to\tau_0$; see \cite{HM13,HW21} for details.

By \eqref{def of normal velocity} and \eqref{def of weighted growth}, the family of normalised conformal maps $\{\psi_\tau=\phi_\tau^{-1}\}_{\tau\in I_0}$ has normal velocity
\begin{equation}
\label{eq:normal velocity general}
    v_n(z)=\frac{|\phi_\tau'(z)|}{2\Delta Q(z)},
    \qquad z\in\Gamma_\tau.
\end{equation}
 
The regularity theory for weighted Laplacian growth ensures that, after decreasing $\epsilon_0$ if necessary, there exists a compact set $K$ satisfying $S_{\tau_0-\epsilon_0}\subset K\subset \interior S_{\tau_0-\frac{\epsilon_0}{2}}$, such that the maps $\phi_\tau$ extend conformally to a common exterior domain $\wh{\C}\sm K$ for $\tau \in I=(\tau_0-\frac{\epsilon_0}{2},\tau_0+\frac{\epsilon_0}{2})$.
Also, the map $(z,\tau)\mapsto \phi_\tau(z)$ is jointly real-analytic there; see~\cite{HS02}.
Moreover, we may assume that there exists an open subset $S_{\tau_0+\frac{\epsilon_0}{2}}\subset W \subset S_{\tau_0+\epsilon_0}$ such that $V_\tau$ is jointly real-analytic in $(W\sm K)\times I$ and $V_\tau$ vanishes only on $\Gamma_\tau$ in $(W\sm K)\times I$.

\begin{lem}[Moving boundary derivatives]
\label{lem:moving boundary}
Suppose that $Q$ is $\tau$-admissible and off-critical, with connected droplet $S_\tau$, for every $\tau$ belonging to an open interval $I_0\subset (0,\infty)$.
Let $\breve{Q}_\tau$ be given by \eqref{def of breve Q}. 
Then for $\tau \in I_0$,
\begin{equation}
\label{eq: deriv H0}
    \partial_\tau\breve{Q}_\tau
    =2\log|\phi_{\tau}|
\end{equation}
holds in a fixed neighbourhood of
$\overline{\Omega}_{\tau}$.
Moreover,
\begin{equation}
\label{eq: deriv H0 2}
    \partial_\tau^2\breve{Q}_\tau =2\partial_\tau\log|\phi_\tau|
    =-\frac{|\phi_{\tau}'|^2}{\Delta Q},
    \qquad \text{on }\Gamma_{\tau}.
\end{equation}

Let $V_\tau$ be given by \eqref{def of Vtau}. Then for $\tau \in I_0$, we have 
\begin{equation}
\label{eq: deriv Vtau}
    \partial_\tau V_\tau
    =-\frac{\log|\phi_\tau|}{V_\tau}<0
\end{equation}
in a neighbourhood of $\Gamma_\tau$.
The quotient on the right extends real-analytically across $\Gamma_\tau$, with
\[
    \partial_\tau V_\tau =-\frac{|\phi_\tau'|}{\sqrt{2\Delta Q}}, \qquad \text{on }\Gamma_\tau.
\]
\end{lem}

\begin{proof}
Due to the discussion above, for each $\tau_0 \in I_0$, we can find a fixed neighbourhood $W\sm K$ of $\Gamma_{\tau_0}$ and an open interval $I$ containing $\tau_0$ such that $\phi_\tau$ and $V_\tau$ are jointly analytic in $(z,\tau)$ on $(W\sm K)\times I$.

Choose a normal trajectory $z_\tau\in\Gamma_\tau$, so that by \eqref{def of weighted growth}, 
\[
\partial_\tau z_\tau     = \frac{|\phi_\tau'(z_\tau)|}{2\Delta Q(z_\tau)}\n(z_\tau)    = v_n(z_\tau)\n(z_\tau).
\]
Since $z_\tau\in \Gamma_\tau$, the obstacle problem implies that
\begin{equation*}  
  Q(z_\tau) = \breve{Q}_\tau(z_\tau), \quad \partial Q(z_\tau) = \partial \breve{Q}_\tau(z_\tau).
\end{equation*} 
Differentiating along the trajectory, we obtain   
\begin{equation}
\label{eq: deriv moving boundary}
\begin{split}
    0 = \partial_\tau 
    \big(Q(z_\tau)-\breve{Q}_\tau(z_\tau)\big) =v_n(z_\tau)\partial_n(Q-\breve{Q}_\tau)(z_\tau)
    -(\partial_\tau\breve{Q}_\tau)(z_\tau).
\end{split}
\end{equation}
Since $\partial Q=\partial\breve{Q}_\tau$ on $\Gamma_\tau$, it follows that 
\begin{equation}
\label{eq: partial tau breve Q}
    \partial_\tau \breve{Q}_\tau=0, \quad \text{on }\Gamma_\tau.
\end{equation}

By the real-analytic dependence on $\tau$, the function $\partial_\tau\breve{Q}_\tau$ is harmonic on $\Omega_\tau$, and the expansion at infinity may be differentiated to give
\[
    \partial_\tau \breve{Q}_\tau(z)= 2\log |z|+O(1), \quad z\to\infty.
\]
Together with \eqref{eq: partial tau breve Q}, uniqueness of the exterior Dirichlet problem therefore yields~\eqref{eq: deriv H0}, which harmonically extends to a fixed neighbourhood of $\overline{\Omega}_\tau$.

Next, differentiating $\log|\phi_\tau(z_\tau)|=0$ gives 
\begin{align*}
    0= \partial_\tau\log |\phi_{\tau}(z_\tau)| = (\partial_\tau\log |\phi_\tau|)(z_{\tau}) + v_n(z_{\tau})\partial_n \log |\phi_{\tau}|(z_{\tau})=(\partial_\tau\log |\phi_\tau|)(z_{\tau}) + \frac{|\phi_{\tau}'(z_\tau)|^2}{2\Delta Q(z_{\tau})},
\end{align*}
where we used \eqref{eq:normal velocity general} and $\partial_n\log|\phi_\tau|=|\phi_\tau'|$ on $\Gamma_\tau$.
Differentiating the preceding identity for $\partial_\tau\breve{Q}_\tau$ once again proves \eqref{eq: deriv H0 2}.

Finally, differentiating $V_\tau^2=Q-\breve{Q}_\tau$ at a fixed spatial point gives
\[
    2V_\tau\partial_\tau V_\tau
    =-\partial_\tau\breve{Q}_\tau
    =-2\log|\phi_\tau|,
\]
which proves \eqref{eq: deriv Vtau} away from $\Gamma_\tau$.
Both $V_\tau$ and $\log|\phi_\tau|$ vanish simply on
$\Gamma_\tau$, with
\[
    \partial_n V_\tau=\sqrt{2\Delta Q},
    \qquad
    \partial_n\log|\phi_\tau|=|\phi_\tau'|.
\]
Hence their quotient extends real-analytically across $\Gamma_\tau$, and its boundary value gives the final identity. 
\end{proof}

\section{From one-point density to free energy expansion}
\label{sec:density expansion}

In this section, we prove Theorem~\ref{thm: free energy exp} under the assumption that the droplet is simply connected.
Our proof combines the deformation method with precise asymptotic expansions for the one-point density and linear statistics.
The extension to multiply connected droplets is treated separately in Section~\ref{sec:main multiply}.

Recall that we assume $Q$ to be $1$-admissible and off-critical. 
Let $\phi:\wh{\C}\sm S\to\D^*$ be the normalised exterior conformal map, and let $\psi=\phi^{-1}$ denote its inverse.
Recall also that $g^H$ agrees with $g$ on $S$ and is the bounded harmonic extension of $g|_{\partial S}$ to $\C\sm S$. 

Since $\chi(S)=1$, the desired free energy expansion \eqref{eq: free energy exp} takes the form
\begin{equation}
\label{eq:free energy simply}
\begin{split}
    \log \ZZ_N(Q)
    &= -I_Q[\mu_Q]N^2 +\frac12 N\log N +\Bigl(\frac{\log(2\pi)}2-1-\int_\C\sigma\,\ud\mu_Q\Bigr)N\\
    &\quad+\frac5{12}\log N +\Bigl(\frac{\log(2\pi)}2+\zeta'(-1)+\FF_0\Bigr) +O(N^{-1}),
\end{split}
\end{equation}
as $N\to\infty$, where  
\begin{equation}
\label{def:F0 simply}
\begin{split}
    \FF_0
    &=\frac1{24}\SS_{ \rm ext }[\psi]
    -\frac1{12\pi}\int_{\partial S} \sigma\kappa\,\ud s+\frac13\int_S|\partial\sigma|^2\,\ud A -\frac1{8\pi}\int_{\partial S} \sigma\,\partial_n(\sigma^H)\,\ud s -\frac1{16\pi}\int_{\partial S}
    \partial_n\sigma\,\ud s.
\end{split}
\end{equation}
Here, $\SS_{\rm ext}$ denotes the Liouville action defined in \eqref{def of Liouville action}, and throughout this section, we write
$\SS \equiv \SS_{\rm ext}$.

This section is organised as follows.
Subsection~\ref{subsec:outline} outlines the deformation strategy and identifies the asymptotic input required to prove \eqref{eq:free energy simply}.
In Subsection~\ref{subsec:one pt and linear stat}, we present the uniform asymptotic expansion of the one-point density (Theorem~\ref{thm:global one-point function}), explicit evaluations of the first few asymptotic coefficients (Propositions~\ref{prop:EHG} and~\ref{prop:pot asymp}) and the resulting expansion of linear statistics (Corollary~\ref{Cor_linear stat explicit}).
Finally, Subsection~\ref{subsec:proof of free energy for simply} combines these results with the deformation framework and the conformal geometric computations of Section~\ref{sec:preliminaries} to complete the proof of \eqref{eq:free energy simply}.

\subsection{Outline of the proof}
\label{subsec:outline}

\begin{figure}[ht]
    \centering
    \begin{tikzpicture}[
        every node/.style={inner sep=0pt},
        >=stealth
    ]

        \node (gin) at (-5.6,0)
        {\includegraphics[width=3.9cm]{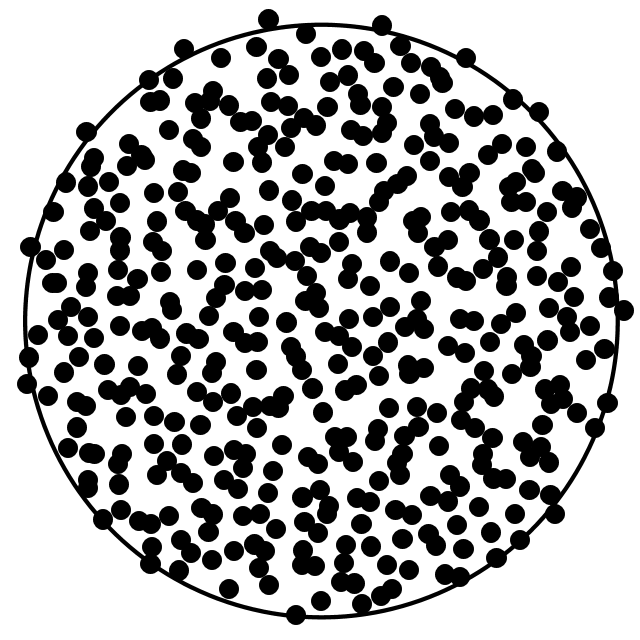}};

        \node (unif) at (0,0)
        {\includegraphics[width=3.9cm]{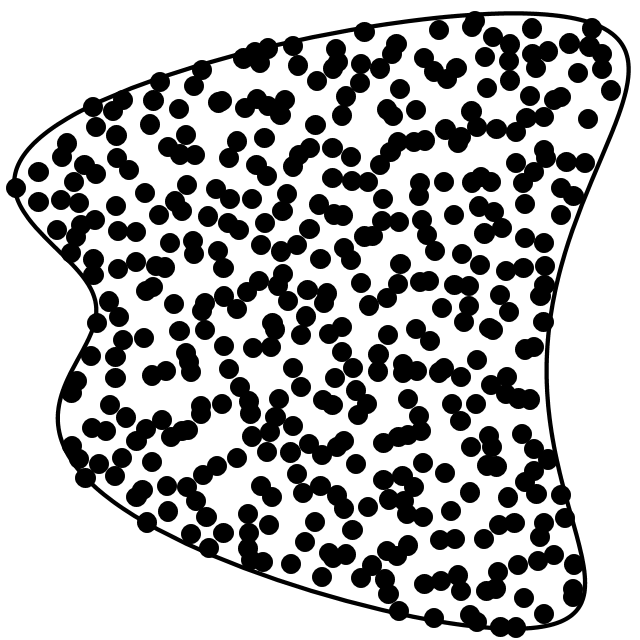}};

        \node (nonunif) at (5.6,0)
        {\includegraphics[width=3.9cm]{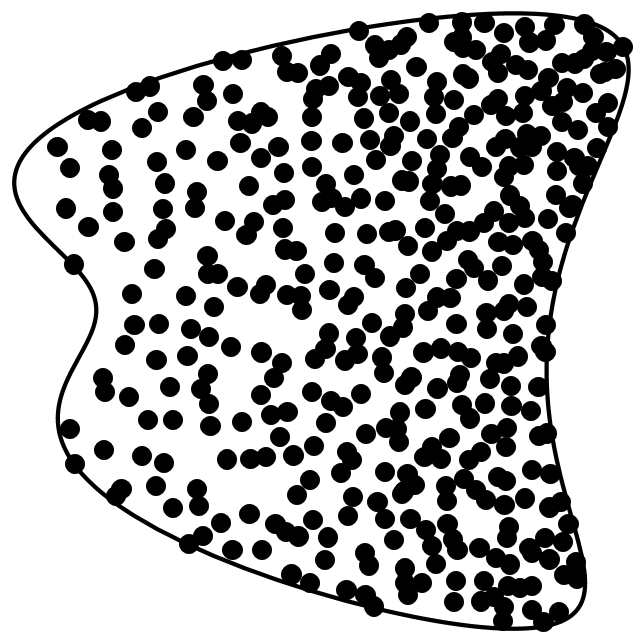}};

        \draw[->, thin] (-3.5,0) -- (-2.0,0);
        \draw[->, thin] (2.0,0) -- (3.5,0);

        \node[below=0.25cm of gin]
            {\small Circular law};

        \node[below=0.25cm of unif]
            {\small Uniform density};

        \node[below=0.25cm of nonunif]
            {\small Non-uniform density};

    \end{tikzpicture}

    \caption{
    Schematic illustration of the deformation strategy:
    first the droplet is deformed while its equilibrium density
    remains uniform, and then the density is varied while the
    droplet remains fixed.
    }
    \label{fig:general-droplets}
\end{figure}
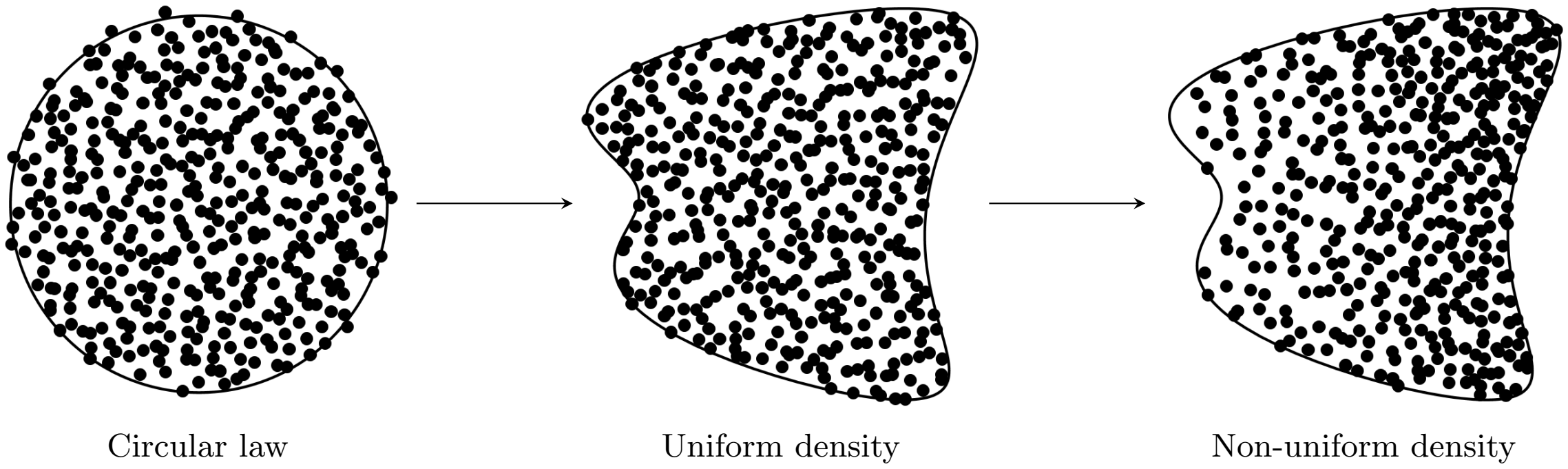

Our proof combines and further develops two approaches: the asymptotic analysis of planar orthogonal polynomials \cite{HW21,Hed24,HW24} and deformation methods for the free energy \cite{BYY26,BSY25}. The basic idea is to connect an exactly solvable reference potential to the target potential $Q$ and recover the free energy by integrating its variation along the deformation. For the simply connected case considered here, the construction proceeds in three steps; see Figure~\ref{fig:general-droplets}.

\begin{enumerate}
    \item \textup{(Reference free energy)}
    We take the Ginibre potential $Q^{\rm Gin}(z):=|z|^2$ as our reference. Its equilibrium measure is the circular law, and its partition function can be evaluated explicitly.
    \smallskip
    \item \textup{(Deformation of the droplet)}
    We deform the unit disc into the target droplet $S$ while maintaining a uniform equilibrium density. This produces a Hele-Shaw type potential with the same droplet as $Q$.
    \smallskip
    \item \textup{(Deformation of the density)}
    We then interpolate linearly between this Hele-Shaw type potential and $Q$, varying the equilibrium density while keeping the droplet fixed.
\end{enumerate}
 
For the reference model in Step~(1), the partition function admits the exact evaluation (see e.g.~\cite{BKS23})
\begin{equation}
\label{eq:Gin free energy exact}
    \ZZ_N^{\rm Gin}:=\ZZ_N(Q^{\rm Gin}) =N^{-N(N+1)/2}G(N+2),
\end{equation}
where $G$ denotes the Barnes $G$-function; see~\cite[Section~5.17]{NIST}. 
Its asymptotic expansion gives
\begin{equation}
    \label{eq:Gin free energy asymp}
    \log \ZZ_N^{\rm Gin}= -\frac{3}{4}N^2 + \frac{1}{2}N\log N +\Big(\frac{\log (2\pi)}{2}-1\Big)N+\frac{5}{12}\log N + \frac{\log (2\pi)}{2} +\zeta'(-1) +O(N^{-1}).
\end{equation}
We note that the known Ginibre free energy expansion \eqref{eq:Gin free energy asymp} agrees with the general asymptotic formula~\eqref{eq:free energy simply}, as this provides the reference point for our subsequent deformation argument.
Indeed, the equilibrium measure associated with $Q^{\rm Gin}$ is the circular law $\mu_{\rm Gin}=\one_{\bar{\D}}\ud A$; see e.g. \cite{BF25}. 
In this case, $\sigma\equiv0$ and $\phi(z)=\psi(z)=z$, so the density-dependent terms in~\eqref{def:F0 simply} vanish. Moreover,
\[
    \FF_0
    =\frac{1}{24}\SS[\psi]
    =-\frac{1}{6}\log|\psi'(\infty)|
    =0.
\]

To track the free energy variations in Steps~(2) and~(3), let $\{Q_t\}_{t\in I}$ be a family of external potentials on a compact interval $I$, satisfying suitable regularity assumptions to be specified below. Write $S_t$ for the associated droplet and suppose that
\[
    \dot{Q}_t:=  \frac{\ud }{\ud t}Q_t 
\]
is bounded and smooth in a neighbourhood of $S_t$ for each $t\in I$.
For a test function $f:\C\to\R$, recall from~\eqref{def of trace}
that we write $\Tr f:=\sum_{j=1}^N f(z_j)$ for the associated
linear statistic and denote by $\mathbb E_N^{(t)}[\Tr f]$
its expectation with respect to the Coulomb gas \eqref{def of Coulomb gas jpdf} with external potential $Q_t$.
Differentiating the partition function with respect to $t$, we obtain 
\begin{equation}
    \label{eq:deform free energy}
    \frac{\ud }{\ud t}\log \ZZ_N(Q_t)
    = -N \mathbb{E}_{N}^{(t)}\bigl[\Tr \dot{Q}_t\bigr].    
\end{equation}
Since the expectation on the right-hand side of \eqref{eq:deform free energy} can be expressed in terms of the one-point density, the deformation method reduces the analysis of the partition function, an $N$-particle quantity, to that of a one-point observable. The connection between the free energy and linear statistics via perturbations of the external potential has been widely exploited in the study of fluctuations of log-gases; see e.g.~\cite{Joh98,LS18,Se23,AHM11}.

In previous applications of this approach \cite{BSY25,BYY26}, the key idea was to express the variations of the free energy in terms of the first few coefficients of planar orthogonal polynomials, motivated by the $\tau$-function structure of the dispersionless 2D Toda hierarchy; cf. \cite{WZ00}. 
The asymptotics of these coefficients were then obtained using Riemann--Hilbert analysis in \cite{BSY25} and the orthogonal foliation flow method in \cite{BYY26}.
However, this approach relies heavily on the algebraic structure of the external potential, making it difficult to extend the identification of these coefficients to general external potentials.
To overcome this limitation, we instead develop a uniform asymptotic expansion of the one-point density, with sufficient precision near the droplet boundary.

\begin{figure}[t]
    \centering
    \begin{tikzpicture}[
        x=\linewidth, y=1cm,
        box/.style={
            draw=black!65,
            text=black,
            line width=0.5pt,
            rounded corners=2pt,
            align=center,
            inner xsep=5pt,
            inner ysep=6pt,
            outer sep=1pt
        },
        ingredient/.style={
            box,
            fill=roadmapMain,
            text width=.27\linewidth,
            font=\small
        },
        auxiliary/.style={
            box,
            fill=roadmapAux,
            text width=.205\linewidth,
            font=\footnotesize
        },
        flow/.style={
            -{Stealth[length=2.3mm,width=1.6mm]},
            draw=black!80,
            line width=0.65pt
        }
    ]

        \node[auxiliary] (existence) at (.14,1.0) {
            Construction of the ansatz \\[2pt]
            {\scriptsize
                Proposition~\ref{prop:existence and uniqueness}}\\[-1pt]
            {\scriptsize
                Proof: Section~\ref{subsec:lemma solution}}
        };

        \node[auxiliary] (em) at (.14,-1.0) {
            Euler--Maclaurin formula\\[2pt]
            {\scriptsize
                Lemma~\ref{lem: Gaussian EM}}\\[-1pt]
            {\scriptsize
                Proof: Section~\ref{subsec:one-point proof}}
        };

        \node[ingredient] (density) at (.48,0) {
            \textbf{One-point asymptotics}\\[2pt]
            {\footnotesize
                Theorem~\ref{thm:global one-point function}}\\[-1pt]
            {\scriptsize
                Proof: Section~\ref{subsec:one-point proof}}
        };

        \node[ingredient] (coefficients) at (.48,-2.0) {
            \textbf{Explicit coefficients}\\[2pt]
            {\footnotesize
                Propositions~\ref{prop:EHG}
                and~\ref{prop:pot asymp}}\\[-1pt]
            {\scriptsize
                Proofs: Section~\ref{subsec:comput low-order}}
        };

        \node[
            ingredient,
            fill=roadmapStatistics
        ] (statistics) at (.84,-1) {
            \textbf{Linear statistics}\\[3pt]
            {\footnotesize
                Corollary~\ref{Cor_linear stat explicit}}\\[-1pt]
            {\scriptsize
                Proof: Section~\ref{subsec:linear statistics}}
        };

        \draw[flow]
            (existence.east) -- (density.west);

        \draw[flow]
            (em.east) -- (density.west);

        \draw[flow]
            (density.east) -- (statistics.west);

        \draw[flow]
            (coefficients.east) -- (statistics.west);

        \node[
            box,
            fill=roadmapFinal,
            text width=.27\linewidth,
            font=\small
        ] (freeenergy) at (.84,-3.5) {
            \textbf{Free energy expansion}\\[2pt]
            {\footnotesize
                Theorem~\ref{thm: free energy exp}}\\[-1pt]
            {\scriptsize
                Proof: Section~\ref{subsec:proof of free energy for simply}}
        };

      \draw[flow]
    (statistics.south)
    -- node[
        left=6pt,
        align=center,
        font=\scriptsize
    ] {
        Deformation\\method
    }
    node[
        right=6pt,
        align=center,
        font=\scriptsize
    ] {
        Conformal\\geometry
    }
    (freeenergy.north);

    \end{tikzpicture}
    \caption{Main ingredients stated in Section~\ref{subsec:one pt and linear stat} and proof structure.}
    \label{fig:proof-roadmap}
\end{figure}
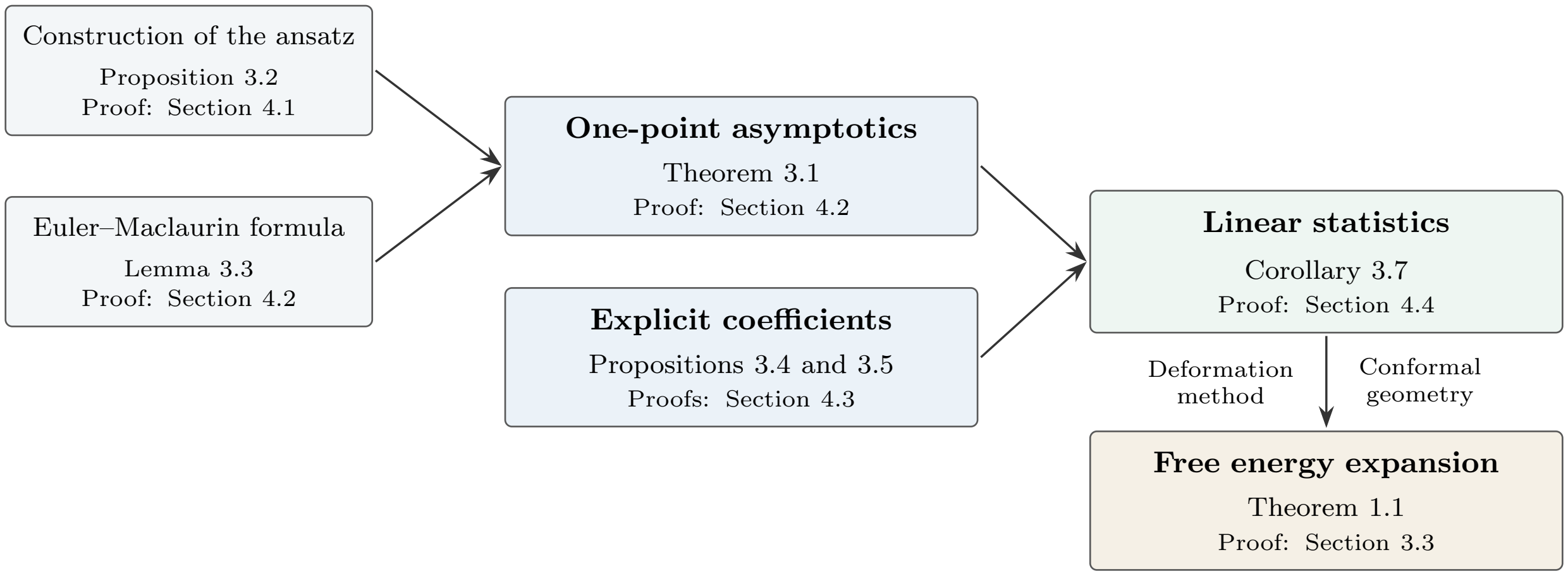

This analysis builds on weighted Laplacian growth \cite{HM13,HW21} and the potential formulation of planar orthogonal polynomials in \cite{HW24}. 
Along the growth, the equilibrium potential is recovered by integrating logarithmic potentials associated with the evolving boundaries. 
At finite $N$, we construct an approximate logarithmic potential and use Euler--Maclaurin summation to account for the discreteness of the polynomial degree. 
Applying the Laplacian then yields the required density expansion. 
The resulting asymptotics of linear statistics, including explicit formulae for the coefficients, are stated in Corollary~\ref{Cor_linear stat explicit}.
In Subsection~\ref{subsec:one pt and linear stat}, we outline the construction of approximate logarithmic potential and state the asymptotics which serve as the main ingredients for the proof of free energy expansion, while their proofs are developed in separate subsections.
Figure~\ref{fig:proof-roadmap} summarises their dependencies and indicates where each result is proved.  

The remaining task is to identify these coefficients with the variations of the functionals in \eqref{eq:free energy simply}, particularly the conformal geometric terms in \eqref{def:F0 simply}.
The separation into droplet and density deformations is designed for this purpose: it allows the geometric and density-dependent contributions to be matched separately, using the variational identities developed in Section~\ref{sec:preliminaries}.

In Subsection~\ref{subsec:proof of free energy for simply}, we construct the two deformation families within the required regular regime and carry out these identifications. More precisely, \eqref{eq:deform free energy} and the linear-statistics expansion \eqref{eq:linear stat formula} show that the derivative of $\log\ZZ_N(Q_t)$ agrees with the derivative of the explicit terms in \eqref{eq:free energy simply}, up to an $O(N^{-1})$ error uniform along each deformation interval.
Integration, starting from the Ginibre expansion \eqref{eq:Gin free energy asymp}, completes the proof.

\subsection{Asymptotic expansions of the one-point function and linear statistics} \label{subsec:one pt and linear stat}

In this subsection, we assume that the external potential $Q$ is $\tau_0$-admissible and off-critical,  with a simply connected $\tau_0$-droplet $S_{\tau_0}$.
Although we primarily focus on simply connected droplets, it will be clear that our analysis only relies on the analytic information in a fixed neighbourhood of the boundary $\Gamma_{\tau_0}=\partial S_{\tau_0}$.

In the sequel, we denote
\[
    I_\epsilon = (\tau_0-\epsilon,\tau_0+\epsilon), \qquad \epsilon>0.
\]
By the discussion in Subsection~\ref{subsec:weighted Laplacian growth}, we may choose a sufficiently small $\epsilon_0>0$ such that $Q$ is $\tau$-admissible and off-critical, with simply connected $\tau$-droplets $S_\tau$ for all $\tau \in I_0 \equiv I_{\epsilon_0}$.
Let $\phi_\tau: \wh{\C}\sm S_\tau \to \D^*$ be the normalised exterior conformal map.
Taking a smaller $\epsilon_0$ if necessary, there exists a compact set $K_0$ and an open set $W_0 \subset \C$ satisfying
\[
    S_{\tau_0-\epsilon_0}\subset \interior K_0,
    \qquad K_0\subset \interior S_{\tau_0-\frac{\epsilon_0}{2}},
    \qquad S_{\tau_0+\frac{\epsilon_0}{2}}\subset W_0,
    \qquad \overline{W}_0 \subset \interior S_{\tau_0 +\epsilon_0},
\]
such that each map $\phi_\tau$, for $\tau \in I_{\epsilon_0/2}$, extends conformally to a common domain $\wh{\C}\sm K_0$ and $V_\tau, \partial_\tau V_\tau, \bar{\partial}V_\tau$ are jointly real-analytic on $(W_0\sm K_0)\times I_{\epsilon_0/2}$.
Moreover, we may assume that $V_\tau(z)$ vanishes only for $z\in \Gamma_\tau$, that $|\bar{\partial}V_\tau(z)|$ strictly positive and that $\partial_\tau V_\tau$ strictly negative on $(W_0\sm K_0)\times I_{\epsilon_0/2}$; see also~\eqref{eq:Taylor V general} and~\eqref{eq: deriv Vtau}.
 
Recall that the complementary error function \cite[Chapter~7]{NIST} is defined by
\begin{equation}\label{def of erfc}
    \erfc(x)
    :=
    \frac{2}{\sqrt{\pi}}\int_x^\infty e^{-t^2}\,\ud t.
\end{equation}
With $\rho_{M,N}$ as defined in \eqref{def of rho MN}, we have the following.

\begin{thm}[Uniform asymptotic expansion of the one-point density]
\label{thm:global one-point function}
Suppose that the external potential $Q$ is $\tau_0$-admissible, off-critical, with a simply connected $\tau_0$-droplet $S$.
For any fixed nonnegative integer $k_0$, there exists a positive $\epsilon>0$, an open set $\VV_\epsilon$ satisfying
\begin{equation} \label{def of VV epsilon}
    \VV_\epsilon \supset S_{\tau_0+\epsilon}\sm \interior S_{\tau_0-\epsilon},
\end{equation} 
as well as smooth coefficient functions $\Theta_k(z)$ and $\Xi_{k,\tau}(z)$ such that
\begin{equation}
\label{eq:one-point density simply}
    \rho_{M,N}(z) = \Bigl(\sum_{k=0}^{k_0} N^{-k} \Delta \Theta_k(z)\Bigr) \frac{\erfc (\sqrt{N}V_\tau(z))}{2} + \Bigl(\sum_{k=0}^{k_0-1} N^{-k} \Xi_{k,\tau}(z)\Bigr)\frac{e^{-NV_\tau^2(z)}}{\sqrt{\pi N}} + O(N^{-k_0-\frac{1}{2}}), 
\end{equation}
as $M=\tau N\to\infty$ for $(z,\tau) \in \VV_\epsilon\times I_\epsilon$.
The implicit constant in the error term is jointly uniform on compact subsets of $\VV_\epsilon \times I_\epsilon$.
\end{thm}

The proof of Theorem~\ref{thm:global one-point function} is deferred to Subsection~\ref{subsec:one-point proof}.

We note that the coefficient function $\Delta \Theta_k$ is independent of the error precision parameter $k_0$. On the other hand, $\Xi_{k,\tau}$ may depend on $k_0$.

\begin{rem}[Bulk and exterior asymptotics]\label{rem:bulk exterior asymptotics}
While Theorem~\ref{thm:global one-point function} holds in a neighbourhood of the boundary of the droplet, it extends naturally to the bulk and the exterior of the droplet. 
For this purpose, we use the following standard bounds for the complementary error function \cite[Eqs.~(7.8.1)--(7.8.2) and (7.4.2)]{NIST}:
\begin{equation}
\label{eq:erfc bound}
    0\le \erfc x \le  \frac{e^{-x^2}}{\sqrt{\pi }x}, \quad x>0, \qquad 
    2-\frac{e^{-x^2}}{\sqrt{\pi}|x|}\le \erfc x \le 2 , \quad x<0.
\end{equation}
Fix $\tau\in I_\epsilon$. Then, for a fixed point $z\in\VV_\epsilon \cap \interior S_\tau$, since $V_{\tau}(z)<0$,~\eqref{eq:one-point density simply} and~\eqref{eq:erfc bound} give
\begin{equation}
\label{eq:one-point density bulk}
    \rho_{M,N}(z) = \sum_{k=0}^{k_0} N^{-k} \Delta \Theta_k(z) + O(N^{-k_0-1}).
\end{equation}
We note that both the structure of the $1/N$ expansion and its coefficients (see \eqref{eq:bulk one-point function} below) are already known in the literature~\cite{Ber09}; see also~\cite{BBS08,Am13,AHM10,AHM11}.

On the other hand, if $z\in \VV_\epsilon\sm S_\tau$ lies outside the droplet, then $V_\tau(z)>0$, and hence
\begin{equation}
\label{eq:one-point density exterior}
    \rho_{M,N}(z)
    = O(e^{-N(Q-\check{Q}_\tau)(z)}) + O(N^{-k_0-\frac12}).
\end{equation}
This gives~\eqref{eq:density bound} with an additional $O(N^{-k_0-\frac12})$ error term. 
\end{rem}

\begin{rem}[Edge asymptotics]
In addition to the bulk and exterior asymptotics discussed above, Theorem~\ref{thm:global one-point function}, together with the explicit coefficient formulae in Propositions~\ref{prop:EHG} and~\ref{prop:pot asymp}, yields refined asymptotics at the edge of the droplet.
Although these are of independent interest, we restrict the discussion here to a few consequences of our results, as our main focus is the free energy expansion.

Under the standard edge scaling
\[
    z= z_0 +\frac{\xi}{\sqrt{2N\Delta Q(z_0)} }\n(z_0), \quad z_0 \in \Gamma_\tau, \; \xi \in \R,
\]
Taylor expansion of $V_\tau$ and the coefficient functions in~\eqref{eq:one-point density simply} gives an expansion of $\rho_{M,N}(z)$ in powers of $N^{-1/2}$.
In particular, this recovers not only the universal leading-order term~\cite{HW21,CW25}, but also the subleading correction obtained in~\cite{Am25}; see also~\cite{Ch26,MMO26}.
For radially symmetric potentials, a corresponding subleading edge expansion was derived in \cite[Theorem~1.11]{ACC25}, including the contribution from the normal derivative of the equilibrium density.

For Hele-Shaw type potentials satisfying $\Delta Q=1$ near the droplet $S=S_1$, one can also easily evaluate the next correction explicitly.
Writing $\rho_N=\rho_{N,N}$, we obtain, for $z_0\in\partial S$,
\begin{align}
\label{eq:sqrt expansion Hele-Shaw}
\begin{split}
    \rho_{N}\Bigl(z_0 +\frac{\xi}{\sqrt{2N} }\n(z_0)\Bigr) &= 
    \frac{\erfc \xi}{2} +\frac{\kappa(z_0)}{6\sqrt{2N}}(\xi^2-2)\frac{e^{-\xi^2}}{\sqrt{\pi }} \\
    &\quad + \frac{1}{2N}\Bigl(\frac{\kappa(z_0)^2}{36}(\xi^5 -8\xi^3+6\xi)+\frac{\xi}{6}\re(\n^2(z_0)\{\phi, z_0\})\Bigr)\frac{e^{-\xi^2}}{\sqrt{\pi}} + O(N^{-\frac32}),
\end{split}
\end{align}
uniformly for $\xi$ in compact subsets of $\R$.
For the elliptic Ginibre ensemble, an expansion to this order was obtained in~\cite[Eq.~(5)]{LR16}.
The curvature-dependent $N^{-1/2}$ correction has the universal form ~\cite{Am25}, whereas the $N^{-1}$ correction also involves the Schwarzian derivative of the exterior conformal map.
\end{rem}

Although the full proof of Theorem~\ref{thm:global one-point function} is deferred to Subsection~\ref{subsec:one-point proof}, we outline its main strategy here.
In particular, the construction of the approximate potential developed in this approach will also play a key role in obtaining explicit formulae for the first few asymptotic coefficients in Propositions~\ref{prop:EHG} and~\ref{prop:pot asymp} below.

Our starting point is the orthogonal-polynomial
representation, which follows immediately from \eqref{def of rho MN}:
\begin{equation} \label{eq for OP rep for rhoMN}
 \rho_{M,N}(z)
    =
    \frac1N\sum_{n=0}^{M-1}
    \frac{|P_{n,N}(z)|^2}{h_{n,N}}e^{-NQ(z)}.
\end{equation} 
The main challenge is to evaluate this sum to the required precision, uniformly in a neighbourhood of the moving boundary.
Rather than directly summing the asymptotic contributions of individual orthogonal polynomials, we work at the level of logarithmic potentials, whose Laplacians yield the corresponding contributions to the one-point density. 
The proof proceeds in the following steps.

\begin{itemize} 
    \item \emph{Construction of an approximate potential.}
We regard the rescaled degree $\tau=n/N$ as a continuous variable and seek an $N$-dependent potential $U_\tau$ such that, schematically,
\begin{equation} \label{eq_approx single layer}
    \frac{|P_{n,N}(z)|^2}{h_{n,N}}e^{-NQ(z)}
    \approx \partial_\tau\Delta U_\tau(z)\big|_{\tau=n/N}.
\end{equation} 
We formulate an approximate differential problem (Problem~\ref{prob:U tau}) and construct a solution using the ansatz~\eqref{def of ansatz Utau}, which combines a complementary error function transition across $\Gamma_\tau$ with Gaussian corrections.
The coefficients are determined by matching the equation to
the prescribed accuracy, with existence established in Proposition~\ref{prop:existence and uniqueness}.
Comparison with the actual orthogonal polynomials,
following~\cite{HW24}, then yields the precise
approximation~\eqref{eq: single layer pot approx}.
    \smallskip

    \item \emph{Euler--Maclaurin correction.}
For an intermediate degree $L<M$, with $L/N$ and $M/N$
close to $\tau_0$, the construction gives
\begin{equation*}
    \rho_{M,N}-\rho_{L,N}
    \approx \int_{L/N}^{M/N}\partial_\tau\Delta U_\tau\,\ud\tau =\Delta U_{M/N}-\Delta U_{L/N}.
\end{equation*}
To account for the difference between the discrete sum and the integral, Lemma~\ref{lem: Gaussian EM} supplies higher-order corrections with uniform control of the remainder.
The endpoint terms are collected in the correction operator defined in~\eqref{def of EM correction}.
    \smallskip

    \item \emph{Localisation.}
We choose $\VV_\epsilon$ sufficiently small so that $S_{L/N}$ is separated from the common boundary neighbourhood $\VV_\epsilon$.
Then $\rho_{L,N}$ is exponentially small there by~\eqref{eq:density bound}.
Lemma~\ref{lem: EM expansion}, together with \eqref{eq:erfc bound}, shows that the lower-endpoint contribution is negligible at the required precision, while the upper-endpoint terms yield~\eqref{eq:one-point density simply}, completing the proof.
\end{itemize}

We begin with the logarithmic potentials associated with individual planar orthogonal polynomials.
Let $P_{n,N}$ be the monic orthogonal polynomial of degree $n$ defined in \eqref{def of monic OPs}, with squared norm $h_{n,N}$.
Following the terminology of \cite{HW24}, we introduce its associated \emph{single-layer potential}
\begin{equation}
    u_{n,N}(z):=
    \int_\C \log|z-\zeta|^2 |P_{n,N}(\zeta)|^2e^{-NQ(\zeta)}\,\ud A(\zeta) 
    = Nh_{n,N} \Bigl(\UU_{n+1,N}(z)-\UU_{n,N}(z)\Bigr),
\end{equation}
where $\UU_{n,N}$ is defined in \eqref{def of N equilibrium potential}. 
Since $\Delta u_{n,N}=|P_{n,N}|^2e^{-NQ}$, by \eqref{eq for OP rep for rhoMN}, we have 
\begin{equation}
    \rho_{M,N}(z)
    =\frac1N\sum_{n=0}^{M-1} \frac{\Delta u_{n,N}(z)}{h_{n,N}}.
\end{equation} 
Thus, the analysis of the one-point density can be organised through
the normalised potentials $u_{n,N}/h_{n,N}$.

By \cite[Proposition~2.2]{HW24}, the pair $(u_{n,N},P_{n,N})$ is characterised by the following problem, with $c=h_{n,N}$.

\begin{prob}[Problem~2.1 in \cite{HW24}]
\label{prob:exact single-layer}
For a fixed nonnegative integer $n$, determine a pair $(u,P)$ of smooth functions on $\C$, with $u$ real-valued, satisfying
\begin{equation}
 \begin{cases}
        \Delta u=|P|^2e^{-NQ},\\[3pt]
        \bar\partial P\equiv0,\\[3pt]
        P^{-1}\partial u\in C^2(\C),
    \end{cases}
\end{equation} 
with asymptotic behaviours
\begin{equation}
    u(z)=c\log|z|^2+O(|z|^{-1}), 
    \qquad
    P(z)=z^n\bigl(1+O(z^{-1})\bigr),
    \qquad z\to\infty,
\end{equation} 
for some constant $c>0$.
\end{prob}

The exact potential problem above couples the single-layer potential $u$ with the holomorphic polynomial $P$.
To study its asymptotic behaviour, we consider the normalised single-layer potential $u_{n,N}/h_{n,N}$, where $h_{n,N}$ denotes the squared norm of $P_{n,N}$.
The corresponding normalised polynomial density can be approximated near the moving boundary by a Gaussian profile with a harmonic amplitude.
This leads to an approximate potential problem for the pair $(u_\tau,h_\tau)$, in which the polynomial $P$ is replaced by a harmonic function $h_\tau$ describing the Gaussian amplitude.
In our notation, the problem takes the following form.

\begin{prob}[cf. Theorem 5.1 in~\cite{HW24}]
\label{prob:single-layer}
For a fixed nonnegative integer $k_0$, determine a pair $(u_\tau,h_\tau)$ of real-valued smooth functions on $\C\sm K_\epsilon$ such that
\begin{equation}
  \begin{cases}
        \ds \Delta u_\tau = \sqrt{\tfrac{N}{2\pi}} e^{h_\tau- NV_\tau^2} (1+ O(N^{-k_0-1})),&\text{on } \interior S_{\tau_0+\epsilon}\sm S_{\tau_0-\epsilon}, \smallskip\\
        \Delta h_\tau=0, &\text{on }\C \sm K_\epsilon,
    \end{cases}
\end{equation} 
with asymptotic behaviours
\begin{equation}
    u_\tau(z) = \log |z|^2 + O(1) \quad \text{and} \quad h_\tau(z) = O(1), \quad \text{as }z\to\infty.
\end{equation} 
Here, $K_\epsilon$ is a compact set satisfying
\begin{equation}
\label{eq: cond K eps}
    K_0\subset K_\epsilon \subset \interior S_{\tau_0-\epsilon}.
\end{equation} 
\end{prob}

In \cite[Theorem~5.1]{HW24}, an approximate single-layer potential was constructed using an error-function ansatz. 
This construction was subsequently used to establish Gaussian asymptotics for the normalised weighted orthogonal polynomial density
$|P_{n,N}|^2e^{-NQ}/h_{n,N}$; see \cite[Theorem~8.2, Corollary~8.3 and
Remark~8.4(a)]{HW24}.

While Problem~\ref{prob:single-layer} concerns an individual
orthogonal polynomial, our aim is to analyse the sum of
contributions over polynomial degrees.
We therefore pass to a continuous primitive with respect to the rescaled degree $\tau=n/N$: we seek an $N$-dependent potential $U_\tau$ whose $\tau$-derivative approximates the normalised single-layer potential $u_{n,N}/h_{n,N}$.
This formulation is particularly suited to Euler--Maclaurin summation, since the integral term reduces to endpoint values of $\Delta U_\tau$, while the corrections involve its $\tau$-derivatives at those endpoints. We are thus led to require that $(\partial_\tau U_\tau,h_\tau)$ solve the approximate single-layer potential problem for each $\tau$, giving rise to the following problem.

\begin{prob}
\label{prob:U tau}
Given a nonnegative integer $k_0$ and $\epsilon \in (0,\frac{\epsilon_0}{2}]$, determine a pair $(U_\tau = U_{\tau, N}^{\ang{k_0}}, h_\tau=h_{\tau,N}^{\ang{k_0}})$ of real-valued smooth functions on  $(\C\sm K_\epsilon)\times I_\epsilon$ such that
\begin{equation}
\label{eq: eq cond U tau}
    \begin{cases}
        \ds \partial_\tau \Delta U_\tau = \sqrt{\tfrac{N}{2\pi}} e^{h_\tau- NV_\tau^2} (1+ O(N^{-k_0-1})), &\text{in } \interior S_{\tau_0+\epsilon}\sm S_{\tau_0-\epsilon},
        \\[3pt]
        \Delta h_\tau =0, &\text{in }\C\sm K_\epsilon,
    \end{cases}
\end{equation}
with asymptotic behaviours
\begin{equation}
\label{eq:asymp cond U tau}
    \partial_\tau U_\tau(z) = \log |z|^2 + O(1) \quad \text{ and } \quad h_\tau(z) = O(1), \quad \text{as }z\to \infty.
\end{equation} 
\end{prob}
 
The parameter $k_0$ controls the accuracy of the approximate potential problem, allowing the approximation to be refined to arbitrarily high algebraic order in $N^{-1}$.

Notice that the solution to Problem~\ref{prob:U tau} is not unique.
Indeed, adding any $\tau$-independent harmonic function to $U_\tau$ preserves the conditions of the problem, provided that the resulting potential has the prescribed growth at infinity.
Moreover, since the differential equation for $U_\tau$ is imposed only on $\interior S_{\tau_0+\epsilon}\sm S_{\tau_0-\epsilon}$, there is additional freedom to modify $U_\tau$ away from this region, subject to the required smoothness and asymptotic conditions.

Let $W_\epsilon$ be an open set satisfying
\begin{equation}
\label{eq: cond W eps}
    S_{\tau_0+\epsilon}\subset W_\epsilon \subset W_0.
\end{equation}
We choose smooth cut-off functions $0\le \chi_\pm\le 1$ such that 
\begin{equation}
    \chi_+ \begin{cases}
       = 1, &\text{on }\C\sm \interior S_{\tau_0-\epsilon},\\[2pt]
    = 0, &\text{on }K_\epsilon,
    \end{cases}
    \quad \text{and}\quad
    \chi_- \begin{cases}
        = 1, &\text{on }\C\sm W_\epsilon,\\[2pt]
        = 0, &\text{on }S_{\tau_0+\epsilon}.
    \end{cases}
\end{equation}
We seek solutions $(U_\tau,h_\tau)$ to Problem~\ref{prob:U tau} by means of the following ansatz:
\begin{equation}
\label{def of ansatz Utau}
\begin{split} 
    U_\tau &= (\chi_+-\chi_-)\biggl((\Theta-H_\tau) \frac{\erfc(\sqrt{N}V_\tau)}{2}+ G_\tau \frac{e^{-NV_\tau^2}}{\sqrt{\pi N}}\biggr) + \chi_+ H_\tau
  \\
   &= (\chi_+-\chi_-)\biggl( \Theta\frac{\erfc(\sqrt{N}V_\tau)}{2} +H_\tau\frac{\erfc(-\sqrt{N}V_\tau)}{2} +G_\tau\frac{e^{-NV_\tau^2}}{\sqrt{\pi N}} \biggr)+\chi_-H_\tau, 
\end{split}
\end{equation}
where $\Theta$, $H_\tau$ and $G_\tau$ admit truncated expansions in powers of $N^{-1}$ with smooth coefficients. Here, we have used 
\begin{equation} \label{erfc pm sum}
    \erfc x + \erfc(-x) = 2, \qquad x\in \R. 
\end{equation}

More precisely, we consider the expansions
\begin{equation}\label{def of expansions of Theta H G h tau}
    \Theta = \sum_{k=0}^{k_0+2} N^{-k}\Theta_k, \qquad
    H_\tau= \sum_{k=0}^{k_0+2} N^{-k}H_{k,\tau}, \qquad
    G_\tau = \sum_{k=0}^{k_0+2} N^{-k}G_{k,\tau}, \qquad
    h_\tau = \sum_{k=0}^{k_0} N^{-k}h_{k,\tau},
\end{equation}
where the $N$-independent coefficient functions
$\Theta_k$, $H_{k,\tau}$, $G_{k,\tau}$ and $h_{k,\tau}$
are required to satisfy the following properties. 
\begin{enumerate}
    \item
    $\Theta_k$ is a bounded real-analytic function on
    $W_\epsilon\sm K_\epsilon$, independent of $\tau$.
    \smallskip 
    \item
    For each $\tau\in I_\epsilon$, $H_{k,\tau}$ is harmonic
    on $\C\sm K_\epsilon$.
    Moreover, it is jointly bounded and real-analytic in
    $(z,\tau)$ on $(W_\epsilon\sm K_\epsilon)\times I_\epsilon$.
    Its asymptotic behaviour at infinity is given by
    \begin{equation}
\label{eq:asymp cond H tau}
    H_{k,\tau}(z)=
    \begin{cases}
        (\tau+a_0)\log|z|^2+O(1), & k=0,\\[2pt]
        a_k\log|z|^2+O(1), & k\ge1,
    \end{cases}
    \qquad z\to\infty.
\end{equation} 
    where the $a_k$ are real constants independent of $\tau$.
    Under these assumptions, the ansatz~\eqref{def of ansatz Utau}
    has the same asymptotic behaviour at infinity as $H_\tau$,
    and hence satisfies the first condition
    in~\eqref{eq:asymp cond U tau}.
    \smallskip

    \item
    $G_{k,\tau}$ is jointly bounded and real-analytic in
    $(z,\tau)$ on $(W_\epsilon\sm K_\epsilon)\times I_\epsilon$.
    \smallskip

    \item
    For each $\tau\in I_\epsilon$, $h_{k,\tau}$ is a bounded
    harmonic function on $\C\sm K_\epsilon$.
    Moreover, it is jointly bounded and real-analytic in
    $(z,\tau)$ on $(W_\epsilon\sm K_\epsilon)\times I_\epsilon$.
    Consequently, $h_\tau$ satisfies the second equation
    in~\eqref{eq: eq cond U tau} and the second condition
    in~\eqref{eq:asymp cond U tau}.
\end{enumerate}

In view of~\eqref{eq:erfc bound} and \eqref{def of ansatz Utau}, the leading behaviour of $U_\tau$ is governed by $\Theta$ in the interior of $S_\tau$ and by $H_\tau$ in the exterior. These two regimes are smoothly connected across a boundary layer of width $O(N^{-1/2})$.

We first state an existence result for the proposed ansatz, together with the uniqueness of its asymptotic coefficients and the resulting approximation of the weighted orthogonal polynomial density.

\begin{prop}[Construction of the approximate potential] 
\label{prop:existence and uniqueness}
Let $Q$ satisfy the assumptions of \textup{Theorem~\ref{thm:global one-point function}}, and let $k_0$ be a fixed nonnegative integer.
\begin{itemize}
    \item[\textup{(i)}] There exist $\epsilon_1\in(0,\frac{\epsilon_0}{2}]$ and sets $K_{\epsilon_1}$ and $W_{\epsilon_1}$ such that \textup{Problem~\ref{prob:U tau}} with parameters $k_0$ and $\epsilon=\epsilon_1$ admits a solution $(U_\tau,h_\tau)$, where $U_\tau$ is given by the ansatz~\eqref{def of ansatz Utau}.
The error term in~\eqref{eq: eq cond U tau} is uniform in $(z,\tau)$ on compact subsets of $(\interior S_{\tau_0+\epsilon_1}\sm S_{\tau_0-\epsilon_1}) \times I_{\epsilon_1}$.
\smallskip 
\item[\textup{(ii)}] If two sets of coefficient functions $(\Theta,H_\tau,G_\tau,h_\tau)$ give rise to solutions of the form~\eqref{def of ansatz Utau}, then $\Theta-H_\tau$, $G_\tau$ and $h_\tau$ are uniquely determined up to order $N^{-k_0}$.
\smallskip 
\item[\textup{(iii)}] For the solution constructed in \textup{(i)}, we have
\begin{equation}
\label{eq: single layer pot approx}
    \frac{|P_{n,N}|^2}{h_{n,N}} e^{-NQ} = \chi_+\sqrt{\frac{N}{2\pi}}e^{h_\tau-N(Q-\breve{Q}_\tau)} + O(N^{-k_0-\frac12})=(\chi_+-\chi_-)\partial_\tau\Delta U_\tau + O(N^{-k_0-\frac12}),
\end{equation}
as $N\to\infty$ with $n/N=\tau$.
The error terms are uniform for $z\in\C$ and $\tau$ in compact subsets of $I_{\epsilon_1}$.
\end{itemize}  
\end{prop}

The proof of Proposition~\ref{prop:existence and uniqueness} will be provided in Subsection~\ref{subsec:lemma solution}.

With Proposition~\ref{prop:existence and uniqueness} in hand, the next step in proving Theorem~\ref{thm:global one-point function} is to recover the sum over polynomial degrees.
We proceed by integrating $\partial_\tau\Delta U_\tau$ with respect to $\tau$ and applying the Euler--Maclaurin formula to account for the difference between the discrete sum and the integral.

Recall that the Bernoulli numbers $B_k$ are defined by the generating function \cite[Eq.~(24.2.1)]{NIST}
\begin{equation*}
    \frac{t}{e^t-1} = \sum_{k=0}^\infty B_k \frac{t^k}{k!}.
\end{equation*}
The first three values are
\[
    B_0=1, \qquad B_1=-\frac{1}{2}, \qquad B_2= \frac{1}{6},
\]
and all odd-indexed Bernoulli numbers other than $B_1$ vanish;
see \cite[Eq.~(24.2.2)]{NIST}.
We now state a version of the Euler--Maclaurin formula adapted to the Gaussian structure of our ansatz.

\begin{lem}[Euler--Maclaurin formula]
\label{lem: Gaussian EM}
Fix $\epsilon\in(0,\frac{\epsilon_0}{2}]$ and let $F(z,\tau)$ be jointly real-analytic in $(z,\tau)$ on $(W_\epsilon\sm K_\epsilon)\times I_\epsilon$.
Then, for any fixed nonnegative integer $k_0$, we have
\begin{align}
\label{eq: Gaussian EM}
\begin{split}
    \sum_{n=L}^{M-1}F(z,n/N)e^{-N V^2_{n/N}(z)}
    &= N\int_{L/N}^{M/N}F(z,\tau)e^{-N V^2_\tau(z)}\ud \tau
    -\frac{1}{2}\Bigl[F(z,\tau)e^{-N V^2_\tau(z)}\Bigr]_{L/N}^{M/N}
    \\
    &\quad +\sum_{k=1}^{k_0} \frac{1}{N^{2k-1}}\frac{B_{2k}}{(2k)!}
    \Bigl[\partial_\tau^{2k-1}\Big(F(z,\tau) e^{-N V_{\tau}^2(z)}\Big)\Bigr]_{L/N}^{M/N}
    +O(N^{-k_0}).
\end{split}
\end{align}
The error term is uniform for $z$ in compact subsets of $W_\epsilon\sm K_\epsilon$, provided that $L/N$ and $M/N$ remain in compact subsets of $I_\epsilon$.
\end{lem}

It is convenient to collect the endpoint corrections in the
Euler--Maclaurin formula into the operator
\begin{equation}
\label{def of EM correction}
    \mathbf{M}^{\ang{k_0}}_\tau[f_\tau]:=f_\tau -\frac{1}{2N}\partial_\tau f_\tau +  \sum_{k=1}^{k_0} \frac{1}{N^{2k}} \frac{B_{2k}}{(2k)!}\partial_\tau^{2k}f_\tau.
\end{equation}
For $z\in\interior S_{\tau_0+\epsilon}\sm S_{\tau_0-\epsilon}$,
where $\chi_+=1$ and $\chi_-=0$, we apply
\eqref{eq: Gaussian EM} with
\[
    F(z,\tau)
    =
    \sqrt{\frac{2\pi}{N}}\,
    e^{NV_\tau^2(z)}\partial_\tau\Delta U_\tau(z).
\]
Combining this with \eqref{eq for OP rep for rhoMN} and \eqref{eq: single layer pot approx}, we obtain
\begin{equation}
    \rho_{M,N}(z) - \rho_{L,N}(z) =\mathbf{M}_{M/N}^{\ang{k_0}}[\Delta U_\tau(z)] - \mathbf{M}_{L/N}^{\ang{k_0}}[\Delta U_\tau (z)] + O(N^{-k_0-\frac12}).
\end{equation} 
The error term is uniform for $z$ in compact subsets of the
above region and $L/N$, $M/N$ in a fixed compact subinterval
of $I_\epsilon$.
Choosing $\epsilon>0$ sufficiently small so that $\VV_\epsilon$ is separated from $S_{L/N}$, we find that both $\rho_{L,N}$ and $\mathbf{M}_{L/N}^{\ang{k_0}}[\Delta U_\tau]$ are exponentially small in $\VV_\epsilon$.
Since the Euler--Maclaurin correction operator preserves the error-function and Gaussian structure of the ansatz, we obtain the uniform asymptotic expansion \eqref{eq:one-point density simply}.
The detailed proofs of Lemma~\ref{lem: Gaussian EM} and Theorem~\ref{thm:global one-point function} are deferred to Subsection~\ref{subsec:one-point proof}.

\medskip

Next, we record explicit coefficient formulae required for the deformation argument. 
These are obtained from the approximate-potential construction used in the proof of Theorem~\ref{thm:global one-point function}.

For our purposes, we take $k_0=3$, which provides the precision
needed to derive the free energy expansion up to and including
the constant term.
Recall from \eqref{eq:one-point density bulk} that the bulk expansion is determined by the Laplacians $\Delta\Theta_k$.
We therefore normalise the bulk part of the ansatz by matching the known bulk asymptotics.
The underlying expansion theorem is given in \cite[Eq.~(1.3) and Theorem~2.1]{Am13}, while its coefficients can be computed recursively; see \cite[Sections~2.3 and~2.5]{BBS08} and \cite[Section~3.5]{Am13}.
In particular, the first few coefficients are given explicitly in~\cite[Theorem~10]{Eng00}, yielding
\begin{equation}
\label{eq:bulk one-point function}
    \rho_{M,N}= \Delta Q  +\frac{1}{2N}\Delta \log \Delta Q + \frac{1}{6N^2}\Delta \Big(\frac{\Delta \log \Delta Q}{\Delta Q}\Big) + O\bigl(\frac{1}{N^3}\bigr);
\end{equation}
here the expansion holds uniformly on compact subsets of the bulk for fixed $\tau=M/N$. 
Since the bulk expansion determines only the Laplacians of the potential coefficients, we fix their harmonic ambiguity by choosing
\begin{equation}
\label{eq:theta normalisation}
    \Theta_0=Q,\qquad \Theta_1=\sigma, 
\end{equation}
where we recall that $\sigma$ is given by \eqref{def of sigma conformal factor main}.
We will prove that this normalisation is admissible in Proposition~\ref{prop:EHG}.
With this normalisation of the bulk part, we determine the remaining coefficients recursively from the approximate potential equation. In this way, the known bulk asymptotics serve as the starting point for computing the harmonic exterior contribution and the boundary-layer corrections.

Recall that $\P_\tau$ denotes the bounded harmonic extension to $\C\sm S_\tau$, which admits a real-analytic continuation to the common boundary neighbourhood, and that $\breve{Q}$ is defined in~\eqref{def of breve Q}.

\begin{prop}[Coefficients of the approximate potential]
\label{prop:EHG}
Let $Q$ satisfy the assumptions of \textup{Theorem~\ref{thm:global one-point function}}. 
Then, a solution $(U_\tau,h_\tau)$ to \textup{Problem~\ref{prob:U tau}} of the form \eqref{def of ansatz Utau} with $\Theta$ normalised as in~\eqref{eq:theta normalisation} exists,
and corresponding coefficient functions in \eqref{def of expansions of Theta H G h tau} satisfy 
\begin{equation}
\label{eq: h 0 tau}
    H_{0,\tau}=\breve{Q}_\tau,\qquad
    G_{0,\tau}=-\frac{V_\tau}{2},\qquad
    h_{0,\tau}=\P_\tau\sigma+\log|\phi_\tau'|,
\end{equation}
and
\begin{equation}
\label{eq: G 1 tau}
    H_{1,\tau}= -\frac12+\P_\tau\sigma+\log|\phi_\tau|,\qquad 
    G_{1,\tau}=\frac{\P_\tau\sigma-\sigma+\log|\phi_\tau|}{2V_\tau}.
\end{equation}
These identities hold in the common boundary neighbourhood, where the quotient in~\eqref{eq: G 1 tau} is understood through its smooth extension across $\Gamma_\tau$.

If, in addition, $Q$ is a Hele-Shaw type potential satisfying $\Delta Q\equiv1$ on $W_\epsilon$, then
\begin{equation}
\label{eq: Hele-Shaw E2}
    H_{2,\tau}(z)-\Theta_2(z)
    =\frac1{12}\Bigl(
        \kappa(z)^2
        -\re\bigl(\n(z)^2\{\phi_\tau,z\}\bigr)
        -2|\phi_\tau'(z)|^2
    \Bigr),\qquad z\in\Gamma_\tau,
\end{equation}
where $\kappa$ is the curvature given in \eqref{def of kappa curvature}. 
\end{prop}

We defer the proof of Proposition~\ref{prop:EHG} to Subsection~\ref{subsec:comput low-order}.

To derive the asymptotic expansions of the one-point density and linear statistics, we need to identify the coefficients arising from the Euler--Maclaurin correction. We introduce these coefficients for general $k_0\ge1$, as they will also enter the subsequent expansion of linear statistics.

Applying $\mathbf M_\tau^{\ang{k_0}}$ to the ansatz~\eqref{def of ansatz Utau} and collecting terms according to their powers of $N^{-1}$, we obtain
\begin{align}
\begin{split}
\label{eq:EM corrected Utau}
    \mathbf M_\tau^{\ang{k_0}}[U_\tau]
    &=\Bigl(\sum_{k=0}^{k_0-1}N^{-k}\Theta_k\Bigr)
        \frac{\erfc(\sqrt N V_\tau)}2
     +\Bigl(\sum_{k=0}^{k_0-1}N^{-k}\Lambda_{k,\tau}\Bigr)
        \frac{\erfc(-\sqrt N V_\tau)}2\\
    & \quad +\Bigl(\sum_{k=0}^{k_0-1}N^{-k}\Sigma_{k,\tau}\Bigr)
        \frac{e^{-NV_\tau^2}}{\sqrt{\pi N}}
     +O(N^{-k_0}),
\end{split}
\end{align} 
uniformly on compact subsets of $\VV_\epsilon\times I_\epsilon$; cf. Lemma~\ref{lem: EM expansion}. 
Here, $\Lambda_{k,\tau}$ and $\Sigma_{k,\tau}$ denote the coefficients of the error-function and Gaussian terms, respectively, after the Euler--Maclaurin correction.
In particular,
\begin{equation}
\label{def of Lambda}
    \Lambda_{k,\tau}
       =[N^{-k}]\mathbf M_\tau^{\ang{k_0}}[H_\tau],
\end{equation}
where $[N^{-k}]$ denotes extraction of the coefficient of $N^{-k}$ in the formal expansion.
Since $H_{k,\tau}$ is harmonic, so is $\Lambda_{k,\tau}$ on $\C\sm K_\epsilon$.
Moreover, the asymptotic behaviour of $H_{k,\tau}$ implies that $\Lambda_{k,\tau}$ is $O(\log |z|^2)$ as $z\to \infty$.
The derivation of~\eqref{eq:EM corrected Utau}, including the uniform error estimate, is given in Subsection~\ref{subsec:comput low-order}.

We next identify the first few coefficients in \eqref{eq:EM corrected Utau}.

\begin{prop}[Coefficients after Euler--Maclaurin correction]
\label{prop:pot asymp}
Under the assumptions and normalisation of \textup{Proposition~\ref{prop:EHG}}, consider the coefficients
$\Lambda_{k,\tau}$ and $\Sigma_{k,\tau}$ defined by \eqref{eq:EM corrected Utau} with $k_0=3$.
Then,
\begin{equation}
\label{eq: Lambda tau}
    \Lambda_{0,\tau}=\breve Q_\tau,\qquad
    \Lambda_{1,\tau}=\P_\tau\sigma-\frac12,
\end{equation}
and
\begin{equation}
\label{eq: Sigma tau}
    \Sigma_{0,\tau}=-\frac{V_\tau}{2},\qquad
    \Sigma_{1,\tau}=\frac{\P_\tau\sigma-\sigma}{2V_\tau}.
\end{equation}
These identities hold in the common boundary neighbourhood, where the quotient defining $\Sigma_{1,\tau}$ is understood through its smooth extension across $\Gamma_\tau$.

If, in addition, $Q$ is a Hele-Shaw type potential satisfying $\Delta Q\equiv1$ on $W_\epsilon$, then
\begin{equation}
\label{eq: Lambda - Theta Hele-Shaw}
    \Lambda_{2,\tau}(z)-\Theta_2(z)
      =\frac1{12}\Bigl(
          \kappa(z)^2-\re\bigl(\n(z)^2\{\phi_\tau,z\}\bigr)
        \Bigr),\qquad z\in\Gamma_\tau.
\end{equation}
\end{prop}

The proof of Proposition~\ref{prop:pot asymp} is also given in Subsection~\ref{subsec:comput low-order}.
We note that, for $k_0=3$, the expansion \eqref{eq:EM corrected Utau} includes the coefficient $\Sigma_{2,\tau}$, whose explicit expression is not necessary in what follows. 
Indeed, its Gaussian contribution, when integrated against a smooth test function over a fixed neighbourhood of the boundary, is of order $O(N^{-3})$.

\medskip 

We next turn to linear statistics.
By Green's formula, the spatial derivatives can be transferred from the one-point density to the test function, allowing us to work directly with \eqref{eq:EM corrected Utau}.
Combining this observation with the coefficient formulae obtained above yields the following results, whose proofs are deferred to Subsection~\ref{subsec:linear statistics}.
These results provide the asymptotic input for the deformation argument in Subsection~\ref{subsec:proof of free energy for simply}.

\begin{prop}[Full asymptotic expansion of linear statistics] 
\label{prop:full linear statistics}
Under the assumptions of \textup{Theorem~\ref{thm:global one-point function}}, for every $f\in C_c^\infty(\C)$, the expectation
\begin{equation} 
    \mathbb{E}_{M,N}[\Tr f]
    = N\int_\C f(z) \rho_{M,N}(z) \ud A(z)
\end{equation} 
admits a full asymptotic expansion in powers of $1/N$
as $M=\tau N\to\infty$. 
\end{prop}

\begin{rem}\label{rem:uniform error} 
For a given error precision $k_0$, the error in the asymptotic expansion of linear statistics is uniform under smooth perturbation of the test function and  suitable real-analytic perturbations of the external potential.
More precisely, provided that the potential $Q$ remains within a {\em uniform family} in the sense of \cite[p.~369]{HW21}, the implicit constant of the remainder $O(N^{-k_0+1})$ is controlled by the supremum norm of $f$, $Q$ and their derivatives up to some finite order (depending on $k_0$) on a fixed neighbourhood of the boundary. 
\end{rem}

By Lemma~\ref{lem:localisation}, Proposition~\ref{prop:full linear statistics} also holds for bounded functions $f$ that are smooth in a neighbourhood of the droplet.
For the free energy expansion, we shall need the explicit expansion of $\mathbb E_{M,N}[\Tr f]$ up to an $O(N^{-2})$ remainder.
Using the low-order coefficients obtained above, we arrive at the following corollary.

\begin{cor}[Explicit expansion of linear statistics] \label{Cor_linear stat explicit}
Under the assumptions of \textup{Theorem~\ref{thm:global one-point function}}, let $\{\Theta_k\}_{k=0}^2$, $\{\Lambda_{k,\tau}\}_{k=0}^2$ and $\{\Sigma_{k,\tau}\}_{k=0}^1$ denote the coefficients in the expansion of $\mathbf M_\tau^{\ang{3}}[U_\tau]$ given by~\eqref{eq:EM corrected Utau}.
Then, for every bounded function $f$ that is smooth in a neighbourhood of $S_\tau$, we have
\begin{align}
    \label{eq:linear stat formula}
\begin{split}
    \frac{1}{N}\mathbb{E}_{M,N}[\Tr f] &=  \int_{S_\tau} f\Delta Q\ud A +\frac{1}{N}\biggl(\int_{S_\tau}f\Delta \sigma \ud A + \frac{1}{4\pi}\int_{\Gamma_\tau} f\partial_n(\P_\tau\sigma-\sigma)+\frac{1}{2}\partial_nf \ud s\biggr)\\
    &\quad+\frac{1}{N^2}\biggl(\int_{S_\tau}\frac{f}{3}\Delta\Bigl(\frac{\Delta \sigma}{\Delta Q}\Bigr) \ud A+ \frac{1}{4\pi}\int_{\Gamma_\tau} \frac{\Delta f}{\Delta Q} \Bigl(\frac{1}{2}\partial_n\P_\tau\sigma -\frac{7}{12}\partial_n\sigma +\frac{\kappa}{6}\Bigr) +\frac{\partial_n\Delta f}{8\Delta Q}\ud s\biggr) \\
    &\quad +\frac{1}{N^2}\frac{1}{4\pi}\int_{\Gamma_\tau}f\partial_n(\Lambda_{2,\tau}-\Theta_2) - (\Lambda_{2,\tau}-\Theta_2)\partial_n f\ud s+ O(N^{-3}).
\end{split}
\end{align}
\end{cor}

\begin{rem}
The order-one correction to $\mathbb E_{M,N}[\Tr f]$ in~\eqref{eq:linear stat formula} recovers the limiting expectation formula obtained in \cite[Theorem~7.4.1, Eq.~(7.4)]{AHM11} and subsequently established in \cite[Theorem~2.1]{AHM15} (see also \cite{AC26,ACC25,BLS26}).
In the latter formulation, the Neumann jump of $\log\Delta Q=2\sigma$ across $\Gamma_\tau$ corresponds to $2\partial_n(\P_\tau\sigma-\sigma)$ in our notation.
\end{rem}

In addition to~\eqref{eq:theta normalisation}, the bulk expansion~\eqref{eq:bulk one-point function} suggests the natural choice
\begin{equation}\label{eq:Theta2 normalisation}
    \Theta_2= \frac{\Delta \sigma}{3\Delta Q}.
\end{equation}
Indeed, one can verify that the normalisation~\eqref{eq:Theta2 normalisation}, together with $a_2=0$, yields a solution to Problem~\ref{prob:U tau}.
This can be established by directly solving the equation arising at the next order in the approximate potential problem, following the procedure in Subsection~\ref{subsec:lemma solution}.
We leave the details of this computation to the interested reader.

With the choice $a_2=0$, the function $\Lambda_{2,\tau}$ is bounded and harmonic in the exterior domain $\C\sm S_\tau$.
Indeed, by~\eqref{def of Lambda}, we have
\[
    \Lambda_{2,\tau}
    = H_{2,\tau}-\frac{1}{2}\partial_\tau H_{1,\tau}
    +\frac{1}{12}\partial_\tau^2 H_{0,\tau}.
\]
Recalling that $a_0=a_2=0$ and $a_1=\frac12$, we obtain
\begin{equation}\label{eq:Lambda2 boundedness}
   \Lambda_{2,\tau}
    = \Bigl(a_2-\frac{1}{2}\partial_\tau a_1
    +\frac{1}{12}\partial_\tau^2(\tau+a_0)\Bigr)
    \log|z|^2+O(1)
    =O(1), \qquad z\to\infty.
\end{equation}  
As a consequence, the normalisation~\eqref{eq:Theta2 normalisation},
together with the choice $a_2=0$, yields the useful identity 
\begin{align}
\label{eq:Theta 2 simplify}
\begin{split}
    &\quad \int_{S_\tau}\frac{f}{3}\Delta\Bigl(\frac{\Delta \sigma}{\Delta Q}\Bigr) \ud A+ \frac{1}{4\pi}\int_{\Gamma_\tau} f\partial_n(\Lambda_{2,\tau}-\Theta_2)-(\Lambda_{2,\tau}-\Theta_2)\partial_n f\ud s\\
    &=\int_{S_\tau} \frac{\Delta \sigma}{3\Delta Q}\Delta f\ud A+ \frac{1}{4\pi}\int_{\Gamma_\tau} f\partial_n\Bigl(\Lambda_{2,\tau}-\Theta_2+\frac{\Delta \sigma}{3\Delta Q}\Bigr)-\Bigl(\Lambda_{2,\tau}-\Theta_2+\frac{\Delta \sigma}{3\Delta Q}\Bigr)\partial_n f\ud s\\
    &= \int_{S_\tau} \frac{\Delta \sigma}{3\Delta Q}\Delta f\ud A+\frac{1}{4\pi}\int_{\Gamma_\tau} \Lambda_{2,\tau} \partial_n (\P_\tau f-f)\ud s,
\end{split}
\end{align}
where we applied Green's formula twice in each of the interior domain $S_\tau$ and the exterior domain $\C\sm S_\tau$.

\begin{rem} 
The boundedness needed for~\eqref{eq:Lambda2 boundedness} can also be obtained without explicitly solving the next-order equation in the approximate potential problem.
Indeed, taking $f\equiv1$ in~\eqref{eq:linear stat formula} and applying Green's formula, we obtain
\[
    \frac{M}{N}
    = \tau + \frac{1}{4\pi N^2}
    \int_{\Gamma_\tau}\partial_n
    \Bigl(\Lambda_{2,\tau}-\Theta_2
    +\frac{\Delta\sigma}{3\Delta Q}\Bigr)\ud s
    + O(N^{-3}).
\]
Since $M/N=\tau$ and the asymptotic coefficients are independent
of $N$, the boundary integral must vanish.
On the other hand, by the bulk expansion~\eqref{eq:bulk one-point function} and Proposition~\ref{prop:existence and uniqueness}, the function
\[
    \Lambda_{2,\tau}-\Theta_2+\frac{\Delta\sigma}{3\Delta Q}
\]
extends harmonically to $\C\sm S_\tau$ with at most logarithmic
growth at infinity.
The vanishing of the boundary integral therefore implies that this harmonic extension is bounded.
\end{rem}

The representation~\eqref{eq:Theta 2 simplify} separates the contributions relevant to the two deformations considered below.
For the shape deformation, the test function is harmonic in a neighbourhood of the droplet, so all terms involving $\Delta f$ vanish, and the coefficient of $N^{-2}$ is determined by the boundary values of $\Lambda_{2,\tau}-\Theta_2$.
For the density deformation, the Neumann jump $\partial_n(\P_\tau f-f)$ vanishes on the boundary, so the contribution involving $\Lambda_{2,\tau}-\Theta_2$ disappears.
Consequently, its explicit expression for general potentials is not required.

\subsection{Proof of Theorem~\ref{thm: free energy exp}; simply connected case} \label{subsec:proof of free energy for simply}
 
In this subsection, we prove Theorem~\ref{thm: free energy exp} for simply connected droplets by combining the deformation identity~\eqref{eq:deform free energy} and the linear-statistics expansion in Corollary~\ref{Cor_linear stat explicit} with the conformal geometric computations from Section~\ref{sec:preliminaries}.

To prove \eqref{eq:free energy simply}, we may assume without loss of generality that $\area S=\pi$, so that the droplet has the same area as the unit disc.
Indeed, for $\lambda>0$, consider the rescaled potential $ \wt{Q}(z):=Q(\lambda z).$ 
A change of variables gives
\[
    \log \ZZ_N(\wt{Q})
    =\log \ZZ_N(Q)-N(N+1)\log\lambda,
\]
and the corresponding droplet is $\wt{S}=\lambda^{-1}S$.
The right-hand side of \eqref{eq:free energy simply}
transforms in exactly the same way under this dilation.
Thus, choosing $\lambda=\sqrt{\area S/\pi}$ reduces
the proof to the case $\area S=\pi$.

Similarly, adding a constant to the external potential
does not affect the validity of \eqref{eq:free energy simply}.
Indeed, for any $\ell\in\R$, the equilibrium measure
is unchanged, and
\[
    \log \ZZ_N(Q+\ell)=\log \ZZ_N(Q)-\ell N^2,
    \qquad
    I_{Q+\ell}[\mu_{Q+\ell}]
    =I_Q[\mu_Q]+\ell.
\]
Hence both sides of \eqref{eq:free energy simply}
change by the same term $-\ell N^2$.

\subsubsection{Deformation of the shape; proof of \eqref{eq:free energy simply} for the Hele--Shaw type potential}
\label{subsec:simply shape deform}

We first deform the reference Ginibre potential $Q^{\rm Gin}$ into a Hele-Shaw type potential $Q$.
Note that the assumptions $\area S=\pi$ and $\Delta Q\equiv1$ imply that $\sigma\equiv0$ in a neighbourhood of $S$.
We thus consider a deformation that preserves the uniform
equilibrium density while changing the geometry of the droplet.

The key observation is that, within this class of potentials, the free energy can be regarded as a functional of the exterior conformal map of the droplet, rather than of the external potential itself.

The following lemma ensures that every sufficiently regular droplet can be realised by a potential of this type. This is based on the classical Schwarz-function construction of external potentials associated with analytic curves; see e.g. \cite[Section~6.6]{Bal10}. 
While the idea is classical, we include the proof for completeness, particularly to ensure that it applies under the assumptions on the potential considered here.
Recall that the modified Robin constant $\ell$ is defined through the Euler--Lagrange condition \eqref{eq:EL condition}.

\begin{lem}
\label{lem:Hele-Shaw realisation}
Let $D$ be a Jordan domain of area $\pi$ with real-analytic regular boundary.
Then there exists a $1$-admissible off-critical Hele-Shaw type potential $Q$ whose droplet is $\bar D$ and which satisfies $\Delta Q\equiv1$ in a neighbourhood of $\bar D$, and the modified Robin constant $\ell\in\R$ can be prescribed arbitrarily. 

Moreover, suppose that $\{D_t\}_{t\in [0,1]}$ is a smooth family of simply connected domains such that the exterior conformal maps $\psi_t:\D^* \to \wh{\C}\sm\overline{D}_t$ extend conformally to a common domain $\{|w|>1-\delta_0\}$.
Then we may choose the associated potentials $Q_t$ so that $\{Q_t\}_{t\in [0,1]}$ is a uniform family in the sense of~\cite[p.~369]{HW21}.
\end{lem}

\begin{proof}
We use the Euler--Lagrange characterisation \eqref{eq:EL condition} in the reverse direction, starting from the prescribed probability measure
$\one_{\bar{D}}\ud A$.
For a prescribed constant $\ell\in\R$, define the candidate equilibrium potential
\begin{equation}
    \label{def of Hele-Shaw Qcheck}
    \check Q(z):=\int_D\log|z-\zeta|^2\,\ud A(\zeta)+\ell.
\end{equation}
This is the expression in \eqref{def of check Q main} corresponding to the desired droplet $\bar D$ and density $\Delta Q\equiv1$.
We shall construct $Q$ to agree with $\check Q$ on $\bar D$ and strictly dominate it elsewhere.

We claim that the restriction $\check Q|_D$ extends real-analytically across $\partial D$.
By the Cauchy--Green formula,
\[
    \partial\check Q(z)
    =\bar z-\frac{1}{2\pi i}
    \int_{\partial D}\frac{\bar\zeta}{\zeta-z}\,\ud\zeta,
    \qquad z\in D. 
\] 
Let $\phi:\wh{\C}\sm\bar D\to\D^*$ be the normalised exterior conformal map, and let $\psi=\phi^{-1}$.
Since $\partial D$ is real-analytic and regular, both maps extend conformally across their respective boundaries. The Schwarz function
\[
    \mathsf S(z)
    :=\overline{\psi\bigl(1/\overline{\phi(z)}\bigr)}
\]
is therefore holomorphic in a neighbourhood of $\partial D$
and satisfies $\mathsf S(z)=\bar z$ for $z\in\partial D$.

Thus, replacing $\bar\zeta$ by $\mathsf S(\zeta)$ and moving the contour $\partial D$ slightly outward to a positively oriented Jordan curve $\gamma$, we obtain
\[
    \partial\check Q(z)
    =\bar z-\frac{1}{2\pi i}
    \int_\gamma\frac{\mathsf S(\zeta)}{\zeta-z}\,\ud\zeta,
    \qquad z\in D.
\]
The contour integral is holomorphic in the simply connected domain $\interior\gamma$ and hence admits a holomorphic primitive. We may therefore choose a real-valued real-analytic potential $Q$ satisfying
\[
    \partial Q(z)
    =\bar z-\frac{1}{2\pi i}
    \int_\gamma\frac{\mathsf S(\zeta)}{\zeta-z}\,\ud\zeta,
    \qquad z\in\interior\gamma,
\]
and, by adjusting the additive constant, $Q=\check Q$ on $D$.
It follows immediately that $\Delta Q\equiv1$ on
$\interior\gamma$, so $Q$ is of Hele-Shaw type there.

We next verify that $Q>\check Q$ just outside $\bar D$.
The same contour calculation gives $\partial(Q-\check Q)=\bar z-\mathsf S(z)$ in an exterior neighbourhood of $\partial D$, so the difference is real-analytic up to the boundary from the exterior.
Since $\check Q$ is $C^1$ across $\partial D$ and harmonic outside $\bar D$, the Taylor expansion of $Q-\check{Q}$ in the outward normal direction reads 
\begin{equation}
    \label{eq:quadratic Q-Qcheck}
    (Q-\check Q)(z_0+X\n(z_0))
    =2X^2+O(X^3),
    \qquad X\downarrow0,
\end{equation}
uniformly for $z_0\in\partial D$. 
After moving $\gamma$ closer to $\partial D$ if necessary, we thus have $Q>\check Q$ on $\interior\gamma\sm\bar D$.

Finally, since $\area D=\pi$, we have $\check Q(z)=2\log|z|+\ell+O(|z|^{-1})$ as $z\to\infty$.
We can therefore choose a smooth function on $\C$ that strictly dominates $\check Q$ and equals $|z|^2$ near infinity, by adding a sufficiently large nonnegative compactly supported bump to $|z|^2$.
Interpolating between the local potential $Q$ and this function using a smooth cutoff, we obtain a global extension, still denoted by $Q$, that is unchanged near $\bar D$, strictly dominates $\check Q$ on $\C\sm\bar D$, and equals $|z|^2$ near infinity.

The resulting potential is $1$-admissible, and the Euler--Lagrange condition \eqref{eq:EL condition} gives $\ud\mu_Q=\one_{\bar{D}} \ud A$ and $S_Q=\bar D$. The regularity of $\partial D$, the identity $\Delta Q\equiv1$ near $\bar D$, and the strict inequality outside $\bar D$ also ensure off-criticality.
Thus, $\check Q$ is indeed the equilibrium potential of $Q$, and \eqref{def of Hele-Shaw Qcheck} shows that its modified Robin constant is the prescribed value $\ell$. 

We turn to the last assertion concerning membership in a uniform family where the smooth family of simply connected domains $\{D_t\}_{t\in [0,1]}$ and their normalised exterior conformal maps $\{\psi_t\}_{t\in [0,1]}$ are given.
Based on the construction above, let $Q_t$ be a Hele-Shaw type external potential corresponding to $D_t$.
Borrowing the notations from~\cite{Hed24}, we consider the Hermitian-analytic polarisation $R^\diamond_t(w,u)$ of the effective potential $R_t=(Q_t-\breve{Q}_t)\circ\psi_t$.
By definition, $R^\diamond_t(w,u)$ is holomorphic in $(w,\bar{u})$ with characterising property
\[
    R^\diamond_t(w,w) = R_t(w) = (Q_t-\breve{Q}_t)(\psi_t(w)).
\]
Here, the polarisation is well-defined whenever $w$ and $u$ are both near the unit circle and close to one another.

We claim that the polarisation can be expressed as
\begin{equation}\label{eq:Rdiamond}
    R^\diamond_t(w,u)=\int_{1/\bar{u}}^w \psi_t'(\eta)\bigl(\overline{\psi_t(u)}-\psi_t^*(1/\eta)\bigr) \ud\eta,
\end{equation}
where we use the notation $\psi^*_t(\eta) =\overline{\psi_t(\bar{\eta})}$.
Indeed, the diagonal restriction $R_t(w)=R^\diamond_t(w,w)$ vanishes along the unit circle, and its complex gradient is given by
\[
    \partial R_t(w)=\partial_w R^\diamond_t(w,u)\big\vert_{u=w}=
    \psi_t'(w)\big(\overline{\psi_t(w)}-\psi_t^*(1/w)\big)
\]
which also vanishes along the unit circle.
Furthermore, the Laplacian of the restriction is given by
\[
    \Delta R_t(w)=\partial_w \bar\partial_u R^\diamond (w,u)\big\vert_{u=w}
    =|\psi_t'(w)|^2,
\]
which coincides with the Laplacian of $(Q_t-\breve{Q}_t)\circ\psi_t$.
Taken together, this verifies~\eqref{eq:Rdiamond}.

To check that \(Q_t\) belong to a uniform family, we should analyse the local behaviour of the polarisation $R_t^\diamond$ and of the function $R_t^\sharp(w,u):=R^\diamond_t(w,u)/(1-w\bar{u})^2$ around the unit circle. 
Since
\[
    R_t^\sharp (w,w)=\frac12|\psi_t'(w)|^2,\qquad w\in \T,
\]
and $\{\psi_t\}_{t\in[0,1]}$ extends conformally to a common domain $\{|w|>1-\delta_0\}$, it is evident that the three functions $R_t^\diamond$, $R_t^\sharp$ and $1/R_t^\sharp$ are uniformly bounded on some fixed diagonal annulus
\[
    \wh{\A}_{\sigma,\rho}=\{(w,u): 1/\rho\le |w|,|u|\le \rho,\; |w-u|\le \sigma\}, \qquad \rho>1,\; \sigma>0. 
\]
This is precisely the local condition in the definition of a uniform family in~\cite[p.~369]{HW21}.
Hence, $\{Q_t\}_{t\in [0,1]}$ constitutes a uniform family.
We omit the details of these verifications. 
\end{proof}

We now consider a Hele-Shaw type potential $Q$ satisfying
$\Delta Q\equiv1$ in a neighbourhood of its simply connected
droplet $S$, with $\area S=\pi$.
Let $\psi:\D^*\to\wh{\C}\sm S$ be the normalised exterior
conformal map.
 
We introduce a smooth family of exterior conformal maps 
$\{\psi_t\}_{t\in[0,1]}$ connecting the identity map to $\psi$, governed by a Loewner--Kufarev type equation
\begin{equation}
    \label{eq:Loewner Kufarev deformation}
    \frac{\ud}{\ud t}\psi_t(w)     =w\psi_t'(w)P(t,w),  \qquad t\in[0,1],\quad w\in\D^*,
\end{equation}
with $\psi_0(w)=w$ and $\psi_1(w)=\psi(w)$.
The maps $\psi_t$ extend conformally to a common neighbourhood of $\overline{\D}^*$, and $P(t,w)$ is smooth in $t$ and holomorphic in $w$ on this neighbourhood.

We define corresponding evolving domains by
\begin{equation}
    D_t:=\wh{\C}\sm\psi_t(\bar{\D}^*),
    \qquad t\in[0,1].
\end{equation}
Then $D_0=\D$ and $D_1=\interior S$.
By incorporating a suitable dilation into the deformation,
we may further impose the area-preserving condition
\[
    \area D_t=\pi,
    \qquad t\in[0,1].
\]

The existence of such a smooth family with the stated regularity
follows from the construction below.
As in the proof of~\cite[Lemma~2]{MV16}, we use level curves of the exterior Green function $\log|\psi^{-1}|$, but here rescale them to preserve the area.
Set
\[
    \psi_t(w) = c_t\,t\,\psi(w/t),\qquad 0<t\le1,
\]
where $c_t>0$ is chosen so that $\area D_t=\pi$.
The Laurent expansion of $\psi$ at infinity shows that $c_t$
depends smoothly on $t$ and that the family extends smoothly
to $t=0$, with $\psi_0(w)=w$, while $\psi_1(w)=\psi(w)$. 
If $\psi$ extends conformally to $\{|w|>r\}$ for some $0<r<1$,
then every $\psi_t$ extends conformally to this same domain.
Finally, setting $P(t,w)=\dot\psi_t(w)/(w\psi_t'(w))$
gives~\eqref{eq:Loewner Kufarev deformation}
with the stated regularity.
Note that normal velocity defined in \eqref{def of normal velocity}
is then given by
\[
    v_n(z)=|\psi_t'(w)|\re P(t,w),
    \qquad z=\psi_t(w)\in\partial D_t,\quad |w|=1. 
\]
Unlike in the classical Loewner--Kufarev evolution, the normal velocity is not required to be positive.

By Lemma~\ref{lem:Hele-Shaw realisation}, we may associate with each $D_t$ a Hele-Shaw type potential $Q_t$ whose droplet is $\bar D_t$, with $\Delta Q_t\equiv1$ near $\bar D_t$ and vanishing modified Robin constant.
Using the Schwarz-function construction in the proof of the lemma, we can choose these potentials to depend smoothly on $t$.

Note that by applying the deformation identity
\eqref{eq:deform free energy}, we have 
\begin{equation} \label{variation from Ginibre to Hele-Shaw}
  \log\ZZ_N(Q_1)-\log\ZZ_N(Q_0)
    =-N\int_0^1
    \mathbb E_N^{(t)}[\Tr\dot Q_t]\,\ud t.
\end{equation}
The following lemma identifies the asymptotic expansion of the linear statistic appearing in the deformation identity in terms of the variations of the equilibrium energy and the Liouville action. Recall that $g^H=g$ on $S$ and $g^H=\P_1g$ on $\C \sm S$. We understand $\partial_n g^H$ as one-sided normal derivative, which is identical to $\partial_n \P_1 g$.

\begin{lem}[Variation from Ginibre to Hele-Shaw potentials] 
Let $\{\psi_t\}_{t\in[0,1]}$ and $\{Q_t\}_{t\in[0,1]}$ be the deformation families constructed above.
Then, for each $t\in[0,1]$, we have
\begin{equation}
    \label{eq:dot Q linear stat Hele-Shaw}
    \frac{1}{N}\mathbb{E}_N^{(t)}[\Tr \dot{Q}_t] = \frac{\ud }{\ud t}I_{Q_t}[\mu_{Q_t}] -\frac{1}{N^2}\frac{1}{24}\frac{\ud }{\ud t}\SS[\psi_t] +O(N^{-3}).
\end{equation}
\end{lem}

\begin{proof}
Fix $t\in[0,1]$ and set $f=\dot Q_t$. 
Since $\Delta Q_t\equiv1$ in a neighbourhood of the evolving droplet throughout the deformation, $f$ is harmonic in a neighbourhood of $\bar D_t$.
Differentiating $Q_t=\check Q_t$ along the moving boundary, and using $\nabla(Q_t-\check Q_t)=0$ there, gives $f=\partial_t\check {Q}_t$ on $\partial D_t$.
Moreover, since the area of $D_t$ is constant,
\[
    \frac{\ud }{\ud t}\check{Q}_t(z) = \frac{\ud }{\ud t}\Bigl(\log |z|^2 +O(1)\Bigr) = O(1), \quad z\to\infty,
\]
so $\partial_t\check Q_t$ is bounded and harmonic in the exterior
with boundary values $f$.
Thus, $f^H=  \partial_t\check Q_t$ and $\P_1f= \partial_t\breve Q_t$.

Next, as in Lemma~\ref{lem:moving boundary}, differentiating the boundary identity
\[
\partial_n(Q_t-\breve{Q}_t)(z_t)=0, \quad z_t\in \partial D_t
\]
along the moving boundary yields 
\begin{equation}
    \label{eq:Neumann jump Hele-Shaw}
\partial_n(f^H-f)(z)=  \partial_n (\partial_t\breve{Q}_t-\partial_tQ_t)(z) = v_n(z) \partial_n^2 (Q_t-\breve{Q}_t)(z) = 4v_n(z), \quad z\in \partial D_t,
\end{equation}
where the last equality follows from \eqref{eq:quadratic Q-Qcheck}.

We now apply the linear statistics expansion \eqref{eq:linear stat formula}.
Under the normalisation~\eqref{eq:Theta2 normalisation}, we have $\Theta_2\equiv 0$.
Using \eqref{eq:Theta 2 simplify}, and the identity $\sigma_t=\frac12\log\Delta Q_t=0$ near $\bar D_t$, we obtain
\begin{align*}
\begin{split}
    \frac{1}{N}\mathbb{E}_N^{(t)}[\Tr f] &= \int_{\bar{D}_t} f \Delta Q_t \ud A +\frac{1}{N}\biggl(\frac{1}{8\pi}\int_{\partial D_t}\partial_n f \ud s\biggr)\\
    &\quad +\frac{1}{N^2}\biggl(\frac{1}{4\pi}\int_{\partial D_t}
    \Lambda_{2, 1}
    \partial_n(f^H-f)+\frac{\kappa}{6}\frac{\Delta f}{\Delta Q_t}+\frac{\partial_n \Delta f}{8\Delta Q_t}\ud s \biggr) +O(N^{-3}),\\
    &= \int_{\C} \dot{Q}_t \ud \mu_{Q_t} + \frac{1}{N^2}\frac{1}{\pi}\int_{\partial D_t} \Lambda_{2, 1} v_n\ud s +O(N^{-3}),
\end{split}
\end{align*}
where we used $\Delta f=0$ near $\bar D_t$,
$\Delta Q_t\equiv1$, \eqref{eq:Neumann jump Hele-Shaw}
and Green's formula
\[
    \int_{\partial D_t}\partial_n f\,\ud s
    =4\pi\int_{D_t}\Delta f\,\ud A=0.
\] 
 
To identify the leading term, we differentiate the equilibrium energy, using $\mu_{Q_t}=\one_{\bar D_t}\ud A$, to obtain
\[
    \frac{\ud }{\ud t}I_{Q_t}[\mu_{Q_t}] = \frac{1}{\pi}\int_{\partial D_t}\biggl(\int_\C \log \frac{1}{|z-\zeta|^2} \ud\mu_{Q_t}(\zeta)+ Q_t(z)\biggr) v_n(z)\ud s(z) + \int_{\C}\dot{Q}_t(z)\ud \mu_{Q_t}(z)=\int_{\C}\dot{Q}_t(z)\ud \mu_{Q_t}(z)
\]
by the Euler--Lagrange condition \eqref{eq:EL condition} and our choice of vanishing modified Robin constant.
This gives the leading term in \eqref{eq:dot Q linear stat Hele-Shaw}.
Finally,~\eqref{eq: Lambda - Theta Hele-Shaw} gives 
\[
\Lambda_{2,1}(z)= \frac{1}{12}(\kappa(z)^2- \re (\n^2(z)\{\phi_t, z\})), \quad z\in \partial D_t,
\]
and the variational formula for the Liouville action \eqref{eq:Liouville variational} identifies the $N^{-2}$ term.
This completes the proof of formula \eqref{eq:dot Q linear stat Hele-Shaw}.
\end{proof}

Since the maps $\psi_t$ extend conformally to a common neighbourhood of $\T$ and depend smoothly on $t$, 
we obtain uniform error in~\eqref{eq:dot Q linear stat Hele-Shaw} among $t\in[0,1]$; cf.~Lemma~\ref{lem:Hele-Shaw realisation} and Remark~\ref{rem:uniform error}.
Integrating the deformation identity \eqref{eq:deform free energy}, we therefore obtain
\[
    \log \ZZ_N(Q_1)-\log \ZZ_N(Q_0) = -(I_{Q_1}[\mu_{Q_1}] -I_{Q_0}[\mu_{Q_0}])N^2 + \frac{1}{24}(\SS[\psi_1]-\SS[\psi_0]) + O(N^{-1}).
\]

It remains to relate the endpoint potentials to the original potential $Q$ and the Ginibre reference potential $Q^{\rm Gin}$.
By the construction in the proof of Lemma~\ref{lem:Hele-Shaw realisation}, the potentials $Q_1$ and $Q$ differ by an additive constant in a neighbourhood of their common droplet $S=\bar D_1$.
The same holds for $Q_0$ and $Q^{\rm Gin}$, whose common droplet is the unit disc. Thus, applying the localisation result in Lemma~\ref{lem:localisation} and accounting for these additive constants, we may transfer the expansion from $Q_0$ and $Q_1$ to $Q^{\rm Gin}$ and $Q$, respectively.

Combining this with the reference free energy expansion \eqref{eq:Gin free energy asymp}, and noting that $\sigma\equiv0$ near $S$, we conclude that \eqref{eq:free energy simply} holds for Hele-Shaw type
potentials, with
\[
    \int_\C \sigma \ud \mu_Q=0, \qquad \FF_0[Q] = \frac{1}{24}\SS[\psi].
\]

\subsubsection{Deformation of the density; proof of \eqref{eq:free energy simply}}
\label{subsec:deform density}

Having established the free energy expansion for Hele-Shaw type potentials, we now extend it to general external potentials by deforming the equilibrium density while keeping the droplet fixed.

Let $Q$ be a $1$-admissible, off-critical external potential with a simply connected droplet $S$ of area $\pi$.
By Lemma~\ref{lem:Hele-Shaw realisation}, we may choose a Hele-Shaw type potential $Q_0$ with the same droplet $S$ and the same modified Robin constant as $Q$.
By Lemma~\ref{lem:localisation}, we may further assume that $Q_0-Q$ is bounded near infinity, since this modification changes the free energy $\log\ZZ_N(Q_0)$ by at most an exponentially small error.

We then consider the linear interpolation
\begin{equation}
    \label{def of non Hele-Shaw deform}
    Q_t=(1-t)Q_0+tQ, \qquad t\in[0,1],
\end{equation}
which connects the Hele-Shaw reference potential $Q_0$ to the target potential $Q_1=Q$.

By the linearity of the equilibrium potentials and the choice of a common modified Robin constant, we have
\[
    \check Q_t=(1-t)\check Q_0+t\check Q.
\]
Consequently, the Euler--Lagrange condition \eqref{eq:EL condition} shows that all $Q_t$ share the same droplet $S$, with equilibrium measures
\[
    \ud\mu_{Q_t}
    =(1-t)\ud\mu_{Q_0}+t\ud\mu_Q
    =\bigl((1-t)+t\Delta Q\bigr)\one_S\,\ud A.
\]

As before, the deformation identity~\eqref{eq:deform free energy} gives
\begin{equation}
    \label{variation from Hele-Shaw to general}
    \log \ZZ_N(Q_1)-\log \ZZ_N(Q_0)
    =-N\int_0^1 \mathbb{E}_N^{(t)}[\Tr \dot{Q}_t]\,\ud t.
\end{equation}
Although this identity has the same form as \eqref{variation from Ginibre to Hele-Shaw}, the deformation is now given by \eqref{def of non Hele-Shaw deform}, which keeps the droplet fixed while varying the equilibrium density.
It remains to identify the large-$N$ expansion of the linear statistic on the right-hand side of \eqref{variation from Hele-Shaw to general}.
For this purpose, we write $\sigma_t:=\frac12\log\Delta Q_t$.

\begin{lem}[Variation from Hele-Shaw to general potentials]
Let $\{Q_t\}_{t\in[0,1]}$ be the deformation family defined in \eqref{def of non Hele-Shaw deform}.
Then, for each $t\in[0,1]$, we have
\begin{equation}
    \label{eq:linear stat non Hele-Shaw}
    \frac{1}{N}\mathbb{E}_N^{(t)}[\Tr \dot{Q}_t] = \frac{\ud }{\ud t}I_{Q_t}[\mu_{Q_t}] +\frac{1}{N}\frac{\ud }{\ud t}\biggl(\int_\C \sigma_t \ud \mu_{Q_t}\biggr) -\frac{1}{N^2} \frac{\ud }{\ud t}\FF_0[Q_t] + O(N^{-3}).
\end{equation}
\end{lem}

\begin{proof}
Set $f:=\dot Q_t=Q_1-Q_0$, which is bounded and independent of $t\in[0,1]$.
Since both equilibrium measures have total mass one, we have
\begin{equation}
\label{eq:mass conserv}
    \int_S\Delta f\ud A= \int_S\Delta Q_1\ud A-\int_S \Delta Q_0\ud A = \int_\C \ud \mu_{Q_1}-\ud \mu_{Q_0}=0.
\end{equation}
Moreover, since $Q_0$ and $Q_1$ have the same modified Robin constant, $\check Q_1-\check Q_0$ is harmonic and bounded on $\C\sm S$, with boundary values $f$.
Consequently, the exterior harmonic extension of $f$ is given by $f^H=\check Q_1-\check Q_0$.
In particular, the Euler--Lagrange equality \eqref{eq:EL condition} and the matching of first derivatives on $\partial S$ yield
\begin{equation}
\label{eq:Neumann jump non Hele-Shaw}
    \partial_n (f^H-f) = \partial_n (\breve{Q}_1-Q_1) - \partial_n(\breve{Q}_0- Q_0) = 0, \quad \text{on } \partial S.
\end{equation}
Note also that 
\begin{equation} \label{eq:derivative of sigma_t}
    \frac{\ud }{\ud t}\sigma_t = \frac{1}{2}\frac{\ud }{\ud t}\log \Delta Q_t = \frac{\Delta f}{2\Delta Q_t}.  
\end{equation} 

We are now ready to apply the linear statistics expansion
\eqref{eq:linear stat formula}.
Using the simplification \eqref{eq:Theta 2 simplify}, together with the mass conservation identity \eqref{eq:mass conserv} and the vanishing Neumann jump \eqref{eq:Neumann jump non Hele-Shaw}, we obtain
\begin{align}
\label{eq:linear stat non Hele-Shaw 2}
\begin{split}
  &  \frac{1}{N}\mathbb{E}_N^{(t)}[\Tr f] = \int_{S} f \Delta Q_t \ud A +\frac{1}{N}\biggl(\int_S f \Delta \sigma_t \ud A + \frac{1}{4\pi}\int_{\partial S} f\partial_n(\sigma^H_t-\sigma_t) \ud s\biggr)\\
    &\qquad \qquad +\frac{1}{N^2}\biggl(\int_S \frac{\Delta \sigma_t}{3\Delta Q_t}\Delta f \ud A + \frac{1}{4\pi}\int_{\partial S} \frac{\Delta f}{\Delta Q_t} \Bigl(\frac{1}{2}\partial_n \sigma_t^H -\frac{7}{12}\partial_n \sigma_t +\frac{\kappa}{6}\Bigr) +\frac{\partial_n \Delta f}{8\Delta Q_t}\ud s\biggr) +O(N^{-3}).
\end{split}
\end{align}
We now identify the coefficients in \eqref{eq:linear stat non Hele-Shaw 2} with the corresponding variations of the equilibrium energy and the entropy contribution.

First, differentiating the equilibrium energy and using
the Euler--Lagrange equality, we obtain
\[
    \frac{\ud}{\ud t}I_{Q_t}[\mu_{Q_t}]
    =\int_S f\Delta Q_t\,\ud A
    +\int_S (Q_t-\check Q_t)\Delta f\,\ud A
    +\ell\int_S\Delta f\,\ud A
    =\int_S f\Delta Q_t\,\ud A,
\]
where the last equality follows from \eqref{eq:mass conserv} and $Q_t=\check Q_t$ on $S$. 
This identifies the leading term in \eqref{eq:linear stat non Hele-Shaw}.

For the coefficient of $N^{-1}$, observe that 
\[
    \frac{\ud }{\ud t}\biggl( \int_\C \sigma_t \ud \mu_{Q_t}\biggr) = \int_S
    \frac{\ud }{\ud t}(\sigma_t \Delta Q_t) \ud A = \int_S (\sigma_t \Delta f + \frac{1}{2}\Delta f) \ud A= \int_S \sigma_t \Delta f \ud A,
\]
where we used \eqref{eq:mass conserv}. 
On the other hand, the coefficient of $1/N$ in \eqref{eq:linear stat non Hele-Shaw 2} can be rewritten, using Green's formula, as
\[
    \int_S f \Delta \sigma_t \ud A + \frac{1}{4\pi}\int_{\partial S} f\partial_n(\sigma^H_t-\sigma_t) \ud s 
    = \int_S \sigma_t \Delta f \ud A + \frac{1}{4\pi}\int_{\partial S} f\partial_n \sigma_t ^H- \sigma_t\partial_n f \ud s. 
\] 
Since $f^H$ and $\sigma_t^H$ are bounded harmonic functions on $\C\sm S$, Green's identity in the exterior domain gives
\[
    \frac{1}{4\pi}\int_{\partial S} f\partial_n \sigma_t ^H- \sigma_t\partial_n f \ud s= \frac{1}{4\pi}\int_{\partial S} \sigma_t \partial_n (f^H-f)\ud s =0,
\]
where the last equality follows from \eqref{eq:Neumann jump non Hele-Shaw}. This establishes the coefficient of $N^{-1}$ in \eqref{eq:linear stat non Hele-Shaw}.

It remains to identify the coefficient of $N^{-2}$.
Since the droplet $S$ is fixed throughout the deformation, the Liouville action appearing in $\FF_0[Q_t]$ is independent of $t$.
Differentiating the remaining terms in $\FF_0[Q_t]$ and using \eqref{eq:derivative of sigma_t}, we obtain
\begin{align*}
    -\frac{\ud }{\ud t}\FF_0[Q_t]
    &=\frac{1}{12\pi}\int_{\partial S} \frac{\Delta f}{2\Delta Q_t}\kappa \ud s - \frac{1}{3}\int_S \re \Bigl(\partial \sigma_t \bar{\partial} \frac{\Delta f}{\Delta Q_t}\Bigr) \ud A +\frac{1}{8\pi}\int_{\partial S} \frac{\Delta f}{\Delta Q_t}\partial_n \sigma_t^H \ud s +\frac{1}{32\pi}\int_{\partial S} \partial_n \Bigl(\frac{\Delta f}{\Delta Q_t}\Bigr)\ud s\\
    &= \int_S \frac{\Delta \sigma_t}{3\Delta Q_t}\Delta f\ud A +\frac{1}{4\pi}\int_{\partial S}
    \frac{\Delta f}{\Delta Q_t}\Bigl(\frac{1}{2}\partial_n \sigma_t^H-\frac{7}{12}\partial_n \sigma_t  + \frac{\kappa}{6}\Bigr) +\frac{\partial_n \Delta f}{8\Delta Q_t} \ud s,
\end{align*}
where we have used Green's formula together with 
\[
    \partial_n  \Bigl(\frac{\Delta f}{\Delta Q_t}\Bigr) = \frac{\partial_n \Delta f}{\Delta Q_t} -\frac{\Delta f}{(\Delta Q_t)^2} \partial_n (e^{2\sigma_t}) = \frac{\partial_n \Delta f}{\Delta Q_t} - 2\frac{\Delta f}{\Delta Q_t}\partial_n \sigma_t.
\]
Comparing this expression with the coefficient of $N^{-2}$
in \eqref{eq:linear stat non Hele-Shaw 2} completes the proof of
\eqref{eq:linear stat non Hele-Shaw}.
\end{proof}

As before, the error term in~\eqref{eq:linear stat non Hele-Shaw} is uniform for $t\in[0,1]$ by Remark~\ref{rem:uniform error}, since both the test function $f$ and the droplet are independent of $t$, while the external potential varies linearly in $t$.
Integrating the deformation identity \eqref{variation from Hele-Shaw to general}, we obtain
\[
    \log \ZZ_N(Q)- \log \ZZ_N(Q_0) = -(I_{Q}[\mu_{Q}] - I_{Q_0}[\mu_{Q_0}])N^2 - \biggl(\int_\C \sigma \ud \mu_{Q} -\int_\C \sigma_0 \ud \mu_{Q_0}\biggr)N  + \FF_0[Q]-\FF_0[Q_0] + O(N^{-1}).
\]
Since $Q_0$ is a Hele-Shaw type potential, the expansion \eqref{eq:free energy simply} has already been established for $Q_0$.
Combining this with the identity above completes the deformation argument for general potentials. 

Repeating the deformation procedure with arbitrarily large $k_0$
yields a full asymptotic expansion of the free energy in powers
of $1/N$ beyond the constant term.
More precisely, the reference free energy~\eqref{eq:Gin free energy asymp}
admits such an expansion by virtue of the asymptotic expansion
of the Barnes $G$-function (see~\cite[Eq.~(5.17.5)]{NIST})
\begin{equation}\label{eq:Barnes G asymp}
    \log G(z+1) = \frac{z^2\log z}{2}-\frac{3}{4}z^2 +\frac{\log(2\pi)}{2}z -\frac{\log z}{12} + \zeta'(-1) + \sum_{k=1}^\infty \frac{B_{2k+2}}{4k(k+1)}\frac{1}{z^{2k}}, \quad z\to\infty. 
\end{equation} 
On the other hand, Proposition~\ref{prop:full linear statistics} provides an asymptotic expansion in powers of $1/N$ with an error term $O(N^{-k_0})$ for arbitrarily large $k_0$, uniformly along the deformation paths.
Integrating these expansions along the deformation paths then yields the asserted full asymptotic expansion.
\qed

\section{Global asymptotic expansions of the one-point function and linear statistics}
\label{sec:density proof}

In this section, we establish the asymptotic results used in the proof of Theorem~\ref{thm: free energy exp} for simply connected droplets.
Specifically, we prove the uniform one-point asymptotics, compute the first few asymptotic coefficients, and derive the resulting expansion of linear statistics.
The dependencies among these results and the organisation of their proofs are summarised in Figure~\ref{fig:proof-roadmap}.

\subsection{Solution of the approximate potential problem}
\label{subsec:lemma solution}

In this subsection, we prove Proposition~\ref{prop:existence and uniqueness}.
The main idea is to reduce Problem~\ref{prob:U tau} to a system of algebraic relations on $\interior S_{\tau_0+\epsilon}\sm S_{\tau_0-\epsilon}$, while carefully keeping track of the domains of real-analyticity.
We assume that $K_\epsilon$ and $W_\epsilon$ satisfy \eqref{eq: cond K eps} and~\eqref{eq: cond W eps}, respectively, where $\epsilon\in(0,\frac{\epsilon_0}{2}]$ will be chosen sufficiently small in the course of the proof.

We first restrict our attention to the annular region $S_{\tau_0+\epsilon}\sm\interior S_{\tau_0-\epsilon}$, temporarily suppressing the cut-off functions in the ansatz~\eqref{def of ansatz Utau}.
Recall that $\Theta$, $H_\tau$ and $G_\tau$ are defined by the expansions~\eqref{def of expansions of Theta H G h tau}.
We introduce the auxiliary function
\begin{equation}
\label{def of E tau}
    E_\tau:=H_\tau-\Theta-2V_\tau G_\tau
    =\sum_{k=0}^{k_0+2}N^{-k}E_{k,\tau}, \qquad   E_{k,\tau}=H_{k,\tau}-\Theta_k-2V_\tau G_{k,\tau}. 
\end{equation}

In the region where $\chi_+=1$ and $\chi_-=0$, taking the Laplacian of the ansatz~\eqref{def of ansatz Utau} and using the harmonicity of $H_\tau$, we obtain
\begin{equation}
\label{eq:Delta Utau}
    \Delta U_\tau = \Delta \Theta \frac{\erfc(\sqrt{N}V_\tau)}{2} +(N^2X_{-2,\tau} + N X_{-1,\tau} + X_{0,\tau})\frac{e^{-NV_\tau^2}}{\sqrt{\pi N}},
\end{equation}
where 
\begin{equation}
\label{def of Xtau}
\begin{cases}
    X_{-2,\tau} := - 2E_\tau V_\tau |\bar{\partial}V_\tau|^2,\\[2pt]
    X_{-1,\tau} := 2G_\tau |\bar{\partial} V_\tau|^2 + 2\re (\partial E_\tau \bar{\partial} V_\tau) + E_\tau \Delta V_\tau,\\[2pt] 
    \,\, X_{0,\tau} \,\,:= \Delta G_\tau.
\end{cases}
\end{equation}
Differentiating~\eqref{eq:Delta Utau} with respect to $\tau$ and recalling that $\Theta$ is independent of $\tau$, we find 
\begin{equation}
\label{eq:dtau Delta Utau}
    \partial_\tau \Delta U_\tau = \sqrt{\frac{N}{\pi}}(N^2 Y_{-2,\tau}+ NY_{-1,\tau} + Y_{0,\tau}+N^{-1}Y_{1,\tau}) e^{-NV_\tau^2},
\end{equation}
where 
\begin{equation}
\label{def of Ytau}
    \begin{cases}
        Y_{-2,\tau} := -X_{-2,\tau}(2V_\tau\partial_\tau V_\tau),\\[2pt]
        Y_{-1,\tau} := -X_{-1,\tau}(2V_\tau\partial_\tau V_\tau)+\partial_\tau X_{-2,\tau},\\[2pt]
      \,\,  Y_{0,\tau} \,\,:= -X_{0,\tau}(2V_\tau\partial_\tau V_\tau)+\partial_\tau X_{-1,\tau}-\Delta \Theta(\partial_\tau V_\tau),\\[2pt]
      \,\,  Y_{1,\tau} \,\, := \partial_\tau X_{0,\tau}.
    \end{cases}
\end{equation}
The functions $X_{k,\tau}$ and $Y_{k,\tau}$ themselves have truncated expansions in powers of $N^{-1}$. 
As before, $[N^{-j}]f$ denotes the coefficient of $N^{-j}$ in the expansion of $f$.

Using~\eqref{eq:dtau Delta Utau}, the first equation of Problem~\ref{prob:U tau} can be rewritten as
\begin{equation}
\label{eq:prob Ytau}
    N^2 Y_{-2,\tau} + N Y_{-1,\tau} + Y_{0,\tau} + N^{-1}Y_{1,\tau} = \frac{1}{\sqrt{2}}e^{h_\tau} + O(N^{-k_0-1}), \qquad \tau \in I_\epsilon.
\end{equation} 
Expanding $e^{h_\tau}$ in powers of $N^{-1}$ and comparing the coefficients of $N^{-j}$ for $j=-2,\ldots,k_0$, we obtain a system of $k_0+3$ coefficient equations.

We next rearrange~\eqref{eq:prob Ytau} in preparation for a semiclassical reformulation.
Substituting the definitions of $X_{k,\tau}$ and $Y_{k,\tau}$ and collecting terms, we obtain
\begin{equation}
\label{eq:reduc prob Ytau}
    N^2\Bigl(4E_\tau V_\tau^2(|\bar{\partial} V_\tau|^2 \partial_\tau V_\tau)\Bigr)- N\Bigl(4G_\tau V_\tau(|\bar{\partial} V_\tau|^2 \partial_\tau V_\tau)\Bigr) 
    -\Delta \Theta (\partial_\tau V_\tau) +\mathbf{Q}_\tau= \frac{1}{\sqrt{2}}e^{h_\tau} + O(N^{-k_0-1}),
\end{equation}
where $\mathbf{Q}_\tau \equiv \mathbf{Q}_\tau(\Theta,H_\tau,G_\tau)$ is the following $N$-dependent differential expression, linear in $(\Theta,H_\tau,G_\tau)$ for fixed $V_\tau$:
\begin{align}
\begin{split}
\label{def of Qtau}
    \mathbf{Q}_\tau &:= - N\Bigl((2\re (\partial E_\tau \bar{\partial}V_\tau) + E_\tau \Delta V_\tau) (2V_\tau \partial_\tau V_\tau)+\partial_\tau (2E_\tau V_\tau |\bar{\partial}V_\tau|^2) \Bigr)
    \\
    &\quad -\Delta G_\tau (2V_\tau \partial_\tau V_\tau) +\partial_\tau \Bigl(2G_\tau |\bar{\partial} V_\tau|^2 + 2\re (\partial E_\tau \bar{\partial} V_\tau) + E_\tau \Delta V_\tau\Bigr) + N^{-1}\partial_\tau \Delta G_\tau.
\end{split}
\end{align} 

To illustrate the solution procedure for~\eqref{eq:reduc prob Ytau}, we begin with the leading-order equations.
Comparing the coefficients of $N^2$ gives
\[
    E_{0,\tau} V_\tau^2 (|\bar{\partial}V_\tau|^2\partial_\tau V_\tau) =0, \quad \tau \in I_\epsilon.
\]
Recall that, for each $\tau\in I_\epsilon\subset I_{\epsilon_0/2}$, both $\bar{\partial}V_\tau$ and $\partial_\tau V_\tau$ are nowhere zero on $W_\epsilon\sm K_\epsilon\subset W_0\sm K_0$, while $V_\tau$ is not identically zero.
It follows that $E_{0,\tau}=0$ wherever $V_\tau\ne0$, and hence throughout the domain by real-analyticity. 
By the definition of $E_\tau$ in~\eqref{def of E tau}, it follows that 
\[
    0 =E_{0,\tau}= H_{0,\tau} - \Theta_0 - 2 V_\tau G_{0,\tau}, \quad \tau \in I_\epsilon.
\]
Evaluating the preceding identity and its normal derivative on $\Gamma_\tau$, and using $V_\tau=0$ there, we obtain
\begin{equation}
\label{eq:H0 Theta0-1}
    H_{0,\tau}-\Theta_0  =0 \quad \text{and} \quad \partial_n (H_{0,\tau}-\Theta_0) = 2\sqrt{2\Delta Q}G_{0,\tau}, \quad \text{on }\Gamma_\tau,\quad \tau \in I_\epsilon
\end{equation}
where we have used
\[
    \partial_n V_\tau = \sqrt{2\Delta Q} \quad \text{on }\Gamma_\tau,
\]
which follows from~\eqref{eq:Taylor V general}.

Next, comparing the coefficients of $N$ in~\eqref{eq:reduc prob Ytau} gives
\[
    (E_{1,\tau}V_\tau^2 -
    G_{0,\tau}V_\tau ) 
    (|\bar{\partial}V_\tau|^2\partial_\tau V_\tau) =0, \quad \tau \in I_\epsilon,
\]
where we have used $E_{0,\tau}=0$ to conclude that
$[N]\mathbf{Q}_\tau=0$. 
Since $|\bar{\partial}V_\tau|^2\partial_\tau V_\tau$ is nowhere zero, dividing by $V_\tau$ wherever it is nonzero and extending by continuity, we obtain
\begin{equation}
\label{eq:E1 G0}
    E_{1,\tau}V_\tau =G_{0,\tau},\quad \tau \in I_\epsilon.
\end{equation}
In particular, $G_{0,\tau}=0$ on $\Gamma_\tau$, since $V_\tau$ vanishes there. Thus~\eqref{eq:H0 Theta0-1} reduces to 
\begin{equation}
\label{eq:H0 Theta0-2}
    H_{0,\tau}-\Theta_0  =0 \quad \text{and} \quad \partial_n (H_{0,\tau}-\Theta_0) = 0, \quad \text{on }\Gamma_\tau, \quad \tau \in I_\epsilon.
\end{equation}

Since $H_{0,\tau}$ is harmonic and has the asymptotic behaviour 
\[
    H_{0,\tau}(z) = (\tau +a_0) \log |z|^2 + O(1), \quad z\to \infty,
\]
the Dirichlet condition in~\eqref{eq:H0 Theta0-2} gives 
\begin{equation*}
    H_{0,\tau}(z) = \P_\tau \Theta_0(z) + 2(\tau+a_0) \log |\phi_\tau(z)|,
\end{equation*}
where we recall that $\P_\tau\Theta_0$ denotes the bounded harmonic extension of $\Theta_0|_{\Gamma_\tau}$ to $\C\sm S_\tau$, together with
its harmonic continuation to the common boundary neighbourhood.
Substituting this representation into the Neumann condition
in~\eqref{eq:H0 Theta0-2}, we obtain 
\begin{equation}
\label{eq:H0 Neumann problem}
    \partial_n\bigl((\P_\tau-\mathbf{I})\Theta_0 \bigr) = -2(\tau+a_0) |\phi_\tau'| \quad \text{on }\Gamma_\tau.
\end{equation}
Here, we have used
\[
    \partial_n \log |\phi_\tau| = |\phi_\tau'|, \quad \text{on }\Gamma_\tau,
\]
which follows from~\eqref{eq:Taylor log phi}.

The Neumann-type equation~\eqref{eq:H0 Neumann problem} is representative of the equations arising in the solution
of~\eqref{eq:reduc prob Ytau}.
At leading order, we choose $\Theta_0=Q$, for which 
\[
    \partial_n(\P_\tau Q-Q) = \partial_n (\breve{Q}_\tau-Q) -\partial_n (\tau \log |\phi_\tau|^2) =  -2\tau |\phi_\tau'|, \quad \text{on }\Gamma_\tau,
\]
since $Q-\breve{Q}_\tau$ vanishes quadratically on $\Gamma_\tau$.
Comparing this identity with~\eqref{eq:H0 Neumann problem} gives $a_0=0$, and hence $H_{0,\tau}=\breve{Q}_\tau$.

We next establish a general solvability result for moving-boundary Neumann jump problems of the form~\eqref{eq:H0 Neumann problem}.

\begin{lem}
\label{lem:Neumann equation}
Fix $\epsilon\in(0,\frac{\epsilon_0}{2}]$.
Suppose that $F_\tau(z)$ is real-valued and jointly real-analytic in $(z,\tau)$ on $(W_\epsilon\sm K_\epsilon)\times I_\epsilon$, where $K_\epsilon$ and $W_\epsilon$ satisfy \eqref{eq: cond K eps} and~\eqref{eq: cond W eps}, respectively.
Then there exist $\epsilon'\in(0,\epsilon]$ and sets $K_{\epsilon'}\supset K_\epsilon$ and $W_{\epsilon'}\subset W_\epsilon$, satisfying \eqref{eq: cond K eps} and~\eqref{eq: cond W eps}, respectively, with $\epsilon$ replaced by $\epsilon'$,
such that the moving-boundary Neumann jump problem
\begin{equation}
\label{eq:moving boundary problem}
    \partial_n\bigl((\P_\tau-\mathbf{I}) \omega\bigr) (z)= F_\tau(z), \quad z\in \Gamma_\tau, \quad  \tau \in I_{\epsilon'},
\end{equation}
admits a $\tau$-independent solution $\omega$ that is real-analytic on $W_{\epsilon'}\sm K_{\epsilon'}$.
Moreover, for fixed $\epsilon'$, $K_{\epsilon'}$ and $W_{\epsilon'}$, any two bounded real-analytic solutions differ by the restriction of a bounded harmonic function on $\C\sm K_{\epsilon'}$.
\end{lem}

\begin{proof}
For each $z\in\interior S_{\tau_0+\epsilon}\sm S_{\tau_0-\epsilon}$,
there exists a unique $\tau=\tau(z)\in I_\epsilon$ such that $z\in\Gamma_\tau$.
Recall the normal velocity $v_n$ is given by \eqref{eq:normal velocity general}. 
We extend $v_n$ to $\interior S_{\tau_0+\epsilon}\sm S_{\tau_0-\epsilon}$
by setting
\[
    v_n(z):=\frac{|\phi_{\tau(z)}'(z)|}{2\Delta Q(z)}.
\]
The functions $\tau(z)$ and $v_n(z)$ are real-analytic
on this region.

By the real-analytic dependence of the boundaries and the boundary data, the harmonic extensions $\P_s(F_s v_n)$ admit jointly real-analytic continuations to a sufficiently small common boundary neighbourhood.
Thus, after choosing $\epsilon'\in(0,\epsilon)$ sufficiently small and suitable domains $K_{\epsilon'}\supset K_\epsilon$ and $W_{\epsilon'}\subset W_\epsilon$ satisfying
\eqref{eq: cond K eps} and~\eqref{eq: cond W eps},
respectively, we may define
\begin{equation}
\label{def of omega}
    \omega(z) :=  - \int_{\tau_0-\epsilon'}^{\tau(z)}\P_s(F_s v_n)(z) \ud s, 
\end{equation}
The resulting function $\omega$ is real-analytic on
$W_{\epsilon'}\sm K_{\epsilon'}$ and independent of $\tau$.

We claim that the function $\omega$ solves the moving-boundary problem~\eqref{eq:moving boundary problem}.
Indeed, fix $\tau\in I_{\epsilon'}$.
For each $s\le\tau$, the function $\P_s(F_s v_n)$
is bounded and harmonic on $\C\sm S_\tau$.
Moreover, the function
\[
    -\int_{\tau_0-\epsilon'}^\tau
    \P_s(F_s v_n)(z)\,\ud s
\]
agrees with $\omega$ on $\Gamma_\tau$,
since $\tau(z)=\tau$ there.
By uniqueness of the bounded harmonic extension,
we obtain
\[
    \P_\tau\omega(z)
    =-\int_{\tau_0-\epsilon'}^\tau
    \P_s(F_s v_n)(z)\,\ud s,
    \qquad z\in\C\sm S_\tau.
\]
Consequently, in the boundary neighbourhood where
$\tau(z)$ is defined, we have
\begin{equation}
\label{eq:omega Neumann jump}
    (\P_\tau-\mathbf I)\omega(z)
    =\int_\tau^{\tau(z)}
    \P_s(F_s v_n)(z)\,\ud s.
\end{equation}

Observe from~\eqref{def of weighted growth} that
\[
    \tau' = \tau(z_{\tau'}) = \tau\bigl((z_\tau + v_n(z_\tau)\n(z_\tau)(\tau'-\tau) + O((\tau'-\tau)^2)\bigr) = \tau + (\tau'-\tau)\partial_n\tau(z_\tau) v_n(z_\tau) +O((\tau'-\tau)^2).
\]
Thus we have $\partial_n \tau(z) = v_n(z)^{-1}$.
Differentiating~\eqref{eq:omega Neumann jump} in the normal direction and evaluating on $\Gamma_\tau$,
we therefore obtain 
\begin{equation}
    \partial_n\bigl((\P_\tau-\mathbf{I})\omega\bigr)(z) = \partial_n \tau(z) F_\tau(z) v_n(z) = F_\tau(z), \quad z\in \Gamma_\tau,\quad \tau \in I_{\epsilon'}.
\end{equation}
This proves that $\omega$ satisfies \eqref{eq:moving boundary problem}.

To establish uniqueness up to bounded harmonic functions, it suffices to consider the homogeneous problem.
Namely, suppose that a real-analytic function $\omega$ on $W_{\epsilon'}\sm K_{\epsilon'}$ satisfies
\begin{equation}
\label{eq:moving boundary zero}
    \partial_n\bigl((\P_\tau-\mathbf{I})\omega\bigr)=0,
    \qquad z\in\Gamma_\tau,\quad \tau\in I_{\epsilon'}.
\end{equation}
We shall show that $\omega$ is the restriction of a bounded harmonic function on $\C\sm K_{\epsilon'}$.

Fix $\tau\in I_{\epsilon'}$ and $z=z_\tau\in\Gamma_\tau$.
Let $z_s\in\Gamma_s$ be a smooth family of boundary points
with $z_\tau=z$, moving with normal velocity $v_n$.
Since
\[
    (\P_s-\mathbf I)\omega(z_s)=0,
\]
differentiating with respect to $s$ at $s=\tau$ gives
\[
    \partial_\tau(\P_\tau\omega)(z)
    +v_n(z)\partial_n\bigl((\P_\tau-\mathbf I)\omega\bigr)(z)
    =0.
\]
By \eqref{eq:moving boundary zero}, the second term vanishes.
Consequently,
\[
    \partial_\tau(\P_\tau\omega)(z)=0,
    \qquad z\in\Gamma_\tau,\quad \tau\in I_{\epsilon'}.
\]

Since $\partial_\tau(\P_\tau\omega)$ is bounded and harmonic
on $\C\sm S_\tau$ and vanishes on $\Gamma_\tau$,
uniqueness of the bounded exterior Dirichlet problem gives
\[
    \partial_\tau(\P_\tau\omega)=0
    \qquad\text{on }\C\sm S_\tau.
\] 
Consequently,
\[
    \omega(z)
    =\P_{\tau(z)}\omega(z)
    =\P_{\tau_0-\epsilon'}\omega(z),
    \qquad
    z\in\interior S_{\tau_0+\epsilon'}\sm S_{\tau_0-\epsilon'}.
\]
Thus $\omega$ is harmonic on this region.
Since $\omega$ is real-analytic, it follows by analytic continuation that $\omega$ is harmonic throughout $W_{\epsilon'}\sm K_{\epsilon'}$.
Moreover, $\omega$ agrees with the bounded harmonic function $\P_{\tau_0-\epsilon'}\omega$ on their common domain.
These functions therefore define a harmonic extension of $\omega$ to $\C\sm K_{\epsilon'}$, which is bounded by the choice of the domains.
This completes the proof. 
\end{proof}

Applying Lemma~\ref{lem:Neumann equation} to~\eqref{eq:H0 Neumann problem}, and recalling that $\Theta_0=Q$ is a solution when $a_0=0$,
we conclude that the general solution is of the form
\begin{equation}
    \Theta_0=Q+f_0,
\end{equation}
where $f_0$ is harmonic on $\C\sm K_{\epsilon'}$
and satisfies
\begin{equation}\label{def of f0}
    f_0(z)=a_0\log|z|^2+O(1),
    \qquad z\to\infty.
\end{equation}
For each fixed $a_0$, the solution is unique up to the addition of a bounded harmonic function.

Consequently, by the Dirichlet condition
in~\eqref{eq:H0 Theta0-2} and the definition
of $\breve Q_\tau$ in~\eqref{def of breve Q}, we obtain
\[
    H_{0,\tau}
    =\P_\tau(Q+f_0)+2(\tau+a_0)\log|\phi_\tau|
    =\breve Q_\tau+f_0.
\] 
Furthermore, using $E_{0,\tau}=0$ and~\eqref{def of E tau}, we have 
\begin{equation*} 
    G_{0,\tau} = \frac{H_{0,\tau} - \Theta_0}{2V_\tau}= -\frac{1}{2}V_\tau.
\end{equation*} 
In particular, $G_{0,\tau}$ is independent of $a_0$
and the harmonic ambiguity in $f_0$.
Combining this with~\eqref{eq:E1 G0}, we obtain
\begin{equation}
\label{eq: E 1 tau}
    E_{1,\tau}=-\frac12.
\end{equation}
Thus, comparing the coefficients of $N^2$ and $N$ in~\eqref{eq:reduc prob Ytau} uniquely determines
\begin{equation} \label{eq: G 0 tau}
G_{0,\tau}=-\frac{V_\tau}{2}.
\end{equation}

We now show that the preceding procedure can be iterated to determine the coefficient functions to any prescribed order, possibly after reducing $\epsilon>0$ and shrinking the domain $W_\epsilon\sm K_\epsilon$.
Using the coefficients $E_{0,\tau}$, $G_{0,\tau}$ and $E_{1,\tau}$ obtained above, we fix the normalisation $a_0=0$ and introduce the remaining terms through
\begin{equation}
\label{def of wt Theta EG}
    \Theta = Q +\frac{1}{N}\wt{\Theta}, \qquad 
    E_\tau = -\frac{1}{2N} + \frac{1}{N^2}\wt{E}_\tau, \qquad 
    G_\tau = -\frac{V_\tau}{2} + \frac{1}{N}\wt{G}_\tau.
\end{equation}
When we substitute~\eqref{def of wt Theta EG} into~\eqref{eq:reduc prob Ytau}, the terms of order $N$ cancel, yielding
\begin{equation}
\label{eq:reduc prob Ytau 2}
    4\wt{E}_\tau V_\tau^2(|\bar{\partial}V_\tau|^2 \partial_\tau V_\tau) - 4\wt{G}_\tau V_\tau (|\bar{\partial}V_\tau|^2 \partial_\tau V_\tau) -\Delta \Theta(\partial_\tau V_\tau) + \mathbf{Q}_\tau = \frac{1}{\sqrt{2}}e^{h_\tau} + O(N^{-k_0-1}).
\end{equation} 
Similarly, substituting these expansions
into~\eqref{def of Qtau} and separating the leading term gives
\begin{equation}
    \mathbf{Q}_\tau = \Delta V_\tau (2V_\tau \partial_\tau V_\tau) + N^{-1}\mathbf{R}_\tau,
\end{equation} 
where
\begin{align}
\begin{split}
    \mathbf{R}_\tau &= -\Bigl((2\re (\partial \wt{E}_\tau \bar{\partial}V_\tau) + \wt{E}_\tau \Delta V_\tau) (2V_\tau \partial_\tau V_\tau)+\partial_\tau (2\wt{E}_\tau V_\tau |\bar{\partial}V_\tau|^2) \Bigr)\\
    &\quad -\Delta \wt{G}_\tau (2V_\tau \partial_\tau V_\tau) +\partial_\tau \Bigl(2\wt{G}_\tau |\bar{\partial} V_\tau|^2-\Delta V_\tau \Bigr)
    +N^{-1}\partial_\tau\Bigl(2\re (\partial \wt{E}_\tau \bar{\partial} V_\tau) + \wt{E}_\tau \Delta V_\tau\Bigr)+ N^{-1}\partial_\tau \Delta \wt{G}_\tau.
\end{split}
\end{align}

Although $\mathbf{R}_\tau$ is expressed in terms of $\wt{E}_\tau$ and $\wt{G}_\tau$, we can eliminate $\wt{G}_\tau$ in favour of $\wt{E}_\tau$ and $\wt{\Theta}$, once the logarithmic growth coefficients $a_k$ are fixed.
Indeed, the definition~\eqref{def of E tau} gives
$H_{k,\tau}=\Theta_k+E_{k,\tau}$ on $\Gamma_\tau$.
Together with the harmonicity of $H_{k,\tau}$ and its
prescribed growth at infinity, this yields
\begin{equation}
\label{eq: Poisson Htau}
    H_{k,\tau} = \P_\tau [\Theta_k +E_{k,\tau}] + 2a_k\log |\phi_\tau|, \quad \tau \in I_\epsilon, \; k\ge 1.
\end{equation}
Substituting~\eqref{eq: Poisson Htau}
into~\eqref{def of E tau} and solving for $G_{k,\tau}$, we obtain
\begin{equation}
    G_{k,\tau} = \frac{H_{k,\tau}-\Theta_k - E_{k,\tau}}{2V_\tau} = \frac{(\P_\tau-\mathbf{I})\Theta_k}{2V_\tau} + \frac{(\P_\tau-\mathbf{I})E_{k,\tau}}{2V_\tau}+ a_k\frac{\log |\phi_\tau|}{V_\tau}, \quad \tau \in I_\epsilon, k\ge 1.
\end{equation} 

Introducing the expansion of the logarithmic growth coefficients
\begin{equation}
\label{def of A tilde}
    A:=\sum_{k=0}^{k_0+2}N^{-k}a_k
    =a_0+\frac{1}{N}\wt A,
\end{equation}
and recalling the decompositions~\eqref{def of wt Theta EG},
we obtain
\begin{equation}
\label{eq: G tilde}
    \wt{G}_\tau
    =\frac{(\P_\tau-\mathbf I)\wt{\Theta}}{2V_\tau}
    +\frac{1}{N}\frac{(\P_\tau-\mathbf I)\wt{E}_\tau}{2V_\tau}
    +\wt A\,\frac{\log|\phi_\tau|}{V_\tau},
\end{equation}
where we have used $(\P_\tau-\mathbf I)E_{1,\tau}=0$, which follows from ~\eqref{eq: E 1 tau}.

We now complete the reduction of the approximate potential
problem to a semiclassical equation.

\begin{lem}[Semiclassical reduction of the approximate potential problem] 
\label{prop: problem reduction}
Let $k_0$ be a nonnegative integer, $\epsilon\in(0,\frac{\epsilon_0}{2}]$, and let $a_0,a_1,\ldots,a_{k_0+2}$ be prescribed constants.
Suppose that the coefficient functions $(\Theta,H_\tau,G_\tau)$ are real-analytic on $(W_\epsilon\sm K_\epsilon)\times I_\epsilon$ and satisfy
\[
    \Theta_0=Q+f_0,
    \qquad
    H_{0,\tau}=\breve Q_\tau+f_0,
    \qquad
    G_{0,\tau}=-\frac{V_\tau}{2},
    \qquad
    E_{1,\tau}=-\frac12.
\]
for some harmonic $f_0$ satisfying~\eqref{def of f0}.
Then the following statements are equivalent:
\begin{itemize}
    \item[\textup{(i)}]
    The ansatz~\eqref{def of ansatz Utau} satisfies the approximate differential equation in \textup{Problem~\ref{prob:U tau}}.
    \smallskip 
    \item[\textup{(ii)}]
    The coefficient functions satisfy the semiclassical equation
    \begin{equation}
    \label{eq:semiclassical equation}
        \bigl(4\wt{E}_\tau V_\tau^2
        -2(\P_\tau-\mathbf{I})\wt{\Theta}
        -4\wt{A}\log|\phi_\tau|-2\bigr)
        (|\bar{\partial}V_\tau|^2\partial_\tau V_\tau)
        +N^{-1}\mathbf{S}_\tau
        =\frac{1}{\sqrt{2}}e^{h_\tau}
        +O(N^{-k_0-1}),
        \qquad \tau\in I_\epsilon,
    \end{equation}
    where $\wt{\Theta}$, $\wt{E}_\tau$ and $\wt{A}$ are defined by~\eqref{def of wt Theta EG} and~\eqref{def of A tilde}. Here,  
\begin{equation}
\label{def of Stau}
    \mathbf{S}_\tau
    :=\mathbf{R}_\tau
    -2(|\bar{\partial}V_\tau|^2\partial_\tau V_\tau)
      (\P_\tau-\mathbf{I})\wt{E}_\tau
    -\Delta\wt{\Theta}(\partial_\tau V_\tau). 
\end{equation} 
\end{itemize}
\end{lem}

\begin{proof}
We first eliminate $\wt{G}_\tau$ from~\eqref{eq:reduc prob Ytau 2} in favour of $\wt{\Theta}$, $\wt{E}_\tau$ and $\wt{A}$.
By~\eqref{eq: G tilde}, we have
\[
    - 4\wt{G}_\tau V_\tau  = -2(\P_\tau-\mathbf{I})\wt{\Theta}
    - 2N^{-1}(\P_\tau-\mathbf{I})\wt{E}_\tau -4\wt{A}\log |\phi_\tau|.
\]
On the other hand, since $\Delta\Theta=\Delta Q+N^{-1}\Delta\wt{\Theta}$, we observe that
\begin{align*}
    -\Delta Q\,\partial_\tau V_\tau
    +2V_\tau\Delta V_\tau\,\partial_\tau V_\tau &
    =-\Delta(Q-\breve Q_\tau)\,\partial_\tau V_\tau
    +2V_\tau\Delta V_\tau\,\partial_\tau V_\tau\\
    &
    =-\bigl(\Delta(V_\tau^2)-2V_\tau\Delta V_\tau\bigr)
      \partial_\tau V_\tau
    =-2|\bar\partial V_\tau|^2\partial_\tau V_\tau,
\end{align*}
where we have used the harmonicity of $\breve Q_\tau$
and the definition~\eqref{def of Vtau}.
Substituting these identities into~\eqref{eq:reduc prob Ytau 2}, after straightforward computations, we arrive at \eqref{eq:semiclassical equation}.
\end{proof}

For the remainder of this subsection, we establish the solvability of the semiclassical equation~\eqref{eq:semiclassical equation} and show how its coefficients can be determined recursively to the prescribed order.

We next study the classical equation underlying the recursive
solution of~\eqref{eq:semiclassical equation}.
Its leading-order equation is given by 
\begin{equation}
\label{eq:semiclassical leading}
    \bigl(4E_{2,\tau} V_\tau^2-2(\P_\tau-\mathbf{I}) \Theta_1-4a_1\log |\phi_\tau|-2\bigr)(|\bar{\partial}V_\tau|^2 \partial_\tau V_\tau) = \frac{1}{\sqrt{2}}e^{h_{0,\tau}}.
\end{equation}
Since $|\bar{\partial}V_\tau|^2\partial_\tau V_\tau$
is strictly negative, dividing by
$-|\bar{\partial}V_\tau|^2\partial_\tau V_\tau$
leads us to consider the classical equation
\begin{equation}
\label{eq:limiting classical eq}
    \EE_\tau V_\tau^2
    +(\P_\tau-\mathbf{I})\BB
    +\mathcal{G}_\tau
    =\AA_\tau e^{g_\tau}.
\end{equation}
Indeed,~\eqref{eq:semiclassical leading} corresponds to
$\EE_\tau=-4E_{2,\tau}$, $\BB=2\Theta_1$,
$g_\tau=h_{0,\tau}$, and
\begin{equation} \label{AA tau mathcal G specified in classical}
    \AA_\tau
    =-\frac{1}{\sqrt{2}}(|\bar{\partial}V_\tau|^2
        \partial_\tau V_\tau)^{-1},
    \qquad
    \mathcal{G}_\tau=2+4a_1\log|\phi_\tau|.
\end{equation}
The following lemma establishes the solvability of the
classical equation and describes the effect of the
logarithmic term in $\mathcal{G}_\tau$.

\begin{lem}[Solvability of the classical equation]
\label{lem:classical equation}
Fix $\epsilon\in(0,\frac{\epsilon_0}{2}]$, and let $K_\epsilon$ and $W_\epsilon$ satisfy \eqref{eq: cond K eps} and~\eqref{eq: cond W eps}, respectively.
Suppose that $\AA_\tau$ and $\mathcal{G}_\tau$ are real-valued, jointly bounded and real-analytic on $(W_\epsilon\sm K_\epsilon)\times I_\epsilon$, with $\AA_\tau>0$ throughout this set and $\mathcal{G}_\tau>0$ on $\Gamma_\tau$ for each $\tau\in I_\epsilon$.
Then the following hold.
\begin{itemize}
    \item[\textup{(i)}]
    There exist $\epsilon'\in(0,\epsilon]$ and sets
    $K_{\epsilon'}\supset K_\epsilon$ and
    $W_{\epsilon'}\subset W_\epsilon$, satisfying
    \eqref{eq: cond K eps} and~\eqref{eq: cond W eps}
    with $\epsilon$ replaced by $\epsilon'$, such that
    \eqref{eq:limiting classical eq} admits a solution
    $(g_\tau,\BB,\EE_\tau)$ for $\tau\in I_{\epsilon'}$.
    Here, $\BB$ is a $\tau$-independent bounded real-analytic
    function on $W_{\epsilon'}\sm K_{\epsilon'}$,
    while $\EE_\tau$ and $g_\tau$ are jointly bounded and
    real-analytic on
    $(W_{\epsilon'}\sm K_{\epsilon'})\times I_{\epsilon'}$.
    For each $\tau\in I_{\epsilon'}$, $g_\tau$ extends
    to a bounded harmonic function on $\C\sm K_{\epsilon'}$.

    For fixed reduced domains, $g_\tau$ and $\EE_\tau$
    are uniquely determined, while $\BB$ is unique up to
    the addition of the restriction of a bounded harmonic
    function on $\C\sm K_{\epsilon'}$.
    \smallskip

    \item[\textup{(ii)}]
    For any fixed $a\in\R$, replacing $\mathcal{G}_\tau$
    by $\mathcal{G}_\tau+a\log|\phi_\tau|$, while keeping
    $\AA_\tau$ fixed, leaves $g_\tau$ and $\EE_\tau$
    unchanged.
    The corresponding change in $\BB$ is the restriction
    of a harmonic function $b_a$ on $\C\sm K_{\epsilon'}$
    satisfying
    \[
        b_a(z)=a\log|z|+O(1),\qquad z\to\infty.
    \]
\end{itemize}
\end{lem}

\begin{proof}
We first prove \textup{(i)} by determining $g_\tau$,
$\BB$ and $\EE_\tau$ in this order.

Evaluating~\eqref{eq:limiting classical eq} on $\Gamma_\tau$, where $V_\tau=0$ and $(\P_\tau-\mathbf{I})\BB=0$, gives
\[
    \mathcal{G}_\tau = \AA_\tau e^{g_\tau}\quad \text{on }\Gamma_\tau.
\]
Hence the bounded exterior Dirichlet problem uniquely determines
\[
    g_\tau=\P_\tau\bigl[\log(\mathcal{G}_\tau/\AA_\tau)\bigr].
\]
The positivity assumptions ensure that the boundary data are well-defined and real-analytic.
After restricting to a sufficiently small common neighbourhood, these harmonic extensions depend real-analytically on $(z,\tau)$.

Next, since both $V_\tau^2$ and its normal derivative vanish on $\Gamma_\tau$, taking the normal derivative of \eqref{eq:limiting classical eq} gives
\[
    \partial_n (\P_\tau-\mathbf{I})\BB = \partial_n (\AA_\tau e^{g_\tau}-\mathcal{G}_\tau), \quad \text{on }\Gamma_\tau, \quad \tau \in I_\epsilon.
\]
Then Lemma~\ref{lem:Neumann equation} applies to these real-analytic boundary data and supplies a $\tau$-independent real-analytic solution $\BB$, after possibly reducing the interval and the common boundary neighbourhood.
By~\eqref{def of omega}, one such solution is given by 
\[
    \BB(z) = -\int_{\tau_0-\epsilon'}^{\tau(z)} \P_s\Big(\partial_n \bigl(\AA_se^{g_s}-\mathcal{G}_s\bigr)v_n\Big)(z)\ud s.
\]
For fixed reduced domains, $\BB$ is unique up to the
addition of a bounded harmonic function.

Finally, define
\[
    \EE_\tau = \frac{1}{V_\tau^2}\Bigl(\AA_\tau e^{g_\tau} -\mathcal{G}_\tau-(\P_\tau-\mathbf{I})\BB\Bigr).
\]
The numerator vanishes on $\Gamma_\tau$ by the choice of $g_\tau$, and its normal derivative vanishes there by the equation defining $\BB$.
Since $V_\tau$ has a simple zero in the normal direction, the numerator is divisible by $V_\tau^2$ in real-analytic boundary coordinates.
Thus $\EE_\tau$ extends real-analytically across $\Gamma_\tau$.

Note that all these constructions preserve joint real-analyticity on sufficiently small common neighbourhoods.
Choosing the reduced domains and parameter interval with compact closure in the corresponding domains of analyticity gives the stated boundedness.
The harmonic continuation of $g_\tau$ to $\C\sm K_{\epsilon'}$ is bounded there, since it is bounded near the boundary and is the bounded Poisson extension in the exterior.

The uniqueness of $g_\tau$ and the uniqueness of $\BB$ modulo bounded harmonic functions were established above.
Such additions to $\BB$ leave $(\P_\tau-\mathbf{I})\BB$ unchanged, so the formula for $\EE_\tau$ also proves its uniqueness.
This completes the proof of \textup{(i)}.

To prove \textup{(ii)}, first observe that $\log|\phi_\tau|=0$ on $\Gamma_\tau$, so the boundary data determining $g_\tau$ remain unchanged.
Choose a harmonic function $b_a$ on $\C\sm K_{\epsilon'}$ with $b_a(z)=a\log|z|+O(1)$ at infinity. 
The function $b_a-a\log|\phi_\tau|$ is bounded and harmonic on $\C\sm S_\tau$ and agrees with $b_a$ on $\Gamma_\tau$.
Consequently,
\[
    (\P_\tau-\mathbf{I})b_a=-a\log|\phi_\tau|.
\]
Therefore, it follows that $(g_\tau,\BB+b_a,\EE_\tau)$ solves~\eqref{eq:limiting classical eq} with $\mathcal{G}_\tau$ replaced by $\mathcal{G}_\tau+a\log|\phi_\tau|$.
The uniqueness statement in \textup{(i)} now gives \textup{(ii)}.
\end{proof}

Note that in the leading-order equation \eqref{eq:semiclassical leading}, $a_1$ enters only through the term $4a_1\log|\phi_\tau|$ in $\mathcal{G}_\tau$.
Therefore, by Lemma~\ref{lem:classical equation} (ii), $h_{0,\tau}$ and $E_{2,\tau}$ are independent of $a_1$, while changing $a_1$ changes $\Theta_1$ only by a harmonic term. We now use this classical solvability result to determine the remaining coefficients of~\eqref{eq:semiclassical equation} recursively.

\medskip 

We now return to the semiclassical equation~\eqref{eq:semiclassical equation}.
Unlike the classical equation~\eqref{eq:limiting classical eq}, it contains an additional perturbation of order $N^{-1}$ through the operator $\mathbf{S}_\tau$.
Although this prevents us from applying the classical solution procedure directly, the perturbative structure allows us to construct approximate solutions to any prescribed order by iteratively applying the classical solvability result.

We now present the proof of Proposition~\ref{prop:existence and uniqueness}.

\begin{proof}[Proof of Proposition~\ref{prop:existence and uniqueness}]
We begin by recalling the leading-order analysis.
By comparing the coefficients of $N^2$ and $N$ in~\eqref{eq:reduc prob Ytau} and using the moving-boundary Neumann problem~\eqref{eq:H0 Neumann problem}, we have already obtained
\[
    \Theta_0= Q+2a_0\log |\phi_\tau|, \qquad H_{0,\tau}=\breve{Q}_\tau+2a_0\log |\phi_\tau|, \qquad G_{0,\tau}=-\frac{V_\tau}{2}, \qquad (H_{1,\tau}-\Theta_1)\Big|_{\Gamma_\tau} = -\frac{1}{2},
\]
where $\Theta_0$ and $H_{0,\tau}$ are determined up to the addition of a common bounded harmonic function.
These leading-order coefficients are admissible with the initial choice of parameters $\epsilon=\frac{\epsilon_0}{2}$ and $K_\epsilon=K_0$, $W_\epsilon=W_0$.

We now use~\eqref{eq: Poisson Htau} and~\eqref{eq: G tilde} to reduce the remaining problem to determining $\wt{\Theta}$ and $\wt{E}_\tau$.
By Lemma~\ref{prop: problem reduction}, it suffices to construct $\wt{\Theta}$ and $\wt{E}_\tau$ that satisfy the semiclassical equation~\eqref{eq:semiclassical equation} up to order $N^{-k_0}$.

We first solve the leading-order equation~\eqref{eq:semiclassical leading}.
Recall that $\AA_\tau$ and $\mathcal{G}_\tau$ are given by~\eqref{AA tau mathcal G specified in classical}.
By the choice of $\epsilon=\frac{\epsilon_0}{2}$ and the domains $K_0$ and $W_0$, these functions are jointly bounded and real-analytic on $(W_0\sm K_0)\times I_{\epsilon_0/2}$.
Moreover, by~\eqref{eq:Taylor V general} and~\eqref{eq: deriv Vtau}, we have
\[
    \mathcal{G}_\tau(z)=2>0, \qquad 
    \AA_\tau(z)= \frac{2}{|\phi_\tau'(z)|\sqrt{\Delta Q(z)}}>0, \quad \text{for }z\in \Gamma_\tau,
\]
for every $\tau\in I_{\epsilon_0/2}$. Thus by Lemma~\ref{lem:classical equation}, we obtain a solution of~\eqref{eq:semiclassical leading} with
\[
    h_{0,\tau}=g_\tau, \qquad \Theta_1=\frac{1}{2}\BB , \qquad E_{2,\tau}=-\frac{1}{4}\EE_\tau.
\]
Here and below, we shrink $\epsilon$ and the common
domain of real-analyticity $W_\epsilon\sm K_\epsilon$
whenever necessary.
Furthermore, by the uniqueness and invariance properties in Lemma~\ref{lem:classical equation}, $h_{0,\tau}$ and $E_{2,\tau}$ are uniquely determined independently of $a_0$ and $a_1$, while $\Theta_1$ is unique up to a bounded harmonic function for fixed $a_1$.
Furthermore,~\eqref{eq: G tilde} implies that $G_{1,\tau}$ is uniquely determined independently of $a_0$ and $a_1$.

\medskip 

Having constructed the leading-order solution, we proceed by induction.
Suppose that, for some integer $0\le k_1\le k_0$, we have determined
\[
    \{h_{k,\tau}\}_{k=0}^{k_1}, \qquad \{\Theta_k\}_{k=0}^{k_1+1}, \qquad \{E_{k,\tau}\}_{k=0}^{k_1+2},
\]
such that the corresponding expansions satisfy the semiclassical equation~\eqref{eq:semiclassical equation} through order $N^{-k_1}$ on $I_\epsilon$, for some $\epsilon\in(0,\frac{\epsilon_0}{2}]$.

We assume that the functions $h_{k,\tau}$ are bounded and harmonic on $\C\sm K_\epsilon$ for each $\tau\in I_\epsilon$, and jointly bounded and real-analytic on $(\C\sm K_\epsilon)\times I_\epsilon$.
The functions $\Theta_k$ are bounded and real-analytic on $W_\epsilon\sm K_\epsilon$, while $E_{k,\tau}$ are jointly bounded and real-analytic on $(W_\epsilon\sm K_\epsilon)\times I_\epsilon$. 

As part of the induction hypothesis, we also assume that $h_{k,\tau}$, $E_{k,\tau}$ and $G_{k,\tau}$, in the respective ranges specified above, are uniquely determined independently of $a_0,\ldots,a_{k_1+1}$.
For fixed values of these constants, the functions $\Theta_k$ are unique up to the addition of bounded harmonic functions.

Comparing the coefficients of $N^{-k_1-1}$ in the semiclassical equation~\eqref{eq:semiclassical equation}, we obtain
\begin{align}
\begin{split}
\label{eq: induc semiclassical}
-4E_{k_1+3,\tau}V_\tau^2 +2(\P_\tau-\mathbf{I})\Theta_{k_1+2} + 4a_{k_1+2}\log |\phi_\tau| 
    - \frac{[N^{-k_1}]\mathbf{S}_\tau}{  |\bar{\partial}V_\tau|^2 \partial_\tau V_\tau }
    =-\frac{1}{\sqrt{2}} \frac{ [N^{-k_1-1}](e^{h_\tau})  }{  |\bar{\partial}V_\tau|^2 \partial_\tau V_\tau } .
\end{split}
\end{align}  
By the explicit expression~\eqref{def of Stau}, the coefficient $[N^{-k_1}]\mathbf{S}_\tau$ depends only on previously determined coefficients of $E_\tau$, $G_\tau$ and $\Delta\Theta$.
In particular, it is independent of $a_0,\ldots,a_{k_1+2}$ by the induction hypothesis. 
Moreover, $[N^{-k_1}]\mathbf{S}_\tau$ is jointly bounded and real-analytic on $(W_\epsilon\sm K_\epsilon)\times I_\epsilon$.

Note that  
\[
    [N^{-k_1-1}](e^{h_\tau}) = e^{h_{0,\tau}}h_{k_1+1,\tau} + [N^{-k_1-1}]\Bigl(\exp\Bigl(\sum_{k=0}^{k_1}N^{-k}h_{k,\tau}\Bigr)\Bigr).
\]
We now set 
\begin{align*}
    \AA_\tau = -\frac{1}{\sqrt{2} |\bar{\partial}V_\tau|^2 \partial_\tau V_\tau} ,\qquad 
    \mathcal{G}_\tau =
    4a_{k_1+2}\log |\phi_\tau|
    +\sqrt{2}\AA_\tau \big([N^{-k_1}]\mathbf{S}_\tau\big)-\AA_\tau[N^{-k_1-1}]\Bigl(\exp\Bigl(\sum_{k=0}^{k_1}N^{-k}h_{k,\tau}\Bigr)\Bigr).
\end{align*}
Then~\eqref{eq: induc semiclassical} becomes 
\begin{equation}
\label{eq: induc semiclassical 2}
    -4E_{k_1+3,\tau}V_\tau^2 + 2(\P_\tau-\mathbf{I})\Theta_{k_1+2} + \mathcal{G}_\tau = \AA_\tau e^{h_{0,\tau}}h_{k_1+1,\tau},
\end{equation}
where $\AA_\tau$ and $\mathcal{G}_\tau$ are jointly bounded
and real-analytic on $(W_\epsilon\sm K_\epsilon)\times I_\epsilon$.
Moreover, $\AA_\tau$ is strictly positive.

Evaluating~\eqref{eq: induc semiclassical 2} on $\Gamma_\tau$ and using the bounded exterior Dirichlet problem, we obtain
\[
    h_{k_1+1,\tau} = \P_\tau \big[e^{-h_{0,\tau}} \AA_\tau^{-1}\mathcal{G}_\tau\big].
\]
Once $h_{k_1+1,\tau}$ is determined, the construction of $\Theta_{k_1+2}$ and $E_{k_1+3,\tau}$ proceeds as in the proof of Lemma~\ref{lem:classical equation}:
we first solve the corresponding moving-boundary Neumann jump problem for $\Theta_{k_1+2}$ and then determine $E_{k_1+3,\tau}$ by division by $V_\tau^2$.
Thus we obtain $(h_{k_1+1,\tau},\Theta_{k_1+2},E_{k_1+3,\tau})$, after possibly shrinking $\epsilon$ and the common domain of real-analyticity $W_\epsilon\sm K_\epsilon$.

For uniqueness, observe that the boundary values of $\mathcal G_\tau$ are independent of $a_{k_1+2}$.
Together with the induction hypothesis, this shows that $h_{k_1+1,\tau}$ is uniquely determined independently of $a_0,\ldots,a_{k_1+2}$.
The uniqueness and logarithmic invariance arguments from Lemma~\ref{lem:classical equation} together with~\eqref{eq: G tilde} then show that $E_{k_1+3,\tau}$ and $G_{k_1+2,\tau}$ are also uniquely determined independently of these constants.
For fixed $a_0,\ldots,a_{k_1+2}$, $\Theta_{k_1+2}$ is unique up to the addition of a bounded harmonic function.

Repeating this procedure through order $N^{-k_0-1}$, we obtain
\[
    \{h_{k,\tau}\}_{k=0}^{k_0+1}, \qquad \{\Theta_k\}_{k=0}^{k_0+2}, \qquad \{E_{k,\tau}\}_{k=0}^{k_0+3},
\]
on a common domain corresponding to some $\epsilon_1 \in (0,\frac{\epsilon_0}{2}]$.
In particular, the semiclassical equation~\eqref{eq:semiclassical equation} is satisfied through order $N^{-k_0}$ for $\tau\in I_{\epsilon_1}$.
Using~\eqref{eq: Poisson Htau} and~\eqref{eq: G tilde},
we then recover
\[
    \{H_{k,\tau}\}_{k=0}^{k_0+2}, \qquad \{G_{k,\tau}\}_{k=0}^{k_0+2}.
\]
All the coefficient functions satisfy the condition for the ansatz~\eqref{def of ansatz Utau} for some $K_{\epsilon_1}$ and $W_{\epsilon_1}$ satisfying~\eqref{eq: cond K eps} and~\eqref{eq: cond W eps}, respectively.

Introducing the cut-off functions $\chi_\pm$, we now define a smooth function $U_\tau$ on $(\C\sm K_{\epsilon_1})\times I_{\epsilon_1}$ by the ansatz~\eqref{def of ansatz Utau}, with the coefficient expansions truncated at the prescribed orders.
By Lemma~\ref{prop: problem reduction}, the resulting function satisfies~\eqref{eq: eq cond U tau}, while the asymptotic conditions~\eqref{eq:asymp cond U tau} follow from the prescribed properties of the coefficient functions.
Thus we have constructed a solution $(U_\tau,h_\tau)$ for the given $k_0$ and some $\epsilon_1\in(0,\frac{\epsilon_0}{2}]$. 
The error estimate is uniform on compact subsets of the specified domain, by the joint boundedness and real-analyticity of the coefficient functions.
This proves part~\textup{(i)}.

Furthermore, the preceding induction shows that the coefficients $h_{k,\tau}$, $E_{k,\tau}$ and $G_{k,\tau}$ are uniquely determined through order $N^{-k_0}$, independently of the choice of
$a_0,\ldots,a_{k_0+2}$.
By the definition~\eqref{def of E tau}, we have
\[
    \Theta_k- H_{k,\tau}  =-E_{k,\tau} - 2V_\tau G_{k,\tau},
\]
whose right-hand side is uniquely determined through the same order.
Consequently, $\Theta-H_\tau$, $G_\tau$ and $h_\tau$ are uniquely determined up to order $N^{-k_0}$.
This proves part~\textup{(ii)}.

It remains to prove part~\textup{(iii)}. The argument is essentially the same as that of \cite[Theorem~8.2 and Corollary~8.3]{HW24}, so we only outline the main steps.
Starting from the approximate potential $U_\tau$ constructed above, one obtains an approximate orthogonal polynomial from $h_\tau$ by a $\bar\partial$-correction argument.
The approximate potential equation, together with Green's formula, then yields approximate orthogonality and normalisation. 
The resulting estimates give~\eqref{eq: single layer pot approx}, with the stated uniform error bounds. 
\end{proof}

\subsection{Proof of Theorem~\ref{thm:global one-point function}}
\label{subsec:one-point proof}

We now complete the proof of Theorem~\ref{thm:global one-point function}. 
We begin by establishing a Gaussian version of the
Euler--Maclaurin formula, stated in Lemma~\ref{lem: Gaussian EM}.

\begin{proof}[Proof of Lemma~\ref{lem: Gaussian EM}]
The classical Euler--Maclaurin formula \cite[Eq.~(2.10.1)]{NIST} gives
\[
    \sum_{n=L}^{M-1} f(n) = \int_L^M f(t) dt -\frac{1}{2} \bigl[f(t)\bigr]_{t=L}^{M} +\sum_{k=1}^{k_0} \frac{B_{2k}}{(2k)!}\bigl[f^{(2k-1)}(t)\bigr]_{t=L}^{M} + R_{k_0}(f).
\]
Here, the remainder can be expressed as
\[
    R_{k_0}(f)
    =\frac{1}{(2k_0+2)!}
    \int_L^M
    \bigl(B_{2k_0+2}-\widetilde B_{2k_0+2}(t)\bigr)
    f^{(2k_0+2)}(t)\,\ud t,
\]
where $\widetilde B_j(t)=B_j(t-\lfloor t\rfloor)$
is the periodic Bernoulli function.
Consequently,
\begin{equation}
\label{eq: EM bound general}
    |R_{k_0}(f)| \le c_{k_0} \int_{L}^{M} |f^{(2k_0+2)}(t)| \ud t\le c_{k_0}(M-L) \sup_{t\in [L,M]} |f^{(2k_0+2)}(t)|,
\end{equation}
where $c_{k_0}>0$ depends only on $k_0$.  

Taking $f(t)=F(z,t/N)e^{-NV_{t/N}^2(z)}$ and applying the change of variables $\tau=t/N$ gives~\eqref{eq: Gaussian EM}.
For the error term, it remains to prove that
\[
    R_{k_0}(F(z, *)e^{-NV_{*}^2(z)}) = O(N^{-k_0})
\]
uniformly for $z$ in compact subsets of $W_\epsilon\sm K_\epsilon$, provided that $L/N$ and $M/N$ belong to a fixed compact interval $J\subset I_\epsilon$.

To this end, let $m=2k_0+2$ and observe that all derivatives of the Gaussian function $x\mapsto e^{-x^2}$ are bounded on $\R$.
Since $F(z,\tau)$, $V_\tau(z)$ and their derivatives are bounded on compact subsets, the product and chain rules imply that
\[
    \partial_\tau^m\bigl(F(z,\tau)e^{-NV_\tau^2(z)}\bigr)
    =O(N^{m/2}),
\]
uniformly on compact subsets of
$(W_\epsilon\sm K_\epsilon)\times I_\epsilon$.
Consequently,
\[
    f^{(2k_0+2)}(t)
    =\frac{1}{N^{2k_0+2}}
    \partial_\tau^{2k_0+2}\big|_{\tau=t/N}
    \bigl(F(z,\tau)e^{-NV_\tau^2(z)}\bigr)
    =O(N^{-k_0-1}).
\]

Now fix a compact subset $D\subset W_\epsilon\sm K_\epsilon$ and a compact interval $J\subset I_\epsilon$.
If $L/N,M/N\in J$ and $z\in D$, then $M-L\le N|J|$.
Therefore it follows from ~\eqref{eq: EM bound general} that 
\[
    |R_{k_0}(F(z, *)e^{-NV_{*}^2(z)})|
    \le c_{k_0}(M-L)\sup_{t\in[L,M]}|f^{(2k_0+2)}(t)|
    \le C(k_0,D,J)N^{-k_0},
\]
which proves the required uniform error bound.
\end{proof}

The following lemma shows that applying the Euler--Maclaurin correction to $\Delta U_\tau$ produces an asymptotic expansion of the same form as~\eqref{eq:one-point density simply}. Recall that $ \mathbf{M}^{\ang{k_0}}_\tau$ is defined by \eqref{def of EM correction}.

\begin{lem}
\label{lem: EM expansion}
Suppose that an ansatz $(U_\tau=U_{\tau, N}^{\ang{k_0}}, h_\tau = h_{\tau,N}^{\ang{k_0}})$ of the form~\eqref{def of ansatz Utau} solves \textup{Problem~\ref{prob:U tau}} for some $\epsilon>0$.
Let $(\Theta,H_\tau,G_\tau)$ denote the corresponding coefficient functions.
Then
\begin{equation}
    \mathbf{M}^{\ang{k_0}}_\tau[\Delta U_\tau] = \Bigl(\sum_{k=0}^{k_0} N^{-k} \Delta \Theta_k(z)\Bigr) \frac{\erfc (\sqrt{N}V_\tau(z))}{2} + \Bigl(\sum_{k=0}^{k_0-1} N^{-k} \Xi_{k,\tau}(z)\Bigr)\frac{e^{-NV_\tau^2(z)}}{\sqrt{\pi N}} + O(N^{-k_0-\frac{1}{2}}),
\end{equation}
where the coefficients $\Xi_{k,\tau}$ are jointly bounded and real-analytic on $(W_\epsilon\sm K_\epsilon)\times I_\epsilon$.
The error term is uniform for $(z,\tau)$ in compact subsets of this domain.
\end{lem}

\begin{proof}
By~\eqref{eq:Delta Utau} and~\eqref{def of Xtau}, we can write $\Delta U_\tau$ on $\interior S_{\tau_0+\epsilon}\sm S_{\tau_0-\epsilon}$ as
\[
    \Delta U_\tau = \Bigl(\sum_{k=0}^{k_0+2}N^{-k}\Delta \Theta_k\Bigr)\frac{\erfc(\sqrt{N}V_\tau)}{2} + \sum_{k=-2}^{k_0+2} N^{-k}\Bigl([N^{-k-2}]X_{-2,\tau}+ [N^{-k-1}]X_{-1,\tau}+ [N^{-k}]X_{0,\tau}  \Bigr)\frac{e^{-NV_\tau^2}}{\sqrt{\pi N}}.
\] 
We now define
\[
    Z_{k,\tau} :=[N^{-k-2}]X_{-2,\tau}+ [N^{-k-1}]X_{-1,\tau}+ [N^{-k}]X_{0,\tau}.
\]
Recall that $E_{0,\tau}=0$, while $E_{1,\tau}=-1/2$ and $G_{0,\tau}=-V_\tau/2$ were obtained in~\eqref{eq: E 1 tau} and~\eqref{eq: G 0 tau}, respectively.
It then follows from~\eqref{def of Xtau} that $Z_{-2,\tau}=Z_{-1,\tau}=0$.
Consequently, we obtain
\begin{equation}
\label{eq: Delta Utau 2}
    \Delta U_\tau = \Bigl(\sum_{k=0}^{k_0+2}N^{-k}\Delta \Theta_k\Bigr)\frac{\erfc(\sqrt{N}V_\tau)}{2} + \Bigl(\sum_{k=0}^{k_0+2}N^{-k}Z_{k,\tau}\Bigr)\frac{e^{-NV_\tau^2}}{\sqrt{\pi N}}.
\end{equation} 

We now consider the Euler--Maclaurin correction of $\Delta U_\tau$.
Observe that applying $N^{-1}\partial_\tau$ to an expression of the form
\[
    \Bigl(\sum_{k=0}^{k_0+2}  N^{-k} f_k\Bigr)\frac{\erfc(\sqrt{N}V_\tau)}{2} + \Bigl(\sum_{k=0}^p  N^{-k} g_{k,\tau}\Bigr)\frac{e^{-NV_\tau^2}}{\sqrt{\pi N}} 
\]
preserves its structure, with the Gaussian coefficient expansion possibly extending to order $N^{-p-1}$.
Here, $f_k$ is independent of $\tau$, while $g_{k,\tau}$ is replaced by new coefficient functions.
Indeed, direct differentiation gives
\begin{align*}
    N^{-1}\partial_\tau \Bigl(N^{-k}f_k\frac{\erfc(\sqrt{N}V_\tau)}{2}\Bigr) 
    &= -N^{-k}f_k  \partial_\tau V_\tau \frac{e^{-NV_\tau^2}}{\sqrt{\pi N}},\\
    N^{-1}\partial_\tau \Bigl(N^{-k}g_{k,\tau}\frac{e^{-NV_\tau^2}}{\sqrt{\pi N}}\Bigr)
    &= \Bigl(N^{-k-1}\partial_\tau g_{k,\tau} - 2N^{-k}g_{k,\tau}V_\tau \partial_\tau V_\tau\Bigr)\frac{e^{-NV_\tau^2}}{\sqrt{\pi N}}.
\end{align*}
 
Since the Euler--Maclaurin operator~\eqref{def of EM correction} is a polynomial in $N^{-1}\partial_\tau$, applying it to~\eqref{eq: Delta Utau 2} yields
\[
    \mathbf{M}_\tau^{\ang{k_0}}[\Delta U_\tau] = \Bigl(\sum_{k=0}^{k_0+2}  N^{-k} \Delta \Theta_k\Bigr)\frac{\erfc(\sqrt{N}V_\tau)}{2} + \Bigl(\sum_{k=0}^{3k_0+2} N^{-k}\Xi_{k,\tau}\Bigr)\frac{e^{-NV_\tau^2}}{\sqrt{\pi N}},
\]
where the coefficients $\Xi_{k,\tau}$ are jointly bounded and real-analytic on $(W_\epsilon\sm K_\epsilon)\times I_\epsilon$.
We now truncate the first sum at $k=k_0$ and the second at $k=k_0-1$.
Since the error function and Gaussian factor are uniformly bounded, the omitted terms contribute $O(N^{-k_0-1})$ and $O(N^{-k_0-\frac12})$,
respectively.
Thus we obtain the desired expansion, with an error of order $O(N^{-k_0-\frac12})$, uniformly on compact subsets of $(W_\epsilon\sm K_\epsilon)\times I_\epsilon$. This completes the proof. 
\end{proof}

We are now in a position to prove Theorem~\ref{thm:global one-point function}.

\begin{proof}[Proof of Theorem~\ref{thm:global one-point function}]
Let $\epsilon_1>0$ and $(U_\tau,h_\tau) =(U_{\tau,N}^{\ang{k_0}},h_{\tau,N}^{\ang{k_0}})$ be as constructed in Proposition~\ref{prop:existence and uniqueness}.
Set $\epsilon=\epsilon_1/2$.
For each sufficiently large $N$, choose integers $L<M$ such that
\[
    \tau_L:=\frac{L}{N} \in (\tau_0-\epsilon_1, \tau_0-\epsilon), \quad  \tau_M:=\frac{M}{N} \in I_\epsilon.
\]

Let $z\in\interior S_{\tau_0+\epsilon_1}\sm S_{\tau_0-\epsilon_1}$,
so that $\chi_+(z)=1$ and $\chi_-(z)=0$.
By~\eqref{eq: single layer pot approx}, we have
\[
    \rho_{M,N}(z)-\rho_{L,N}(z)
    =\frac{1}{N}\sum_{n=L}^{M-1}
    \partial_\tau\Delta U_\tau(z)\big|_{\tau=n/N}
    +O(N^{-k_0-\frac12}).
\]
Applying the Gaussian Euler--Maclaurin formula~\eqref{eq: Gaussian EM}
to $\partial_\tau\Delta U_\tau$, we obtain
\begin{align*}
    \rho_{M,N}(z)-\rho_{L,N}(z)
    &= \int_{\tau_L}^{\tau_M} \partial_\tau \Delta U_\tau(z) \ud \tau -\frac{1}{2N}\Bigl[\partial_\tau \Delta U_\tau (z)\Bigr]_{\tau_L}^{\tau_M}
    + \sum_{k=1}^{k_0} \frac{1}{N^{2k}}\frac{B_{2k}}{(2k)!}\Bigl[\partial_\tau^{2k}\Delta U_\tau(z)\Bigr]_{\tau_L}^{\tau_M}
    +O(N^{-k_0-\frac{1}{2}})\\
    &= \mathbf{M}_{\tau_M}^{\ang{k_0}}[\Delta U_\tau(z)]-\mathbf{M}_{\tau_L}^{\ang{k_0}}[\Delta U_\tau(z)] +O(N^{-k_0-\frac{1}{2}}).
\end{align*}
Here, the error bound is uniform for $z$ in compact
subsets of $\interior S_{\tau_0+\epsilon_1}\sm S_{\tau_0-\epsilon_1}$, provided that $\tau_L$ and $\tau_M$ remain in compact
subsets of $(\tau_0-\epsilon_1,\tau_0-\epsilon)$ and $I_\epsilon$, respectively.

We now choose $L=L_N$ such that $\tau_L=L/N$ remains in a fixed compact subinterval of $(\tau_0-\epsilon_1,\tau_0-\epsilon)$, and write $\tau=\tau_M\in I_\epsilon$.
Rearranging the preceding identity, we obtain
\[
    \rho_{M,N}(z)= \mathbf{M}_{\tau}^{\ang{k_0}}[\Delta U_\tau(z)]- \mathbf{M}_{\tau_L}^{\ang{k_0}}[\Delta U_\tau(z)] +\rho_{L, N}(z)+ O(N^{-k_0-\frac{1}{2}}),
\]
and define
\begin{equation*}
    \VV_\epsilon = \interior S_{\tau_0+\epsilon_1} \sm S_{\frac12(\tau_L + \tau_0-\epsilon)} \supset S_{\tau_0+\epsilon}\sm \interior S_{\tau_0-\epsilon}.
\end{equation*}

By Lemma~\ref{lem: EM expansion}, $\mathbf{M}_\tau^{\ang{k_0}}[\Delta U_\tau]$ has the asymptotic expansion~\eqref{eq:one-point density simply}.
It therefore remains to show that the two terms associated with the lower endpoint $\tau_L$ are of order $O(N^{-k_0-\frac12})$.
Applying Lemma~\ref{lem: EM expansion} at $\tau=\tau_L$, we obtain
\[
    |\mathbf{M}_{\tau_L}^{\ang{k_0}}[ \Delta U_\tau](z)| \le C(N^{-k_0-\frac12} + e^{-NV_{\tau_L}^2(z)}), \quad z\in \VV_\epsilon,
\]
where $C$ can be chosen uniformly for $z$ in compact
subsets of $\VV_\epsilon$.
Similarly, the density bound~\eqref{eq:density bound} gives
\[
    |\rho_{L,N}(z)| \le C'e^{-NV_{\tau_L}^2(z)}, \quad z\in \VV_\epsilon,
\]
for a uniform $C'$ for the same reason. 

Since $\tau_L$ remains in a fixed compact subinterval of $(\tau_0-\epsilon_1,\tau_0-\epsilon)$, the separation between $\VV_\epsilon$ and $S_{\tau_L}$ is uniformly positive.
Consequently, $V_{\tau_L}$ is bounded below by a positive constant on the compact subsets under consideration, uniformly for sufficiently large $N$. It follows that $e^{-NV_{\tau_L}^2}=O(N^{-k_0-\frac12})$.
Combining these estimates, we obtain the desired uniform expansion~\eqref{eq:one-point density simply}, which completes the proof.
\end{proof}

\subsection{Explicit computation of low-order terms}
\label{subsec:comput low-order}

In this subsection, we prove Propositions~\ref{prop:EHG} and~\ref{prop:pot asymp}, which provide explicit formulae
for the first few coefficients in the asymptotic expansions.

By virtue of Remark~\ref{rem:bulk exterior asymptotics}, the coefficients of $\Theta$ should agree with the known bulk expansion of the one-point function.
More precisely, recalling the expansion of $\Theta$ in~\eqref{def of expansions of Theta H G h tau}, we choose
\[
    \Delta \Theta = \sum_{k=0}^{k_0} N^{-k}\Delta \Theta_k
\]
to match the bulk expansion~\eqref{eq:bulk one-point function} and then verify whether such choice solves the semiclassical equation~\eqref{eq:semiclassical equation}; see also~\cite{Am13,AHM10,AHM11,Eng00,BBS08} for further details about the bulk expansion.

We next recall the leading-order coefficients obtained in Subsection~\ref{subsec:lemma solution}.
In particular, $E_{0,\tau}=0$, and upon choosing $a_0=0$, we have
\begin{equation}
\label{eq: zero order EHG}
    \Theta_0= Q, \qquad H_{0,\tau}= \breve{Q}_\tau, \qquad G_{0,\tau} =-\frac{V_\tau}{2}.
\end{equation}
Moreover,~\eqref{eq: E 1 tau} gives $E_{1,\tau}=-1/2$.
We now proceed to compute the next-order coefficients.

\begin{proof}[Proof of Proposition~\ref{prop:EHG}]
We first determine $H_{1,\tau}$ and $G_{1,\tau}$ in terms of $\Theta_1$ and $a_1$.
By~\eqref{eq: Poisson Htau} and $E_{1,\tau}=-1/2$, we obtain that 
\begin{equation}  \label{eq: H1 tau}
 H_{1,\tau}
 = \P_\tau \Theta_1 -\frac{1}{2} + 2a_1\log |\phi_\tau|. 
\end{equation}
Then, solving the defining relation~\eqref{def of E tau} for $G_{1,\tau}$ gives
\begin{equation} \label{eq: G1 tau v0}
G_{1,\tau}
= \frac{(\P_\tau-\mathbf{I})\Theta_1}{2V_\tau} + a_1\frac{\log |\phi_\tau|}{V_\tau}. 
\end{equation} 
Recall that the leading-order semiclassical equation~\eqref{eq:semiclassical leading} reads
\begin{equation}
\label{eq: E2 G1}
    \Bigl(4E_{2,\tau}V_\tau^2-2(\P_\tau-\mathbf{I})\Theta_1- 4a_1\log |\phi_\tau| - 2\Bigr) (|\bar{\partial} V_\tau|^2 \partial_\tau V_\tau) =\frac{1}{\sqrt{2}}e^{h_{0,\tau}}.
\end{equation}
By~\eqref{eq:Taylor V general}, \eqref{eq:Taylor log phi} and~\eqref{eq: deriv Vtau}, we have, on $\Gamma_\tau$,
\[
    |\bar{\partial}V_\tau| = \frac{1}{2}\partial_n V_\tau = \frac{\sqrt{2\Delta Q}}{2}, \qquad \partial_\tau V_\tau = -\frac{\partial_n \log |\phi_\tau|}{\partial_n V_\tau} = -\frac{|\phi_\tau'|}{\sqrt{2\Delta Q}}.
\]
Since $V_\tau=0$ and $\log|\phi_\tau|=0$ on $\Gamma_\tau$, evaluating~\eqref{eq: E2 G1} on the boundary gives, independently of $a_1$, 
\[
    e^{h_{0,\tau}} =\sqrt{\Delta Q} |\phi_\tau'|= \exp(\sigma + \log |\phi_\tau'|), \quad \text{on }\Gamma_\tau.
\]
Since $h_{0,\tau}$ is bounded and harmonic in the exterior domain, the uniqueness of the bounded exterior Dirichlet problem gives
$h_{0,\tau}=\P_\tau\sigma+\log|\phi_\tau'|$. Combining this with~\eqref{eq: zero order EHG}, we obtain~\eqref{eq: h 0 tau}.

As in the analysis of the limiting classical equation~\eqref{eq:limiting classical eq}, we compare the Taylor expansions of both sides of~\eqref{eq: E2 G1} in the normal direction.
For this purpose, we use the expansions \eqref{eq:Taylor V general},
\eqref{eq:Taylor log phi} and~\eqref{eq:Taylor phi'}.

Fix $z_0\in\Gamma_\tau$ and write $z=z_0+X\n(z_0)$ for sufficiently small real $X$. 
Recalling the expression for $h_{0,\tau}$ in~\eqref{eq: h 0 tau}, the right-hand side of~\eqref{eq: E2 G1} has the expansion
\begin{align}
\label{eq:Taylor exp h 0 tau-1}
    \frac{1}{\sqrt{2}}e^{h_{0,\tau}} = \frac{|\phi_\tau'(z_0)|}{2} \sqrt{2\Delta Q(z_0)}\Big(1 + (\partial_n \P_\tau\sigma(z_0) +|\phi_\tau'(z_0)|-\kappa(z_0))X + O(X^2)\Big).
\end{align}

We also expand the left-hand side of~\eqref{eq: E2 G1}.
Since $V_\tau=O(X)$ and both $(\P_\tau-\mathbf{I})\Theta_1$ and $\log|\phi_\tau|$ vanish on $\Gamma_\tau$, we first obtain
\begin{align}
    4E_{2,\tau}V_\tau^2-2(\P_\tau-\mathbf{I})\Theta_1 -4a_1\log|\phi_\tau|-2
    =-2-2\bigl(\partial_n(\P_\tau-\mathbf{I})\Theta_1(z_0)
    +2a_1|\phi_\tau'(z_0)|\bigr)X+O(X^2).
\end{align}
Next, using~\eqref{eq: deriv Vtau} together with the Taylor expansions~\eqref{eq:Taylor V general} and~\eqref{eq:Taylor log phi}, we have
\begin{align*}
    |\bar{\partial} V_\tau|^2 \partial_\tau V_\tau &= (2\Delta Q(z_0))\Big|\frac{1}{2}+(2\partial_n\sigma(z_0)-\kappa(z_0))\frac{X}{6}+O(X^2)\Big|^2 \Big(-\frac{\log |\phi_\tau|}{V_\tau}\Big)\\
    &= -\frac{|\phi_\tau'(z_0)|}{4} \sqrt{2\Delta Q(z_0)}\bigl(1+(\partial_n\sigma(z_0)- \kappa(z_0))X + O(X^2)\bigr).
\end{align*}
Combining these expansions, we conclude that the left-hand side of~\eqref{eq: E2 G1} is
\begin{equation}
    \frac{|\phi_\tau'(z_0)|}{2}\sqrt{2\Delta Q(z_0)}
    \Big(1+\bigl(\partial_n(\P_\tau-\mathbf{I})\Theta_1(z_0)
    +\partial_n\sigma(z_0)
    +2a_1|\phi_\tau'(z_0)|-\kappa(z_0)\bigr)X
    +O(X^2)\Big).
\end{equation}

Comparing the coefficients of $X$ with those in~\eqref{eq:Taylor exp h 0 tau-1}, we obtain
\[
    \partial_n(\P_\tau-\mathbf{I})(\Theta_1-\sigma)
    +(2a_1-1)|\phi_\tau'|=0,
    \qquad \text{on }\Gamma_\tau.
\]
This condition is satisfied by the choice
\[
    \Theta_1=\sigma,\qquad a_1=\frac12,
\]
which shows that the choice~\eqref{eq:theta normalisation} is admissible.
Substituting these values into \eqref{eq: G1 tau v0} gives rise to ~\eqref{eq: G 1 tau}.

\medskip 

We now turn to the Hele-Shaw case, where $\Delta Q\equiv1$.
In this setting, $\sigma\equiv0$, and hence \eqref{eq: h 0 tau} reduces to $h_{0,\tau}=\log|\phi_\tau'|$ on $W_\epsilon\sm K_\epsilon$.
We again use the Taylor expansions \eqref{eq:Taylor log phi} and~\eqref{eq:Taylor phi'}, together with~\eqref{eq:Taylor V Hele-Shaw}.

Since the choice $a_1=1/2$ already ensures that the constant and linear terms in the normal expansions of both sides of~\eqref{eq: E2 G1} agree, we now compare the coefficients of $X^2$.
Indeed, since $V_\tau^2=O(X^2)$, the boundary value of $E_{2,\tau}$ first enters the expansion at order $X^2$.

For the right-hand side of~\eqref{eq: E2 G1}, by differentiating twice in the normal direction at $z_0\in\Gamma_\tau$, we obtain
\begin{equation}
\label{eq:deriv 2 RHS}
    \partial_n^2\Big(\frac{1}{\sqrt{2}}e^{h_{0,\tau}}\Big)(z_0)
    =\partial_n^2\Big(\frac{1}{\sqrt{2}}|\phi_\tau'|\Big)(z_0)
    = \frac{|\phi_\tau'(z_0)|}{\sqrt{2}}
    \Big(\re \Big(\n^2\big(\frac{\phi_\tau'''}{\phi_\tau'}-\frac{1}{2}\frac{\phi_\tau''^2}{\phi_\tau'^2}\big)\Big)(z_0)+\frac{1}{2}\frac{|\phi_\tau''(z_0)|^2}{|\phi_\tau'(z_0)|^2}\Big).
\end{equation}

For the left-hand side of~\eqref{eq: E2 G1},
using $\sigma\equiv0$ and $a_1=1/2$, we first have
\[
    4E_{2,\tau}V_\tau^2-2(\P_\tau-\mathbf{I})\sigma
    -4a_1\log|\phi_\tau|-2
    =4E_{2,\tau}V_\tau^2-2\log|\phi_\tau|-2.
\]
By the normal Taylor expansions
\eqref{eq:Taylor V Hele-Shaw}
and~\eqref{eq:Taylor log phi}, this becomes
\begin{align*}
    4E_{2,\tau}V_\tau^2-2\log|\phi_\tau|-2
    &=-2-2|\phi_\tau'(z_0)|X +\Big(8E_{2,\tau}(z_0)
    +|\phi_\tau'(z_0)|\kappa(z_0)\Big)X^2
    +O(X^3).
\end{align*} 
Moreover, differentiating the Taylor expansion
\eqref{eq:Taylor V Hele-Shaw} with respect to
the local coordinates $X$ and $Y$, we obtain
\begin{align*}
    |\bar{\partial}V_\tau|^2
    &= \frac{1}{2}\Big|1-\frac{\kappa(z_0)}{3}X+\Big(\frac{\kappa(z_0)^2}{3} - \frac{i\partial_s\kappa(z_0)}{6}\Big)X^2 + O(X^3)\Big|^2\\
    &= \frac{1}{2}\Big(1-\frac{2\kappa(z_0)}{3}X +\frac{7\kappa(z_0)^2}{9}X^2 +O(X^3)\Big).
\end{align*}
On the other hand, using~\eqref{eq: deriv Vtau}
together with the Taylor expansions
\eqref{eq:Taylor V Hele-Shaw}
and~\eqref{eq:Taylor log phi}, we have
\begin{align*}
    \partial_\tau V_\tau
    &=-\frac{|\phi_\tau'(z_0)|}{\sqrt{2}}\Big(1-\frac{\kappa(z_0)}{3}X
    +\Big(\frac{1}{6}\re \Big(\n^2\big(\frac{\phi_\tau'''}{\phi_\tau'}-3 \frac{\phi_\tau''}{\phi_\tau} + 2\frac{\phi_\tau'^2}{\phi_\tau^2}\big)\Big)(z_0)
    -\frac{\kappa(z_0)^2}{6}\Big)X^2+O(X^3)\Big).
\end{align*}

Combining the preceding Taylor expansions and collecting the terms of order $X^2$, we obtain
\begin{align*}
    &\quad \partial_n^2 \Bigl[
    \Bigl(4E_{2,\tau}V_\tau^2
    -2(\P_\tau-\mathbf{I})\sigma
    -4a_1\log|\phi_\tau|-2\Bigr)
    \bigl(|\bar{\partial}V_\tau|^2\partial_\tau V_\tau\bigr)
    \Bigr](z_0)\\
    &= \sqrt{2}|\phi_\tau'(z_0)|
    \biggl(
    -4E_{2,\tau}(z_0)
    -\frac{3}{2}|\phi_\tau'(z_0)|\kappa(z_0)
    +\frac{5\kappa(z_0)^2}{6} 
    +\frac{1}{6}\re\Big(
    \n^2\big(
    \frac{\phi_\tau'''}{\phi_\tau'}
    -3\frac{\phi_\tau''}{\phi_\tau}
    +2\frac{\phi_\tau'^2}{\phi_\tau^2}
    \big)\Big)(z_0)
    \biggr).
\end{align*}
Comparing this expression with the second normal derivative of the right-hand side in~\eqref{eq:deriv 2 RHS}, we obtain the following explicit formula for $E_{2,\tau}$ on $\Gamma_\tau$:
\begin{align}
\label{eq: E2 prelim}
\begin{split}
    E_{2,\tau}(z_0) 
    &= \frac{1}{24} \re \Big(\n^2\big(\frac{\phi_\tau'''}{\phi_\tau'}-3 \frac{\phi_\tau''}{\phi_\tau} + 2\frac{\phi_\tau'^2}{\phi_\tau^2}\big)\Big)(z_0)-\frac{1}{8}\re \Big(\n^2\big(\frac{\phi_\tau'''}{\phi_\tau'}-\frac{1}{2}\frac{\phi_\tau''^2}{\phi_\tau'^2}\big)\Big)(z_0) 
    \\
    &\quad -\frac{1}{16}\frac{|\phi_\tau''(z_0)|^2}{|\phi_\tau'(z_0)|^2} -\frac{3}{8}|\phi_\tau'(z_0)|\kappa(z_0)+\frac{5}{24}\kappa(z_0)^2.
\end{split}
\end{align}

Since $V_\tau=0$ on $\Gamma_\tau$, the definition of $E_\tau$ in~\eqref{def of E tau} gives $E_{2,\tau}=H_{2,\tau}-\Theta_2$ on $\Gamma_\tau$. 
Thus, it remains to show that~\eqref{eq: E2 prelim} simplifies to~\eqref{eq: Hele-Shaw E2}.

Using the identities for the unit normal and curvature in~\eqref{def of unit normal} and~\eqref{def of kappa curvature}, together with the definition of the Schwarzian derivative in~\eqref{def of (pre) Schwarzian}, we obtain 
\begin{align*}
    &\quad \frac{1}{24} \re \Big(\n^2\big(\frac{\phi_\tau'''}{\phi_\tau'}-3 \frac{\phi_\tau''}{\phi_\tau} + 2\frac{\phi_\tau'^2}{\phi_\tau^2}\big)\Big)(z_0)-\frac{1}{8}\re \Big(\n^2\big(\frac{\phi_\tau'''}{\phi_\tau'}-\frac{1}{2}\frac{\phi_\tau''^2}{\phi_\tau'^2}\big)\Big)(z_0) 
    \\
    &= -\frac{1}{12}\re (\n^2(z_0)\{\phi_\tau,z_0\}) -\frac{|\phi_\tau'(z_0)|^2}{16}\re\Big( \frac{\phi_\tau^2\phi_\tau''^2}{\phi_\tau'^4}\Big)(z_0)  + \frac{|\phi_\tau'(z_0)|^2}{12} \Big(1-\frac{3}{2}\re \frac{\phi_\tau\phi_\tau''}{\phi_\tau'^2}\Big)(z_0).
\end{align*}
Finally, observe that
\[
    2\Bigl(\re \frac{\phi_\tau\phi_\tau''}{\phi_\tau'^2}\Bigr)^2
    =\re\Big(\frac{\phi_\tau^2\phi_\tau''^2}{\phi_\tau'^4}\Big)
    +\frac{|\phi_\tau''|^2}{|\phi_\tau'|^4},
    \qquad \text{on }\Gamma_\tau,
\]
where we have used $|\phi_\tau|=1$ on $\Gamma_\tau$.
Combining this identity with \eqref{def of kappa curvature}, after straightforward simplifications, we conclude that
\begin{align*}
    E_{2,\tau}(z_0)
    &= -\frac{1}{12}\re (\n^2(z_0)\{\phi_\tau, z_0\}) -\frac{|\phi_\tau'(z_0)|^2}{6}+\frac{\kappa(z_0)^2}{12}. 
\end{align*} 
This proves~\eqref{eq: Hele-Shaw E2} and completes the proof of Proposition~\ref{prop:EHG}.
\end{proof}

We next prove Proposition~\ref{prop:pot asymp}.
Recall that the coefficients $\Lambda_{k,\tau}$ and $\Sigma_{k,\tau}$ in~\eqref{eq:EM corrected Utau} arise from collecting the error-function and Gaussian terms obtained by applying the Euler--Maclaurin correction~\eqref{def of EM correction} to the ansatz~\eqref{def of ansatz Utau}.
The resulting expansion follows from the boundedness of the coefficient functions and their $\tau$-derivatives on compact subsets of the common boundary neighbourhood, which also ensures the stated remainder estimate.

We now compute the coefficients needed for $k_0=3$, using Proposition~\ref{prop:EHG} and the moving-boundary identities established in Lemma~\ref{lem:moving boundary}.

\begin{proof}[Proof of Proposition~\ref{prop:pot asymp}]
We first compute $\Lambda_{k,\tau}$.
Recall from~\eqref{eq: zero order EHG} and~\eqref{eq: H1 tau}, together with $\Theta_1=\sigma$ and $a_1=1/2$, that
\[
    H_{0,\tau}=\breve Q_\tau,\qquad
    H_{1,\tau}=\P_\tau\sigma-\frac12+\log|\phi_\tau|.
\] 
By the moving-boundary identity~\eqref{eq: deriv H0}, we have
\[
    \partial_\tau H_{0,\tau}
    =\partial_\tau\breve Q_\tau
    =2\log|\phi_\tau|.
\]
Consequently, the definition~\eqref{def of Lambda}
gives
\[
    \Lambda_{0,\tau}=H_{0,\tau}=\breve Q_\tau,\qquad
    \Lambda_{1,\tau}
    =H_{1,\tau}-\frac12\partial_\tau H_{0,\tau}
    =\P_\tau\sigma-\frac12.
\]
This establishes~\eqref{eq: Lambda tau}.

Next, we prove~\eqref{eq: Sigma tau}.
Differentiating the ansatz~\eqref{def of ansatz Utau}, we obtain
\[
    \frac{1}{N}\partial_\tau U_\tau
    =\frac{1}{N}\partial_\tau H_\tau
    \frac{\erfc(-\sqrt{N}V_\tau)}{2}
    +\Bigl(E_\tau\partial_\tau V_\tau
    +\frac{1}{N}\partial_\tau G_\tau\Bigr)
    \frac{e^{-NV_\tau^2}}{\sqrt{\pi N}}.
\]
Recall from~\eqref{eq: zero order EHG}
and~\eqref{eq: E 1 tau} that
$E_{0,\tau}=0$, $E_{1,\tau}=-1/2$
and $G_{0,\tau}=-V_\tau/2$.
It follows that
\[
    E_\tau\partial_\tau V_\tau
    +\frac{1}{N}\partial_\tau G_\tau
    =-\frac{1}{N}\partial_\tau V_\tau+O(N^{-2}).
\]

Differentiating once more and retaining the Gaussian
terms up to order $N^{-1}$, we find
\begin{align*}
    \frac{1}{N^2}\partial_\tau^2 U_\tau
    &=\frac{1}{N^2}\partial_\tau^2 H_\tau
    \frac{\erfc(-\sqrt{N}V_\tau)}{2} +\frac{1}{N}
    \Bigl(  (\partial_\tau H_{0,\tau})(\partial_\tau V_\tau) +2V_\tau(\partial_\tau V_\tau)^2  +O(N^{-1})
    \Bigr)   \frac{e^{-NV_\tau^2}}{\sqrt{\pi N}}.
\end{align*}
Note here that by \eqref{eq: deriv H0} and~\eqref{eq: deriv Vtau}, we have
\[
    (\partial_\tau H_{0,\tau})(\partial_\tau V_\tau)
    +2V_\tau(\partial_\tau V_\tau)^2
    =0.
\]
Thus, the Gaussian coefficient in
$N^{-2}\partial_\tau^2 U_\tau$ is of order $O(N^{-2})$.
The same holds for all higher derivatives
$N^{-m}\partial_\tau^m U_\tau$, $m\ge 2$,
since differentiation of the Gaussian factor
does not decrease the order in $N^{-1}$,
while the corresponding error-function coefficients
are already of order $O(N^{-2})$.

Consequently, by the Euler--Maclaurin correction
\eqref{def of EM correction}, only the original
ansatz and the first derivative contribute
to $\Sigma_{0,\tau}$ and $\Sigma_{1,\tau}$.
We therefore obtain
\[
    \Sigma_{0,\tau}=G_{0,\tau}=-\frac{V_\tau}{2},
    \qquad
    \Sigma_{1,\tau}
    =G_{1,\tau}+\frac12\partial_\tau V_\tau.
\]
Finally, substituting~\eqref{eq: G 1 tau} and~\eqref{eq: deriv Vtau}, we obtain the expression for $ \Sigma_{1,\tau} $ in ~\eqref{eq: Sigma tau}.

Finally, we prove~\eqref{eq: Lambda - Theta Hele-Shaw}.
In the Hele-Shaw case, since $\sigma\equiv0$, \eqref{eq: H1 tau} reduces to
\[
    H_{1,\tau}=-\frac12+\log|\phi_\tau|.
\]
By the definition~\eqref{def of Lambda},
\[
    \Lambda_{2,\tau}
    =H_{2,\tau}-\frac12\partial_\tau H_{1,\tau}
    +\frac1{12}\partial_\tau^2 H_{0,\tau}.
\]
Moreover, since $V_\tau=0$ on $\Gamma_\tau$, the definition of $E_\tau$ in~\eqref{def of E tau} gives $H_{2,\tau}-\Theta_2=E_{2,\tau}$
on $\Gamma_\tau$.
Consequently, using $H_{0,\tau}=\breve Q_\tau$ from~\eqref{eq: zero order EHG} and ~\eqref{eq: deriv H0 2}, we obtain, on $\Gamma_\tau$,
\begin{align*}
    \Lambda_{2,\tau}-\Theta_2
    =H_{2,\tau}-\Theta_2
    -\frac12\partial_\tau H_{1,\tau}
    +\frac1{12}\partial_\tau^2 H_{0,\tau}=E_{2,\tau}
    -\frac12\partial_\tau\log|\phi_\tau|
    +\frac1{12}\partial_\tau^2\breve Q_\tau =E_{2,\tau}+\frac{|\phi_\tau'|^2}{6}.
\end{align*}
Combining this with~\eqref{eq: Hele-Shaw E2}, we obtain~\eqref{eq: Lambda - Theta Hele-Shaw}, which completes the proof. 
\end{proof}

\subsection{Large-\texorpdfstring{$N$}{N} expansion of linear statistics}
\label{subsec:linear statistics}

In this subsection, we establish the asymptotic expansion of linear statistics in Proposition~\ref{prop:full linear statistics}
and derive the explicit formulae in Corollary~\ref{Cor_linear stat explicit}.

\begin{proof}[Proof of Proposition~\ref{prop:full linear statistics}]
Fix $\tau\in I_\epsilon$ and a nonnegative integer $k_0$.
Since $V_\tau$ vanishes on $\Gamma_\tau$ and $\partial_n V_\tau=\sqrt{2\Delta Q}>0$ there, by~\eqref{eq:Taylor V general}, we may choose $v_{\max}>0$ sufficiently small so that
\[
    \VV=\{z\in\VV_\epsilon:|V_\tau(z)|\le v_{\max}\}
\]
is a compact neighbourhood of $\Gamma_\tau$ contained in $\VV_\epsilon$. (We recall here that $\VV_\epsilon$ is given in \eqref{def of VV epsilon}.)
For each $z\in\VV$, let $z_0\in\Gamma_\tau$ denote its unique closest point on $\Gamma_\tau$. We may then use the local coordinates
$z=z(z_0,v)$, where $v=V_\tau(z)$.

Write the normal coordinate map as
\[
    z(z_0,v)=z_0+X(z_0,v)\n(z_0),    \qquad z_0\in\Gamma_\tau,\quad
    v\in[-v_{\max},v_{\max}],
\]
where $X(z_0,v)$ is the signed normal displacement determined by $V_\tau(z(z_0,v))=v$.
Since $\partial_s\n=\kappa\t$, the Jacobian of
this coordinate transformation is
$\partial_v X(z_0,v)(1+\kappa(z_0)X(z_0,v))$.
Thus the normalised area measure transforms as
\begin{equation}
    \label{eq:area transform V}
    \ud A(z)=\frac{1}{\pi}
    \partial_v X(z_0,v)
    (1+\kappa(z_0)X(z_0,v))
    \ud v\,\ud s(z_0).
\end{equation}
See also~\cite[Lemma~3.1]{Am25} for the corresponding Jacobian formula in boundary normal coordinates.

We use the coefficient functions $\Theta$, $\Lambda_\tau$ and $\Sigma_\tau$ introduced in~\eqref{eq:EM corrected Utau}.
Recall that $\Lambda_\tau$ extends harmonically across $\Gamma_\tau$ and is harmonic in $\C\sm S_\tau$.
Using ~\eqref{eq:EM corrected Utau} and \eqref{erfc pm sum}, we obtain
\begin{equation}
\label{eq:EM corrected Utau minus Theta}
    \mathbf{M}_\tau^{\ang{k_0}}[U_\tau]
    -\Theta\cdot\one_{S_\tau}
    -\Lambda_\tau\cdot\one_{\C\sm S_\tau}
    =(\Theta-\Lambda_\tau)
    \Big(\frac{\erfc(\sqrt{N}V_\tau)}{2}-\one_{S_\tau}\Big)
    +\Sigma_\tau\frac{e^{-NV_\tau^2}}{\sqrt{\pi N}}
    +O(N^{-k_0}).
\end{equation}

We now combine the global one-point expansion \eqref{eq:one-point density simply} with the bulk expansion~\eqref{eq:one-point density bulk} and the exterior bound~\eqref{eq:density bound}.
In particular, the proof of Theorem~\ref{thm:global one-point function} gives, uniformly for $z\in\VV$,
\[
    \rho_{M,N} = \mathbf{M}_\tau^{\ang{k_0}}[\Delta U_\tau] + O(N^{-k_0-\frac12})= \Delta \mathbf{M}_\tau^{\ang{k_0}}[U_\tau] + O(N^{-k_0-\frac12}). 
\]
We now decompose the integral into the regions
inside, near and outside the droplet.
By the global one-point expansion
\eqref{eq:one-point density simply},
the bulk expansion~\eqref{eq:one-point density bulk}
and the exterior bound~\eqref{eq:density bound},
we obtain
\begin{align*}
    &\quad \int_\C f\rho_{M,N}\ud A
     =\int_{S_\tau\sm\VV}f\Delta\Theta\ud A
    +\int_\VV f\Delta\mathbf{M}_\tau^{\ang{k_0}}[U_\tau]\ud A
    +O(N^{-k_0})\\
    &=\int_{S_\tau}f\Delta\Theta\ud A
    +\int_{\VV\cap S_\tau}
    f\Delta\Big(\mathbf{M}_\tau^{\ang{k_0}}[U_\tau]-\Theta\Big)\ud A 
    +\int_{\VV\sm S_\tau}
    f\Delta\Big(\mathbf{M}_\tau^{\ang{k_0}}[U_\tau]-\Lambda_\tau\Big)\ud A
    +O(N^{-k_0}),
\end{align*}
where we have used the harmonicity of $\Lambda_\tau$
in $\C\sm S_\tau$.

We next apply  \eqref{eq: Green second identity} separately to the integrals over $\VV\cap S_\tau$ and $\VV\sm S_\tau$.
To control the boundary contributions from $\partial\VV$, note that $|V_\tau(z)|=v_{\max}$ for $z\in\partial\VV$.
By~\eqref{eq:EM corrected Utau minus Theta} and \eqref{eq:erfc bound}, we have 
\begin{align*}
    \Bigl|
    \mathbf{M}_\tau^{\ang{k_0}}[U_\tau]
    -\Theta\cdot\one_{S_\tau}
    -\Lambda_\tau\cdot\one_{\C\sm S_\tau}
    \Bigr|
    &=O(N^{-k_0})+O(e^{-cN}),\\
    \Bigl|
    \partial_n
    \Bigl(
    \mathbf{M}_\tau^{\ang{k_0}}[U_\tau]
    -\Theta\cdot\one_{S_\tau}
    -\Lambda_\tau\cdot\one_{\C\sm S_\tau}
    \Bigr)
    \Bigr|
    &=O(N^{-k_0})+O(e^{-cN}),
\end{align*}
uniformly on $\partial\VV$, where $\partial_n$ denotes differentiation in the outward unit normal direction to $\partial\VV$ and $0<c<v_{\max}^2$.

Consequently, the boundary contributions from $\partial\VV$ are absorbed into the $O(N^{-k_0})$ remainder. 
On $\Gamma_\tau$, the outward normals of $\VV\cap S_\tau$ and $\VV\sm S_\tau$ have opposite orientations.
The boundary terms involving $\mathbf{M}_\tau^{\ang{k_0}}[U_\tau]$
therefore cancel, leaving
\begin{align}
\label{eq:linear stat decomp}
\begin{split}
    \int_\C f\rho_{M,N}\ud A
    &=\int_{S_\tau}f\Delta\Theta\ud A
    +\int_\VV\Delta f
    \Big(
    \mathbf{M}_\tau^{\ang{k_0}}[U_\tau]
    -\Theta\cdot\one_{S_\tau}
    -\Lambda_\tau\cdot\one_{\C\sm S_\tau}
    \Big)\ud A\\
    &\quad+\frac{1}{4\pi}
    \int_{\Gamma_\tau}
    \Big(
    f\partial_n(\Lambda_\tau-\Theta)
    -(\Lambda_\tau-\Theta)\partial_n f
    \Big)\ud s
    +O(N^{-k_0}).
\end{split}
\end{align}

Substituting~\eqref{eq:EM corrected Utau minus Theta} into the integral over $\VV$ in~\eqref{eq:linear stat decomp}, we obtain
\begin{align*}
    &\quad \int_\VV \Delta f
    \Big(
    \mathbf{M}_\tau^{\ang{k_0}}[U_\tau]
    -\Theta\cdot\one_{S_\tau}
    -\Lambda_\tau\cdot\one_{\C\sm S_\tau}
    \Big)\ud A
    \\
    & =
    \int_\VV \Delta f\,(\Theta-\Lambda_\tau)
    \Big(
    \frac{\erfc(\sqrt N V_\tau)}{2}
    -\one_{S_\tau}
    \Big)\ud A +
    \int_\VV \Delta f\,\Sigma_\tau
    \frac{e^{-NV_\tau^2}}{\sqrt{\pi N}}\ud A
    +O(N^{-k_0}).
\end{align*} 
For a smooth function $g$ on $[-v_{\max},v_{\max}]$ and any integer $j_0\ge1$, Taylor's theorem and the symmetry of the Gaussian kernel give
\begin{align}
    \label{eq:gaussian expansion}
\begin{split}
    \int_{-v_{\max}}^{v_{\max}} g(v)\frac{e^{-Nv^2}}{\sqrt{\pi N}}\ud v &= \sum_{j=0}^{j_0-1} \frac{g^{(2j)}(0)}{(2j)!}\int_{-v_{\max}}^{v_{\max}} v^{2j} \frac{e^{-Nv^2}}{\sqrt{\pi N}} \ud v +
    O\biggl(\frac{\sup_{|v|\le v_{\max}}|g^{(2j_0)}(v)|}{(2j_0)!}\int_{-v_{\max}}^{v_{\max}} v^{2j_0}\frac{e^{-Nv^2}}{\sqrt{\pi N}} \ud v\biggr) \\
    &= \sum_{j=0}^{j_0-1}\frac{1}{N^{j+1}}\frac{g^{(2j)}(0)}{4^j j!} + O(N^{-j_0-1}). 
\end{split}
\end{align}
Similarly, 
we obtain
\begin{align}
\label{eq:erfc expansion}
\begin{split}
&\quad    \int_{-v_{\max}}^{v_{\max}} g(v)
    \Bigl(\frac{\erfc(\sqrt{N}v)}{2}-\one_{v\le 0}\Bigr)\ud v
    \\
    &=
    \sum_{j=1}^{j_0}
    \frac{g^{(2j-1)}(0)}{(2j-1)!}
    \int_{-v_{\max}}^{v_{\max}}v^{2j-1}
    \Bigl(\frac{\erfc(\sqrt{N}v)}{2}-\one_{v\le 0}\Bigr)\ud v
    +O(N^{-j_0-1}) =
    \sum_{j=1}^{j_0}
    \frac{g^{(2j-1)}(0)}{4^j j!N^j}
    +O(N^{-j_0-1}).
\end{split}
\end{align}

Replacing the finite integration limits by $\R$ introduces only exponentially small errors.
We now apply the change of variables~\eqref{eq:area transform V} to the integral over $\VV$ in~\eqref{eq:linear stat decomp}.
The resulting integrals in the normal coordinate $v$ can be evaluated term by term using \eqref{eq:gaussian expansion} and~\eqref{eq:erfc expansion}.
Since the coefficient functions and their derivatives are uniformly bounded on $\VV$, the remainder estimates are uniform in $z_0\in\Gamma_\tau$.
Integrating over $\Gamma_\tau$ and collecting terms up to order $N^{-k_0+1}$, we obtain the claimed asymptotic expansion with an $O(N^{-k_0})$ remainder.
This completes the proof.
\end{proof}

Finally, we prove Corollary~\ref{Cor_linear stat explicit}.

\begin{proof}[Proof of Corollary~\ref{Cor_linear stat explicit}]
We begin with the decomposition~\eqref{eq:linear stat decomp},
taking $k_0=3$.
By~\eqref{eq:bulk one-point function},
the bulk contribution is given by
\begin{equation}
    \label{eq:linear stat bulk}
    \int_{S_\tau}f \Delta \Theta \ud A = \int_{S_\tau} f\Bigl(\Delta Q +\frac{1}{N}\Delta \sigma + \frac{1}{3N^2}\Delta\Bigl( \frac{\Delta \sigma}{\Delta Q}\Bigr)\Bigr)\ud A.
\end{equation}

We next evaluate the Gaussian contributions from the neighbourhood $\VV$.
Recall from~\eqref{eq:area transform V} that
\[
    J(z_0,v):=\partial_v X(z_0,v)
    (1+\kappa(z_0)X(z_0,v))
\]
is the Jacobian factor of the normal-coordinate transformation.
Applying~\eqref{eq:gaussian expansion}, we obtain, for $k=0,1$,
\begin{align*}
&\quad     \frac{1}{N^k}\int_\VV \Delta f\Sigma_{k,\tau} \frac{e^{-NV_\tau^2}}{\sqrt{\pi N}}\ud A
\\
&= \sum_{j=0}^{1-k} \frac{1}{N^{k+j+1}} \frac{1}{4^j j!\pi} \int_{\Gamma_\tau} \partial_v^{2j}\Big|_{v=0}\Bigl(\Delta f(z(z_0,v))\Sigma_{k,\tau}(z(z_0,v))J(z_0,v)\Bigr)\ud s(z_0) +O(N^{-3})
\end{align*} 
Similarly, applying~\eqref{eq:erfc expansion} to the complementary error function contributions yields, for $k=0,1$,
\begin{align*}
    &\quad \frac{1}{N^k}\int_\VV  \Delta f (\Theta_{k}-\Lambda_{k,\tau}) \Big(\frac{\erfc(\sqrt{N}V_\tau)}{2}-\one_{S_\tau}\Big)\ud A \\
    &= \sum_{j=1}^{2-k}\frac{1}{N^{k+j}} \frac{1}{4^j j!\pi}\int_{\Gamma_\tau} \partial_v^{2j-1}\Big|_{v=0}\Bigl(\Delta f(z(z_0,v)) (\Theta_k-\Lambda_{k,\tau})(z(z_0, v)) J(z_0,v)\Bigr)\ud s(z_0) + O(N^{-3}). 
\end{align*}  

Recall from the normal-coordinate transformation
\eqref{eq:area transform V} that $v=V_\tau(z)$, where $z=z_0+X(z_0,v)\n(z_0)$ with $z_0\in\Gamma_\tau$. 
By the Taylor expansion~\eqref{eq:Taylor V general}, we have
\[
    \frac{v}{\sqrt{2\Delta Q(z_0)}} = X(z_0,v) + \frac{2\partial_n\sigma(z_0)-\kappa(z_0)}{6} X(z_0,v)^2 + O(X^3).
\]
Since $\partial_v=(\partial_n V_\tau)^{-1}\partial_n$, the chain rule gives, at $v=0$,
\begin{align*}
    \partial_v\Big|_{v=0}
    =\frac{1}{\sqrt{2\Delta Q(z_0)}}\partial_n,\qquad \partial_v^2\Big|_{v=0}
    =\frac{1}{2\Delta Q(z_0)}
    \biggl(
    \partial_n^2
    -\frac{2\partial_n\sigma(z_0)-\kappa(z_0)}{3}
    \partial_n
    \biggr).
\end{align*} 
Moreover, the Jacobian factor satisfies 
\begin{equation} \label{eq: Jacobian deriv}
 J(z_0,0) = \frac{1}{\sqrt{2\Delta Q(z_0)}}, \qquad 
    \partial_v J(z_0,0)= \frac{2\kappa(z_0)-\partial_n\sigma(z_0)}{3\Delta Q(z_0)}.
\end{equation}

By~\eqref{eq: Sigma tau}, we have
\[
    \Sigma_{0,\tau}(z(z_0,v))=-\frac{v}{2},
    \qquad
    \Sigma_{1,\tau}(z_0)
    =\frac{\partial_n(\P_\tau\sigma-\sigma)(z_0)}
    {2\sqrt{2\Delta Q(z_0)}},
\]
for $z_0\in\Gamma_\tau$. 
In particular, we have 
\begin{align*}
    \Sigma_{0,\tau}(z_0)=0, \qquad
    \partial_v\Sigma_{0,\tau}(z_0)=-\frac12,
    \qquad
    \partial_v^2\Sigma_{0,\tau}(z_0)=0. 
\end{align*}
Combining these identities with \eqref{eq: Jacobian deriv}, we find
\begin{align*}
    \bigl(\Delta f\Sigma_{0,\tau}J\bigr)(z_0,0)&= 0,\\
    \partial_v^2\bigl(\Delta f\Sigma_{0,\tau}J\bigr)(z_0,0)
    &= \frac{\Delta f(z_0)}{\Delta Q(z_0)}\Big(\frac{1}{3}\partial_n\sigma(z_0)-\frac{2}{3}\kappa(z_0)\Big)
    -\frac{\partial_n \Delta f(z_0)}{2\Delta Q(z_0)},\\
    \bigl(\Delta f\Sigma_{1,\tau}J\bigr)(z_0,0)&= \Delta f(z_0) \frac{\partial_n(\P_\tau\sigma-\sigma)(z_0)}{4\Delta Q(z_0)}.
\end{align*}
Then by using ~\eqref{eq:area transform V} and~\eqref{eq:gaussian expansion}, we obtain 
\begin{equation}
\label{eq:linear stat Sigma}
    \int_\VV \Delta f \Big(\Sigma_{0,\tau}+\frac{1}{N}\Sigma_{1,\tau}\Big) \frac{e^{-NV_\tau^2}}{\sqrt{\pi N}}\ud A
    = \frac{1}{N^2}\frac{1}{4\pi}\int_{\Gamma_\tau} \frac{\Delta f}{\Delta Q}\Bigl(\partial_n\P_\tau \sigma-\frac{2}{3}\partial_n\sigma -\frac{2}{3}\kappa\Bigr) -\frac{\partial_n \Delta f}{2\Delta Q}\ud s +O(N^{-3}).
\end{equation}

We next consider the complementary error function contributions.
By~\eqref{eq: Lambda tau}, we have
\[
    \Theta_0-\Lambda_{0,\tau} = Q-\breve{Q}_\tau = V_\tau^2, \qquad \Theta_1-\Lambda_{1,\tau}= \sigma- \P_\tau\sigma +\frac{1}{2}.
\]
Using the normal-coordinate identities derived above, we obtain, for $z_0\in\Gamma_\tau$,
\begin{align*}
    \partial_v\bigl(\Delta f(\Theta_0-\Lambda_{0,\tau})J\bigr)(z_0,0) &= 0,\\
    \partial_v^3\bigl(\Delta f(\Theta_0-\Lambda_{0,\tau})J\bigr)(z_0,0) &= 6 \partial_v\bigl((\Delta f) J\bigr)(z_0,0)
    = \frac{\Delta f(z_0)}{\Delta Q(z_0)}(4\kappa(z_0)-2\partial_n \sigma(z_0))+\frac{3\partial_n\Delta f(z_0)}{\Delta Q(z_0)},\\
    \partial_v\bigl(\Delta f(\Theta_1-\Lambda_{1,\tau})J\bigr)(z_0,0) &= 
    \frac{\Delta f(z_0)}{\Delta Q(z_0)}\Bigl(-\frac{\partial_n(\P_\tau\sigma-\sigma)(z_0)}{2}+\frac{1}{3}\kappa(z_0) -\frac{1}{6}\partial_n\sigma(z_0)\Bigr) +
    \frac{\partial_n\Delta f(z_0)}{4\Delta Q(z_0)}.
\end{align*} 

Substituting these identities into ~\eqref{eq:erfc expansion}, we obtain
\begin{equation}
    \label{eq:linear stat erfc}
    \begin{split} 
   &\quad \int_\VV \Delta f(\Theta-\Lambda_\tau)\Big(\frac{\erfc(\sqrt{N}V_\tau)}{2}-\one_{S_\tau}\Big)\ud A 
   \\
   &= \frac{1}{N^2}\frac{1}{4\pi}\int_{\Gamma_\tau} \frac{\Delta f}{\Delta Q}\Bigl(-\frac{1}{2}\partial_n \P_\tau\sigma +\frac{1}{12}\partial_n\sigma+\frac{5}{6}\kappa\Bigr)+\frac{5\partial_n\Delta f}{8\Delta Q}\ud s +O(N^{-3}).
    \end{split}
\end{equation}
Combining~\eqref{eq:linear stat Sigma} and~\eqref{eq:linear stat erfc}, we conclude that
\begin{equation}
    \label{eq:linear stat VV}
    \begin{split} 
    &\quad    \int_{\VV} \Delta f \Big(\mathbf{M}_\tau^{\ang{k_0}}[U_\tau] -\Theta \cdot\one_{S_\tau}-\Lambda_\tau \cdot \one_{\C\sm S_\tau}\Big)\ud A\\
    & = \frac{1}{N^2}\frac{1}{4\pi}\int_{\Gamma_\tau} \frac{\Delta f}{\Delta Q} \Bigl(\frac{1}{2}\partial_n\P_\tau\sigma -\frac{7}{12}\partial_n\sigma +\frac{\kappa}{6}\Bigr) +\frac{\partial_n\Delta f}{8\Delta Q}\ud s + O(N^{-3}).    
    \end{split}
\end{equation}
 
It remains to evaluate the boundary term in~\eqref{eq:linear stat decomp}.
By~\eqref{eq:bulk one-point function} and~\eqref{eq: Lambda tau}, together with $Q-\breve Q_\tau=V_\tau^2$ and $\P_\tau\sigma=\sigma$ on $\Gamma_\tau$, we obtain
\begin{align}
    \label{eq:linear stat boundary}
\begin{split}
    &\quad \frac{1}{4\pi}\int_{\Gamma_\tau}\Big(f\partial_n(\Lambda_\tau-\Theta)-(\Lambda_\tau-\Theta)\partial_n f\Big)\ud s \\
    &= \frac{1}{N}\frac{1}{4\pi}\int_{\Gamma_\tau} f\partial_n(\P_\tau\sigma-\sigma) + \frac{1}{2}\partial_n f\ud s+\frac{1}{N^2}\frac{1}{4\pi}\int_{\Gamma_\tau}f\partial_n(\Lambda_{2,\tau}-\Theta_2) - (\Lambda_{2,\tau}-\Theta_2)\partial_n f\ud s.
\end{split}
\end{align}
Finally, combining~\eqref{eq:linear stat bulk}, \eqref{eq:linear stat VV} and~\eqref{eq:linear stat boundary} in~\eqref{eq:linear stat decomp}, we obtain \eqref{eq:linear stat formula}.
This completes the proof.
\end{proof}

\section{Multiply connected case}
\label{sec:main multiply}

This section is devoted to the proof of Theorem~\ref{thm: free energy exp} for multiply connected droplets.
Throughout this section, we assume that the external potential $Q$ is $1$-admissible and off-critical, with a multiply connected droplet $S$.
By condition~\textup{(A3)} in Assumption~\ref{Assumption of Q in main}, the complement of $S$ consists of a unique unbounded component $\Omega_\infty$ and finitely many bounded components $\Omega_1,\ldots,\Omega_d$.
Moreover, the boundary $\partial S$ is a union of pairwise disjoint regular real-analytic Jordan curves, i.e. 
\begin{equation} \label{def of bdy of droplet MCD}
\partial S=\Gamma_\infty\cup\Gamma_1\cup\cdots\cup\Gamma_d,
\end{equation}
where $\Gamma_\infty=\partial\Omega_\infty$ and
$\Gamma_j=\partial\Omega_j$ for $j=1,\ldots,d$.

The overall strategy of the proof of Theorem~\ref{thm: free energy exp} for multiply connected droplets is the same as in the simply connected case treated above.
The main difference lies in the choice of the reference model for the deformation argument (see Subsection~\ref{subsec:outline}).
While the Ginibre ensemble serves as the reference model in the simply connected case, we first need to construct a reference model with a droplet of prescribed topology and establish its free energy expansion.

The deformation argument itself requires only relatively straightforward modifications.
For each inner boundary component, the role of the orthogonal polynomials is taken over by the partial Bergman kernels, obtained by applying the Gram--Schmidt process to powers of $z-a$ in reverse order, where $a$ is a point in the corresponding bounded complementary component.
This amounts to replacing weighted Laplacian growth driven by a source at infinity with that driven by a finite source at $a$.
Consequently, the quantities associated with each inner boundary component are expressed in terms of the corresponding interior rather than exterior conformal map.
With these modifications, the remainder of the proof proceeds along the same lines as in the simply connected case.

\subsection{Reference free energy: the Ginibre ensemble with multiple point charge insertions}

In the earlier works~\cite{BSY25,BYY26}, which consider a special class of Hele--Shaw potentials allowing for doubly connected droplets, the reference model in the doubly connected case is provided by the potential $|z|^2-2c\log|z|$ with $c>0$, whose droplet is an annulus;
cf. \cite[Figure 5]{BSY25} and \cite[Figure 3]{BYY26}.
For general multiply connected droplets, a natural choice for the reference model is a Hele--Shaw type potential of the form
\begin{equation}\label{def of Gin multi pot}
    Q(z) = |z|^2 -\sum_{j=1}^d 2c_j \log |z-a_j|, \qquad c_1,\ldots, c_d>0.
\end{equation}
From a statistical physics perspective, this is one of the most natural ways to create holes in the droplet: the insertion of point charges of strengths $c_j$ at $a_j$ repels the particles from their vicinity, thereby giving rise to holes.
The potential~\eqref{def of Gin multi pot} also arises naturally in the study of joint moments of characteristic polynomials of Ginibre matrices~\cite{AV03}, a subject that has received considerable attention in the literature; see e.g.~\cite{BDHK25,CL26,WW19,DS22,CGX26,SS25,KL26} and references therein.
In particular, the regime $c_j=O(1/N)$ has been studied in connection with Gaussian multiplicative chaos, and the associated free energy expansion in this regime was obtained in~\cite{BDHK25}; see also \cite{CL26}.

Since our aim is to capture the macroscopic effect of the insertion of point charges, we consider fixed (i.e. $N$-independent) strengths $c_j>0$.
We impose conditions on the locations $a_j$ and strengths $c_j$ to ensure that the droplet associated with~\eqref{def of Gin multi pot} has exactly $d$ holes.
Equilibrium measures associated with potentials involving point charge insertions have been studied extensively; see e.g.~\cite{BBLM15,By24,BY26,KKL25,BCM26,CK22,BFL25,LD21}.
In the present setting, a sufficient condition for the desired topology is particularly simple to describe.
Writing $c=c_1+\cdots+c_d$, we assume that
\begin{equation}\label{condition for aj cj for MCD}
    |a_j|<\sqrt{1+c}-\sqrt{c_j},  
    \qquad
    |a_j-a_k|>\sqrt{c_j}+\sqrt{c_k},  
\end{equation}
for $1 \le j \le d$ and $ 1\le j<k\le d.$
Then the droplet associated with $Q$ is given by
\begin{equation}\label{eq:reference droplet}
    S = \overline{\D}(0, \sqrt{1+c}) \sm \bigcup_{j=1}^d \D(a_j, \sqrt{c_j}),
\end{equation}
where $\overline{\D}(z,r)$ and $\D(z,r)$ denote the closed and open discs of radius $r$ centred at $z$, respectively. This follows from~\cite[Theorem~3.4]{BH09}; see also the discussion following Proposition~2.1 and Remark~2.8 in~\cite{By24}.
We also mention that the geometric meaning of \eqref{condition for aj cj for MCD} is clear: it ensures that the inner discs in~\eqref{eq:reference droplet} are pairwise disjoint and lie strictly inside the outer disc.

We take the model~\eqref{def of Gin multi pot} under condition~\eqref{condition for aj cj for MCD} as our reference model.
The regime characterised by~\eqref{condition for aj cj for MCD} is commonly referred to as the post-critical regime in the literature~\cite{BBLM15,BY26,BCMS25,BSY25}.
The following proposition extends the post-critical case of~\cite[Theorem~2.2]{BSY25}, which corresponds to $d=1$.

\begin{prop}[Free energy expansion for the Ginibre ensemble with multiple point charge insertions]
\label{prop:Ginibre multi insertion}
Let $Q$ be given by~\eqref{def of Gin multi pot} and suppose
that~\eqref{condition for aj cj for MCD} holds.
Then the associated free energy admits the asymptotic
expansion~\eqref{eq: free energy exp}.
\end{prop}

\begin{proof}
We start from the asymptotic formula established in~\cite[Theorem 2.9]{LW26}, which in our notation reads
\begin{equation}\label{eq:Gin moments char poly}
    \frac{\ZZ_N(Q)}{\ZZ_N^{\rm Gin}} = \frac{G((1+c)N+1)}{G(N+1)\prod_{j=1}^d G(c_jN+1)} 
    \frac{e^{N^2\sum_{j=1}^d c_j|a_j|^2}}{N^{cN^2}}
    \prod_{1\le j<k\le d}(N|a_j-a_k|^2)^{-c_jc_kN^2} (1+ O(e^{-\delta N})),
\end{equation}
for some $\delta>0$,
where $\ZZ_N^{\rm Gin}$ is the Ginibre partition function given in~\eqref{eq:Gin free energy exact}.
By applying  \eqref{eq:Barnes G asymp} to~\eqref{eq:Gin moments char poly}, it remains to identify the resulting coefficients with the equilibrium energy and the Liouville action appearing in~\eqref{eq: free energy exp}.

Since $\Delta Q\equiv1$, we have $\sigma\equiv0$, while the Euler characteristic associated with the droplet \eqref{eq:reference droplet} is $\chi=1-d$.
The explicit potential~\eqref{def of Gin multi pot} and droplet~\eqref{eq:reference droplet} give, by direct calculation,
\[
    I_Q[\mu_Q] = \frac{3}{4}(1+c)^2-\frac{1}{2}(1+c)^2\log (1+c)
    -\sum_{j=1}^d \Big(\frac{3}{4}c_j^2-\frac{1}{2}c_j^2\log c_j+ c_j|a_j|^2\Big) 
    -\sum_{1\le j<k\le d} c_jc_k\log \frac{1}{|a_j-a_k|^2}.
\]
Moreover, the circular boundary components allow us to evaluate
the Liouville contribution explicitly: 
\[
    \FF_0= \frac{1}{24}\LL[S]= -\frac{1}{12}\log (1+c) + \frac{1}{12}\sum_{j=1}^d \log c_j,
\]
see~\eqref{eq:F0 for Hele-Shaw}. With these expressions, the expansion of
\eqref{eq:Gin moments char poly} becomes
\[
    \log\frac{\ZZ_N(Q)}{\ZZ_N^{\rm Gin}}
    = -N^2\Bigl(I_Q[\mu_Q]-\frac34\Bigr)
    +\frac{d}{12}\log N
    +\FF_0-d\, \zeta'(-1)
    +O(N^{-1}).
\]
Combining this with \eqref{eq:Gin free energy asymp} and using $\chi=1-d$ gives~\eqref{eq: free energy exp}.
\end{proof}

\begin{rem}[Hole-filling reduction] 
We independently derived \eqref{eq:Gin moments char poly} based on iterating the hole-filling reduction of~\cite[Section 6]{BYY26}.
The idea is to fill the holes successively, adjusting the particle number at each step and expressing the corresponding partition-function ratio through squared norms of orthogonal polynomials with prescribed vanishing at the insertion point.
A local Gaussian comparison for these norms then reduces the calculation to the explicit Ginibre partition function and Barnes $G$-function factors.

While this manuscript was being finalised, Lahiry and Wolfs informed us that they had independently established~\eqref{eq:Gin moments char poly} by a similar method~\cite{LW26}. We therefore refer to their work for a proof and omit the details. 
\end{rem}

\subsection{Deformation framework for multiply connected droplets} 

We now turn to the deformation step.
Unlike the computation of the reference free energy in Proposition~\ref{prop:Ginibre multi insertion}, the remainder of the proof of Theorem~\ref{thm: free energy exp} follows essentially the same strategy as in the simply connected case.
In what follows, we describe the modifications to the analysis in the preceding sections arising from the replacement of the source at infinity by finite sources, and explain how these modifications account for the additional contributions to the free energy expansion in the multiply connected setting.

We first note that the results of Sections~\ref{sec:preliminaries},
\ref{sec:density expansion} and~\ref{sec:density proof} remain valid for the outer boundary $\Gamma_\infty=\partial\Omega_\infty$ in~\eqref{def of bdy of droplet MCD}, regardless of the topology of the droplet, since the analysis is localised to a neighbourhood of $\overline{\Omega}_\infty$; see also~\cite[Remark~3.2]{BYY26}.

For the inner boundary components $\Gamma_j=\partial\Omega_j$, $j=1,\ldots,d$, in~\eqref{def of bdy of droplet MCD}, we first describe the necessary modifications to the results of Section~\ref{sec:preliminaries}.
For each $j$, we fix a point $a_j\in\Omega_j$ and let $\psi_j:\D\to\Omega_j$ be the conformal map normalised by
\begin{equation}
    \psi_j(0)=a_j, \qquad \psi_j'(0)>0.
\end{equation}
As before, we denote its inverse by $\phi_j=\psi_j^{-1}:\Omega_j\to\D$.
Since the outward unit normal of the droplet along $\Gamma_j$
points into $\Omega_j$, the formulas for the unit normal
and the signed curvature in Section~\ref{sec:preliminaries}
(cf. \eqref{def of unit normal} and ~\eqref{def of kappa curvature}) become
\begin{equation}
\label{def of normal and curvature MCD}
    \n(z)=-\frac{\phi_j(z)\overline{\phi_j'(z)}}{|\phi_j'(z)|},
    \qquad
    \kappa(z)=-|\phi_j'(z)|
    \Bigl(1-\re\frac{\phi_j(z)\phi_j''(z)}{\phi_j'(z)^2}\Bigr),
    \quad z\in\Gamma_j.
\end{equation}
The variational formula~\eqref{eq:Liouville variational} has an analogous form for interior conformal maps.
More precisely, for a deformation of $\Gamma_j$ with normal velocity $v$ as in~\eqref{def of normal velocity}, we have
\begin{equation}
\label{eq:Liouville variational interior}
    D_v\SS_{\rm int}[\psi_j]
    = \frac{2}{\pi}\int_{\Gamma_j}
    \Bigl(\re(\n^2(z)\{\phi_j,z\})-\kappa(z)^2\Bigr)
    v(z)\ud s(z),
\end{equation}
where the normal velocity is taken with respect to the outward unit normal of the droplet given in~\eqref{def of normal and curvature MCD}.
See~\cite[Theorem~7.4.10]{GV06} for an equivalent formulation in terms of the Polubarinova--Galin equation.

We next adapt the obstacle problem introduced in Subsection~\ref{subsec:obstacle and Taylor} to each bounded complementary component $\Omega_j$; see~\cite{HS02,HW20} for further details.

In analogy with the class $\operatorname{SH}_\tau(\C)$ defined in~\eqref{def of SH tau}, for $\tau\le 0$ we let $\operatorname{SH}_{a,\tau}(\C)$ denote the class of
subharmonic functions $q$ on $\C$ such that 
\begin{equation}
\label{def of SH interior}
    q(z)+\tau\log|z-a|^2\le O(1),
    \qquad z\to a.
\end{equation}
The corresponding analogue of~\eqref{def of obstacle problem} is given by
\begin{equation}
\label{def of obstacle problem interior}
    \check{Q}_{j,\tau}(z)
    :=\sup\Bigl\{q(z):
    q\in\operatorname{SH}_{a_j,\tau}(\C)
    \cap\operatorname{SH}_1(\C),\;
    q\le Q\text{ on }\C\Bigr\}.
\end{equation}
Here, the growth constraint at infinity encoded by
$\operatorname{SH}_1(\C)$ is retained, as our aim is to
deform $\Gamma_j=\partial\Omega_j$ while keeping all other
boundary components fixed.

At $\tau=0$, the additional constraint at $a_j$ in~\eqref{def of obstacle problem interior} imposes no restriction, so that $\check Q_{j,0}$ coincides with the solution $\check Q$ of the original obstacle problem~\eqref{def of check Q main}.
For sufficiently small negative $\tau$, the local weighted Laplacian growth of $\Gamma_j$ gives an obstacle solution that agrees with $\check Q$ outside the evolving component containing $a_j$; cf.~\cite[Propositions~2.1.1 and 2.1.2]{HW20}. In particular, all other complementary components remain unchanged.

More precisely, there exists $\epsilon>0$ such that, for $-\epsilon<\tau\le0$, the coincidence set 
$$S_{j,\tau}:=\{z\in\C:\check Q_{j,\tau}(z)=Q(z)\}$$ 
satisfies
\begin{equation}
\label{eq:interior droplet complement}
    \C\sm S_{j,\tau}
    =\Omega_\infty
    \cup\Bigl(\bigcup_{\substack{1\le k\le d\\k\ne j}}\Omega_k\Bigr)
    \cup\Omega_{j,\tau}.
\end{equation}
Here, $\{\Omega_{j,\tau}\}_{-\epsilon<\tau\le0}$
is a nested family of simply connected domains
with real-analytic boundaries,\footnote{We use the opposite
sign convention for $\tau$ to that in~\cite[Section~1.2]{HW20},
so that the coincidence sets $S_{j,\tau}$ increase
as $\tau$ increases.}
satisfying
\begin{equation}
\label{eq:interior domains nesting}
    \Omega_{j,0}=\Omega_j,
    \qquad
    \overline{\Omega}_{j,\tau}\subset\Omega_{j,\tau'},
    \qquad -\epsilon<\tau'<\tau\le0.
\end{equation}

The analogue of~\eqref{eq:EL condition} is 
\begin{equation}\label{eq:EL condition interior}
    \check{Q}_{j,\tau}(z) =-\tau \log |z-a_j|^2+ \int_{S_{j,\tau}} \log |z-w|^2 \Delta Q(w) \ud A(w)+ \ell_{j,\tau},
\end{equation}
for some real constant $\ell_{j,\tau}$.
Since $\check Q_{j,\tau}$ agrees with $\check Q$ near infinity, it satisfies
\[
    \check Q_{j,\tau}(z)=\log|z|^2+O(1),
    \qquad z\to\infty.
\]
Comparing the coefficients of $\log|z|^2$ in~\eqref{eq:EL condition interior}, we therefore obtain
\begin{equation}
\label{eq:interior droplet mass}
    \int_{S_{j,\tau}}\Delta Q(w)\ud A(w)=1+\tau.
\end{equation}

By the real-analyticity of the boundary $\Gamma_j$, the flow of domains $\{\Omega_{j,\tau}\}$ extends to sufficiently small positive $\tau$; see~\cite[Theorem~6.2]{HS02}. 
We thus obtain a real-analytic family of domains
$\{\Omega_{j,\tau}\}_{|\tau|<\epsilon}$ for some $\epsilon>0$.
Let $\phi_{j,\tau}:\Omega_{j,\tau}\to\D$ be the conformal map normalised by $\phi_{j,\tau}(a_j)=0$ and $\phi_{j,\tau}'(a_j)>0$.
As in~\eqref{def of weighted growth}, the evolving boundaries
$\Gamma_{j,\tau}:=\partial\Omega_{j,\tau}$ have normal velocity
\begin{equation}
\label{eq:normal velocity interior}
    v_n(z)=\frac{|\phi_{j,\tau}'(z)|}{2\Delta Q(z)},
    \qquad z\in\Gamma_{j,\tau},
\end{equation}
with respect to the outward unit normal of the droplet;
cf.~\cite[Eq.~(6.11)]{HS02}.
For a continuous function $f$ on $\Gamma_{j,\tau}$, let $\P_{j,\tau}f$ denote its Poisson extension to $\Omega_{j,\tau}$.
In analogy with~\eqref{def of breve Q}, we define
\begin{equation}
\label{def of breve Q multiply}
    \breve{Q}_{j,\tau}(z)
    :=\P_{j,\tau}Q(z)-2\tau\log|\phi_{j,\tau}(z)|,
    \qquad z\in\Omega_{j,\tau}\sm\{a_j\},
    \quad |\tau|<\epsilon.
\end{equation}
For $\tau\le0$, we have $\breve{Q}_{j,\tau}=\check{Q}_{j,\tau}$
on $\Omega_{j,\tau}\sm\{a_j\}$.
Moreover, $\breve{Q}_{j,\tau}$ extends harmonically across $\Gamma_{j,\tau}$ to a neighbourhood of the boundary.
Since $Q-\breve{Q}_{j,\tau}$ vanishes quadratically along $\Gamma_{j,\tau}$, as in~\eqref{def of Vtau}, there exists a unique real-analytic function $V_{j,\tau}$ in a neighbourhood of $\Gamma_{j,\tau}$ satisfying
\begin{equation}
\label{def of Vtau multiply}
    V_{j,\tau}^2=Q-\breve{Q}_{j,\tau},
\end{equation}
with $V_{j,\tau}>0$ on the $\Omega_{j,\tau}$ side of the boundary.

Recall that the orientation of the unit normal vector and the sign convention for the curvature are reversed relative to those in Section~\ref{sec:preliminaries}; see~\eqref{def of normal and curvature MCD}. 
Choosing the unit tangent vector to be $\t=i\n$ as before, we obtain the analogues of Lemmas~\ref{lem:Taylor V} and~\ref{lem:Taylor conformal} for $\Gamma_{j,\tau}$ by making the replacements
\[
    (X,Y,\kappa(z_0),\partial_s)
    \longmapsto
    (-X,-Y,-\kappa(z_0),-\partial_s).
\]
In fact, the Taylor expansions~\eqref{eq:Taylor V general} and~\eqref{eq:Taylor V Hele-Shaw} retain their original form, owing to our choice of $V_{j,\tau}$ to be positive on the $\Omega_{j,\tau}$ side of the boundary.
On the other hand, the Taylor expansions~\eqref{eq:Taylor log phi}
and~\eqref{eq:Taylor phi'} involve several sign changes.
In particular, we have
\begin{equation}
\label{eq:log phi multiply}
    \log|\phi_{j,\tau}(z)|
    =-|\phi_{j,\tau}'(z_0)|X+O(X^2+Y^2),
\end{equation}
where $z=z_0+X\n(z_0)+Y\t(z_0)$ with $z_0\in\Gamma_{j,\tau}$.

Taking~\eqref{def of breve Q multiply} into account, the analogue of Lemma~\ref{lem:moving boundary} reads
\begin{equation}
\label{eq:deriv H0 multiply}
    \partial_\tau\breve{Q}_{j,\tau}
    =-2\log|\phi_{j,\tau}|,
    \qquad
    \partial_\tau V_{j,\tau}
    =\frac{\log|\phi_{j,\tau}|}{V_{j,\tau}}<0;
\end{equation}
cf.~\eqref{eq: deriv H0} and~\eqref{eq: deriv Vtau}.
Moreover, using~\eqref{eq:normal velocity interior} and~\eqref{eq:log phi multiply}, we obtain
\begin{equation}
\label{eq:deriv H0 boundary multiply}
    \partial_\tau^2\breve{Q}_{j,\tau}
    =-\frac{|\phi_{j,\tau}'|^2}{\Delta Q},
    \qquad
    \partial_\tau V_{j,\tau}
    =-\frac{|\phi_{j,\tau}'|}{\sqrt{2\Delta Q}},
    \qquad \text{on }\Gamma_{j,\tau}.
\end{equation}
Thus, despite the sign changes in~\eqref{eq:deriv H0 multiply}, the boundary values in~\eqref{eq:deriv H0 boundary multiply} retain the same form as their counterparts in~\eqref{eq: deriv H0 2} and~\eqref{eq: deriv Vtau} for the simply connected case.

We next describe the modifications to Subsection~\ref{subsec:determinantal} and the associated approximate potential problems.
For the analysis near the inner boundary components, we replace the orthogonal polynomials with the partial Bergman kernels studied in~\cite{HW20}.

Recall that the monic orthogonal polynomials $\{P_{\ell,N}\}$ with respect to $e^{-NQ}\ud A$ are obtained by applying the Gram--Schmidt process to the ordered basis $\{1,z,\ldots,z^{N-1}\}$  
of the space $\Pol_N$ equipped with
the inner product~\eqref{eq:Pol inner product}.
In contrast, the partial Bergman kernels $\k_{N,\ell,a}$
are obtained by applying the Gram--Schmidt process
to the ordered basis
\[
    \{(z-a)^{N-1},(z-a)^{N-2},\ldots,1\}
\]
of the same inner product space.
Equivalently, the partial Bergman kernels $\k_{N,\ell,a}\in\Pol_N$ are uniquely characterised by the normalisation
\begin{equation}
\label{def of partial Bergman kernel}
    \k_{N,\ell,a}(z)
    =(z-a)^\ell\bigl(1+O(z-a)\bigr),
    \qquad z\to a,
    \qquad 0\le\ell\le N-1,
\end{equation}
and the orthogonality relations
\begin{equation}
\label{eq:partial Bergman orthogonality}
    \int_\C \k_{N,j,a}(z)\overline{\k_{N,\ell,a}(z)}
    e^{-NQ(z)}\ud A(z)
    =\delta_{j,\ell}h_{\ell,N}^{(a)},
    \qquad 0\le j,\ell\le N-1.
\end{equation}
As in~\eqref{eq:reproducing kernel}, the orthogonality relations~\eqref{eq:partial Bergman orthogonality} give rise to the decomposition
\begin{equation}
\label{eq:partial Bergman decomposition}
    \rho_N(z)
    =\frac{1}{N}\mathrm{K}_N(z,z)e^{-NQ(z)}
    =\frac{1}{N}\sum_{\ell=0}^{N-1}
    \frac{|\k_{N,\ell,a}(z)|^2}{h_{\ell,N}^{(a)}}e^{-NQ(z)}.
\end{equation}

The analogue of Problem~\ref{prob:U tau} for the inner boundary component $\Gamma_j$ is formulated as follows.
Given a nonnegative integer $k_0$ and a sufficiently small $\epsilon>0$, we seek a pair $(U_{j,\tau},h_{j,\tau})$ of real-valued smooth functions satisfying
\begin{equation}
\label{prob:multiply Utau}
    \begin{cases}
        \ds \partial_\tau\Delta U_{j,\tau}
        =\sqrt{\frac{N}{2\pi}}\,
        e^{h_{j,\tau}-NV_{j,\tau}^2}
        \bigl(1+O(N^{-k_0-1})\bigr), \\[3pt]
        \Delta h_{j,\tau}=0,
    \end{cases}
\end{equation}
for $|\tau|<\epsilon$, with the asymptotic conditions
\begin{equation}
\label{eq:asymp cond Utau multiply}
    \partial_\tau U_{j,\tau}(z)
    =-\log|z-a_j|^2+O(1),
    \qquad
    h_{j,\tau}(z)=O(1),
    \qquad z\to a_j.
\end{equation}

For the ansatz~\eqref{def of ansatz Utau}, we replace the asymptotic condition at infinity~\eqref{eq:asymp cond H tau} by the corresponding condition at $a_j$.
More precisely, in accordance with~\eqref{eq:asymp cond Utau multiply}, we require that $H_{k,\tau}$ be harmonic in $\Omega_{j,\tau}\sm\{a_j\}$ with asymptotic behaviour
\begin{equation}
\label{eq:asymp cond H multiply}
    H_{k,\tau}(z)=
    \begin{cases}
        -(\tau+a_0)\log|z-a_j|^2+O(1), & k=0,\\[2pt]
        -a_k\log|z-a_j|^2+O(1), & k\ge1,
    \end{cases}
    \qquad z\to a_j.
\end{equation}

The existence of a solution to the approximate potential problem~\eqref{prob:multiply Utau} follows by repeating the proof of Proposition~\ref{prop:existence and uniqueness} with the modifications described above.
Moreover, the solution provides an asymptotic approximation to the partial Bergman kernels.
In particular,  in analogy with~\eqref{eq: single layer pot approx}, we obtain
\begin{equation}
\label{eq:partial Bergman approximation}
\begin{split}
    \frac{|\k_{N,\ell,a_j}(z)|^2}{h_{\ell,N}^{(a_j)}}e^{-NQ(z)}
    &=\sqrt{\frac{N}{2\pi}}\,e^{h_{j,\tau}-NV_{j,\tau}^2}
    +O(N^{-k_0-\frac12  })  =\partial_\tau\Delta U_{j,\tau}(z)
    +O(N^{-k_0-\frac12 }),
\end{split}
\end{equation} 
for $\tau=-\ell/N$
uniformly for $z$ in a fixed neighbourhood of $\Gamma_j$
and sufficiently small $|\tau|$.
This follows by adapting the $\bar{\partial}$-estimates
of~\cite{HW21,HW24} to the setting of partial Bergman kernels
developed in~\cite{HW20}.
We omit the details.
 
As a consequence, we obtain an asymptotic expansion of the one-point function near each inner boundary component $\Gamma_j$ of the same form as~\eqref{eq:one-point density simply}, with $M=N$ and $V_\tau$ replaced by $V_{j,0}$.
In particular, the bulk contribution
\[
    \sum_{k=0}^{k_0}N^{-k}\Delta\Theta_k
\]
is independent of the choice of boundary component. 
Moreover, the explicit formulas for the coefficients obtained in Propositions~\ref{prop:EHG} and~\ref{prop:pot asymp} retain the same form for the inner boundary components, with the exterior conformal map $\phi_\tau$ replaced by the corresponding interior conformal map $\phi_{j,\tau}$.

Combining the asymptotic expansions of the one-point function near all boundary components with the bulk expansion, we conclude that the linear statistics $\mathbb{E}_N[\Tr f]$ admit a full asymptotic expansion in powers of $1/N$ also in the multiply connected setting.
In particular, the analogue of Corollary~\ref{Cor_linear stat explicit} for multiply connected droplets reads
\begin{align}
    \label{eq:linear stat formula multiply}
\begin{split}
    \frac{1}{N}\mathbb{E}_{N}[\Tr f] &=  \int_{S} f\Delta Q\ud A +\frac{1}{N}\biggl(\int_{S}f\Delta \sigma \ud A + \frac{1}{4\pi}\int_{\partial S} f\partial_n(\sigma^H-\sigma)+\frac{1}{2}\partial_nf \ud s\biggr)\\
    &\quad+\frac{1}{N^2}\biggl(\int_{S}\frac{f}{3}\Delta\Bigl(\frac{\Delta \sigma}{\Delta Q}\Bigr) \ud A+ \frac{1}{4\pi}\int_{\partial S} \frac{\Delta f}{\Delta Q} \Bigl(\frac{1}{2}\partial_n\sigma^H -\frac{7}{12}\partial_n\sigma +\frac{\kappa}{6}\Bigr) +\frac{\partial_n\Delta f}{8\Delta Q}\ud s\biggr) \\
    &\quad +\frac{1}{N^2}\frac{1}{4\pi}\int_{\partial S}f\partial_n(\Lambda_{2}-\Theta_2) - (\Lambda_{2}-\Theta_2)\partial_n f\ud s+ O(N^{-3}).
\end{split}
\end{align}
Here, the boundary integrals are understood as sums over all boundary components in~\eqref{def of bdy of droplet MCD}, with the coefficient functions expressed in terms of the corresponding exterior or interior conformal maps.

Finally, we follow the same deformation argument as in Subsection~\ref{subsec:proof of free energy for simply}, using the reference free energy established in Proposition~\ref{prop:Ginibre multi insertion}.
In particular, by virtue of the variational formulas~\eqref{eq:Liouville variational} and~\eqref{eq:Liouville variational interior}, the contributions from the inner boundary components give rise precisely to the additional interior Liouville actions in the constant term of the free energy.
Together with the remaining contributions in~\eqref{eq:linear stat formula multiply}, this yields the desired free energy expansion~\eqref{eq: free energy exp}. The full asymptotic expansion of the free energy in powers of $1/N$ follows from $1/N$ expansion of the reference free energy~\eqref{eq:Gin moments char poly} and the linear statistics~\eqref{eq:linear stat formula multiply},
completing the proof of Theorem~\ref{thm: free energy exp}. \qed


\begin{thebibliography}{999}

\bibitem{AV03} G. Akemann and G. Vernizzi, \emph{Characteristic polynomials of complex random matrix models}, Nuclear Phys. B \textbf{660} (2003), 532--556.

\bibitem{AFLS25} M. Allard, P. J. Forrester, S. Lahiry and B.-J. Shen, \emph{Partition function of 2D Coulomb gases with radially symmetric potentials and a hard wall}, arXiv:2506.14738.

\bibitem{AL25} M. Allard and S. Lahiry, \emph{Critical phenomena in 2D Coulomb gas: Birth of a gap}, Comm. Math. Phys. (to appear), arXiv:2509.24529.

\bibitem{Am13} Y. Ameur, \emph{Near-boundary asymptotics for correlation kernels}, J. Geom. Anal. \textbf{23} (2013), 73--95.  

\bibitem{Am21} Y. Ameur, \emph{A localization theorem for the planar Coulomb gas in an external field}, Electron. J. Probab. \textbf{26} (2021), Paper No. 46, 21 pp.

\bibitem{Am25} Y. Ameur, \emph{A formula for the edge density $\sqrt{n}$-correction for two-dimensional Coulomb systems}, arXiv:2510.16945.

\bibitem{ACC25} Y. Ameur, C. Charlier and J. Cronvall, \emph{The two-dimensional Coulomb gas: fluctuations through a spectral gap}, Arch. Ration. Mech. Anal. \textbf{249} (2025), 63.  

\bibitem{ACC26} Y. Ameur, C. Charlier and J. Cronvall, \emph{Free energy and fluctuations in the random normal matrix model with spectral gaps}, Constr. Approx. \textbf{63} (2026), 279--335.

\bibitem{ACCL24} Y. Ameur, C. Charlier, J. Cronvall and J. Lenells, \emph{Disk counting statistics near hard edges of random normal matrices: the multi-component regime}, Adv. Math. \textbf{441} (2024), 109549.

\bibitem{AC26} Y. Ameur and J. Cronvall, \emph{On fluctuations of Coulomb systems and universality of the Heine distribution}, J. Funct. Anal. \textbf{290} (2026), 111301.

\bibitem{AHM10} Y. Ameur, H. Hedenmalm and N. Makarov, \emph{Berezin transform in polynomial Bergman spaces}, Comm. Pure Appl. Math. \textbf{63} (2010), 1533--1584.

\bibitem{AHM11} Y. Ameur, H. Hedenmalm and N. Makarov, \emph{Fluctuations of eigenvalues of random normal matrices}, Duke Math. J. \textbf{159} (2011), 31--81.

\bibitem{AHM15} Y. Ameur, H. Hedenmalm and N. Makarov, \emph{Random normal matrices and Ward identities}, Ann. Probab. \textbf{43} (2015), 1157--1201. 

\bibitem{AKM19} Y. Ameur, N.-G. Kang and N. Makarov, \emph{Rescaling Ward identities in the random normal matrix model}, Constr. Approx. \textbf{50} (2019), 63--127.

\bibitem{AKMW20} Y. Ameur, N.-G. Kang, N. Makarov and A. Wennman, \emph{Scaling limits of random normal matrix processes at singular boundary points}, J. Funct. Anal. \textbf{278} (2020), 108340.

\bibitem{AS26} Y. Ameur and E. Saksman, work in preparation. 

\bibitem{AS21} S. Armstrong and S. Serfaty, \emph{Local laws and rigidity for Coulomb gases at any temperature}, Ann. Probab. \textbf{49} (2021), 46--121. 

\bibitem{Bal10} F.~Balogh, \textit{Orthogonal polynomials, equilibrium measures and quadrature domains associated with random matrix models}, Ph.D. Thesis, Concordia University, 2010.

\bibitem{BBLM15} F. Balogh, M. Bertola, S.-Y. Lee and K. D. T.-R. McLaughlin, \emph{Strong asymptotics of the orthogonal polynomials with respect to a measure supported on the plane}, Comm. Pure Appl. Math. \textbf{68} (2015), 112--172.

\bibitem{BH09} F. Balogh and J. Harnad, \emph{Superharmonic perturbations of a Gaussian measure, equilibrium measures and orthogonal polynomials}, Complex Anal. Oper. Theory \textbf{3} (2009), 333--360.
 
\bibitem{BBNY19} R. Bauerschmidt, P. Bourgade, M. Nikula and H.-T. Yau, \emph{The two-dimensional Coulomb plasma: quasi-free approximation and central limit theorem}, Adv. Theor. Math. Phys. \textbf{23} (2019), 841--1002.

\bibitem{Ber09} R. Berman, \emph{Bergman kernels for weighted polynomials and weighted equilibrium measures of $\mathbb{C}^n$}, Indiana Univ. Math. J. \textbf{58} (2009), 1921--1946. 

\bibitem{BBS08} R. Berman, B. Berndtsson and J. Sjöstrand, \emph{A direct approach to Bergman kernel asymptotics for positive line bundles}, Ark. Mat. \textbf{46} (2008), 197--217. 


\bibitem{BI05} P. M. Bleher and A. R. Its, \emph{Asymptotics of the partition function of a random matrix model}, Ann. Inst. Fourier \textbf{55} (2005), 1943--2000.

\bibitem{BG13} G. Borot and A. Guionnet, \emph{Asymptotic expansion of $\beta$ matrix models in the one-cut regime}, Comm. Math. Phys. \textbf{317} (2013), 447--483.

\bibitem{BG24} G. Borot and A. Guionnet, \emph{Asymptotic expansion of $\beta$ matrix models in the multi-cut regime}, Forum Math. Sigma \textbf{12} (2024), e13, 93 pp.

\bibitem{BDHK25} P. Bourgade, G. Dubach, L. Hartung and A. Keles, \emph{Fisher-Hartwig asymptotics for non-Hermitian random matrices}, arXiv:2512.09123.

\bibitem{BLS26} P. Bourgade, P. Le Doussal and G. Schehr, \emph{Linear statistics in the Coulomb gas: cumulants beyond rotational invariance}, arXiv:2610.33659. 

\bibitem{Bo25} L. Bourgoin, \emph{Free energy of the Coulomb gas in the determinantal case on Riemann surfaces}, arXiv:2508.20598.

\bibitem{By24} S.-S. Byun, \emph{Planar equilibrium measure problem in the quadratic fields with a point charge}, Comput. Methods Funct. Theory \textbf{24} (2024), 303--332.

\bibitem{By25a} S.-S. Byun, \emph{Anomalous free energy expansions of planar Coulomb gases: multi-component and conformal singularity}, Bull. Lond. Math. Soc. \textbf{58} (2026), e70575.

\bibitem{BC25} S.-S. Byun and C. Charlier, \emph{On the characteristic polynomial of the eigenvalue moduli of random normal matrices}, Constr. Approx. \textbf{62} (2025), 471--521.

\bibitem{BCM26} S.-S. Byun, C. Charlier and P. Moreillon, \emph{Equilibrium measure for the truncated unitary ensemble with a point charge}, arXiv:2611.36072.


\bibitem{BCMS25} S.-S. Byun, C. Charlier, P. Moreillon and N. Simm, \emph{Precise large deviations in geometric last passage percolation}, Comm. Math. Phys. (to appear), arXiv:2510.17470.

\bibitem{BF25} S.-S.~Byun and P. J.~Forrester, \emph{Progress on the study of the Ginibre ensembles}, KIAS Springer Ser. Math. \textbf{3}, Springer, 2025, xi+221 pp.

\bibitem{BFL25} S.-S. Byun, P. J. Forrester and S. Lahiry, \emph{Properties of the one-component Coulomb gas on a sphere with two macroscopic external charges}, Pure Appl. Funct. Anal. (to appear), arXiv:2501.05061.

\bibitem{BKS23} S.-S. Byun, N.-G. Kang and S.-M. Seo, \emph{Partition functions of determinantal and Pfaffian Coulomb gases with radially symmetric potentials}, Comm. Math. Phys. \textbf{401} (2023), 1627--1663.

\bibitem{BKSY25} S.-S. Byun, N.-G. Kang, S.-M. Seo and M. Yang, \emph{Free energy of spherical Coulomb gases with point charges}, J. Lond. Math. Soc. (2) \textbf{112} (2025), e70294.

\bibitem{BP26} S.-S. Byun and S. Park, \emph{Large gap probabilities of complex and symplectic spherical ensembles with point charges}, J. Funct. Anal. \textbf{290} (2026), 111260.

\bibitem{BSY25} S.-S. Byun, S.-M. Seo and M. Yang, \emph{Free energy expansions of a conditional GinUE and large deviations of the smallest eigenvalue of the LUE}, Comm. Pure Appl. Math. \textbf{78} (2025), 2247--2304.

\bibitem{BYY26} S.-S. Byun, M. Yang and E. Yoo, \emph{Free energy expansion of determinantal Coulomb gases in the quadratic fields with a point charge}, Proc. Lond. Math. Soc. (to appear),  arXiv:2605.29594.

\bibitem{BY26} S.-S. Byun and E. Yoo, \emph{Three topological phases of the elliptic Ginibre ensembles with a point charge}, Constr. Approx. (Online), arXiv:2502.02948.

\bibitem{CFTW15} T. Can, P. J. Forrester, G. Téllez and P. Wiegmann, \emph{Exact and asymptotic features of the edge density profile for the one component plasma in two dimensions}, J. Stat. Phys. \textbf{158} (2015), 1147--1180.

\bibitem{CLW15} T. Can, M. Laskin and P. Wiegmann, \emph{Geometry of quantum Hall states: Gravitational anomaly and transport coefficients},
Ann. Physics \textbf{362} (2015), 752--794.

\bibitem{CGX26}  D. Chafaï, D. García-Zelada and Y. Xu, \emph{Singular central limit theorems for the spherical ensemble and beyond}, arXiv:2606.00330. 

\bibitem{Ch19} C. Charlier, \emph{Asymptotics of Hankel determinants with a one-cut regular potential and Fisher–Hartwig singularities}, Int. Math. Res. Not. \textbf{2019} (2019), 7515--7576.

\bibitem{Ch22} C. Charlier, \emph{Asymptotics of determinants with a rotation-invariant weight and discontinuities along circles}, Adv. Math. \textbf{408} (2022), 108600.

\bibitem{Ch24} C. Charlier, \emph{Large gap asymptotics on annuli in the random normal matrix model}, Math. Ann. \textbf{388} (2024), 3529--3587. 

\bibitem{Ch26} C. Charlier, \emph{Smallest gaps of the two-dimensional Coulomb gas}, Forum Math. Sigma \textbf{14} (2026), e150, 37 pp.

\bibitem{CFWW25} C. Charlier, B. Fahs, C. Webb and M. D. Wong, \emph{Asymptotics of Hankel determinants with a multi-cut regular potential and Fisher-Hartwig singularities}, Mem. Amer. Math. Soc. \textbf{310} (2025), no. 1567, v+138 pp.

\bibitem{CG21} C. Charlier and R. Gharakhloo, \emph{Asymptotics of Hankel determinants with a Laguerre-type or Jacobi-type potential and Fisher–Hartwig singularities}, Adv. Math. \textbf{383} (2021), 107672.

\bibitem{CL26} G. Cipolloni and B. Landon, \emph{Gaussian multiplicative chaos for i.i.d.\ matrices}, arXiv:2605.29962.

\bibitem{CGM15} T. Claeys, T. Grava and K. D. T.-R. McLaughlin, \emph{Asymptotics for the partition function in two-cut random matrix models}, Comm. Math. Phys. \textbf{339} (2015), 513--587.

\bibitem{CJ25} K. Courteaut and K. Johansson, \emph{Partition function for the 2d Coulomb gas on a Jordan curve}, Ann. Fenn. Math. \textbf{50} (2025), 109--144.

\bibitem{CJV26} K. Courteaut, K. Johansson and F. Viklund, \emph{Planar Coulomb gas on a Jordan arc at any temperature}, Comm. Pure Appl. Math. (Online), arXiv:2504.19887.

\bibitem{CK22} J. G. Criado del Rey and A. B. J. Kuijlaars, \emph{A vector equilibrium problem for symmetrically located point charges on a sphere}, Constr. Approx. \textbf{55} (2022), 775--827.

\bibitem{CW25} J. Cronvall and A. Wennman, \emph{A direct approach to soft and hard edge universality for random normal matrices}, arXiv:2511.18628.

\bibitem{DDL26} D. Dai, J.-H. Du and C. Lu, \emph{Asymptotics of Hankel determinants for potentials with singular edge points}, arXiv:2609.26412. 

\bibitem{DMMS25} A. Deaño, K. T.-R. McLaughlin, L. Molag and N. Simm, \emph{Asymptotics for a class of planar orthogonal polynomials and truncated unitary matrices}, arXiv:2505.12633.

\bibitem{DS22} A. Deaño and N. Simm, \emph{Characteristic polynomials of complex random matrices and Painlevé transcendents}, Int. Math. Res. Not. \textbf{2022} (2022), 210--264.

\bibitem{Dub09} J. Dubédat, \emph{SLE and the free field: partition functions and couplings}, J. Amer. Math. Soc. \textbf{22} (2009), 995--1054.

\bibitem{Eng00} M. Engliš, \emph{A Forelli–Rudin construction and asymptotics of weighted Bergman kernels}, J. Funct. Anal. \textbf{177} (2000), 257--281.

\bibitem{EW26} A. Etterer and P. Wiegmann, \emph{Conformal covariance of the Dyson integral on a closed curve}, arXiv:2612.27828.

\bibitem{Fo10} P. J. Forrester, \emph{Log-gases and random matrices}, London Mathematical Society Monographs Series \textbf{34}, Princeton University Press, Princeton, NJ, 2010. 
  
\bibitem{GV06} B. Gustafsson and A. Vasil'ev, \emph{Conformal and potential analysis in Hele-Shaw cells}, Advances in Mathematical Fluid Mechanics, Birkh\"auser, Basel, 2006.
 
\bibitem{HZ99} A. Hassell and S. Zelditch, \emph{Determinants of Laplacians in exterior domains}, Int. Math. Res. Not. \textbf{1999} (1999), 971--1004.

\bibitem{Hed24} H. Hedenmalm, \emph{Soft Riemann-Hilbert problems and planar orthogonal polynomials}, Comm. Pure Appl. Math. \textbf{77} (2024), 2413--2451.

\bibitem{HM13} H. Hedenmalm and N. Makarov, \emph{Coulomb gas ensembles and Laplacian growth}, Proc. Lond. Math. Soc. \textbf{106} (2013), 859--907.

\bibitem{HS02} H. Hedenmalm and S. Shimorin, \emph{Hele–Shaw flow on hyperbolic surfaces}, J. Math. Pures Appl. \textbf{81} (2002), 187--222.

\bibitem{HW20} H. Hedenmalm and A. Wennman, \emph{Off-spectral analysis of Bergman kernels}, Comm. Math. Phys. \textbf{373} (2020), 1049--1083.

\bibitem{HW21} H. Hedenmalm and A. Wennman, \emph{Planar orthogonal polynomials and boundary universality in the random normal matrix model}, Acta Math. \textbf{227} (2021), 309--406.

\bibitem{HW24} H. Hedenmalm and A. Wennman, \emph{Berezin density and planar orthogonal polynomials}, Trans. Amer. Math. Soc. \textbf{377} (2024), 4825--4863.


\bibitem{Hub26} L.~A.~H\"ubner, \emph{Asymptotics of weighted Bergman polynomials under finite regularity}, arXiv:2610.24693.

\bibitem{JMP94} B. Jancovici, G. Manificat and C. Pisani, \emph{Coulomb systems seen as critical systems: finite-size effects in two dimensions}, J. Stat. Phys. \textbf{76} (1994), 307--329.

\bibitem{Joh98} K. Johansson, \emph{On fluctuations of eigenvalues of random Hermitian matrices}, Duke Math. J. \textbf{91} (1998), 151--204.

\bibitem{Joh22} K. Johansson, \emph{Strong Szeg\H{o} theorem on a Jordan curve}, in \emph{Toeplitz Operators and Random Matrices}, Oper. Theory Adv. Appl. \textbf{289}, Birkh\"auser, Cham, 2022, 427--461.

\bibitem{JV26} K. Johansson and F. Viklund, \emph{Coulomb gas and the Grunsky operator on a Jordan domain with corners}, Invent. Math. \textbf{245} (2026), 631--704.

\bibitem{JW26} K. Johansson and T. Wolfs, \emph{Limit theorems for Coulomb gases on a Jordan curve in an external potential}, arXiv:2609.20675. 

\bibitem{KL26} A. Keles and G. Lambert, \emph{Fisher-Hartwig asymptotics for the spherical ensemble}, arXiv:2612.26791. 

\bibitem{KKL25} M. Kieburg, A. B. J. Kuijlaars and S. Lahiry, \emph{Orthogonal polynomials in the normal matrix model with two insertions}, Nonlinearity \textbf{38} (2025), no. 6, Paper No. 065013, 66pp.

\bibitem{Kle14} S. Klevtsov, \emph{Random normal matrices, Bergman kernel and projective embeddings}, J. High Energy Phys. \textbf{2014} (2014), 133.

\bibitem{KMMW17} S. Klevtsov, X. Ma, G. Marinescu and P. Wiegmann, \emph{Quantum Hall effect and Quillen metric}, Comm. Math. Phys. \textbf{349} (2017), 819--855.

\bibitem{KM00} A. B. J. Kuijlaars and K. T.-R. McLaughlin, \emph{Generic behavior of the density of states in random matrix theory and equilibrium problems in the presence of real analytic external fields}, Comm. Pure Appl. Math. \textbf{53} (2000), 736--785.

\bibitem{KMWY26} A. B. J. Kuijlaars, E. Mi\~na-D\'{\i}az, A. Wennman and E. Yoo, \emph{Bergman polynomials on a half lemniscate}, in \emph{2025 MATRIX Annals, Part II} (Online).

\bibitem{LW26} S. Lahiry and T. Wolfs, \emph{Joint moments of characteristic polynomials of random normal matrices with varying exponents}, preprint. 


\bibitem{LS17} T. Leblé and S. Serfaty, \emph{Large deviation principle for empirical fields of log and Riesz gases}, Invent. Math. \textbf{210} (2017), 645--757.

\bibitem{LS18} T. Leblé and S. Serfaty, \emph{Fluctuations of two dimensional Coulomb gases}, Geom. Funct. Anal. \textbf{28} (2018), 443--508. 

\bibitem{LM16} S.-Y. Lee and N. Makarov, \emph{Topology of quadrature domains}, J. Amer. Math. Soc. \textbf{29} (2016), 333--369.

\bibitem{LR16} S.-Y. Lee and R. Riser, \emph{Fine asymptotic behavior for eigenvalues of random normal matrices: ellipse case}, J. Math. Phys. \textbf{57} (2016), 023302.
 
 
\bibitem{LD21} A. Legg and P. Dragnev, \emph{Logarithmic equilibrium on the sphere in the presence of multiple point charges}, Constr. Approx. \textbf{54} (2021), 237--257.

\bibitem{MP26b} S. Maibach and E. Peltola, \emph{Universality of the conformal anomaly}, arXiv:2608.23201.


\bibitem{MV16} I. Markina and A. Vasil’ev, \emph{Evolution of smooth shapes and integrable systems}, Comput. Methods Funct. Theory \textbf{16} (2016), 203--229.

\bibitem{MMO26} J. Marzo, L. Molag and J. Ortega-Cerdà, \emph{Universality for fluctuations of counting statistics of random normal matrices}, J. Lond. Math. Soc. (2) \textbf{113} (2026), e70462.

\bibitem{MR25} S. Mukherjee and Rashmita, \emph{On topology and singularities of quadrature domains}, arXiv:2509.21468. 

\bibitem{No26} K. Noda, \emph{Partition functions of two-dimensional Coulomb gases with circular root- and jump-type singularities}, SIGMA Symmetry Integrability Geom. Methods Appl. \textbf{22} (2026), 106, 32 pp.

\bibitem{No26a} K. Noda, \emph{Asymptotics for partition functions of random normal matrix models with singularities}, arXiv:2609.25307. 

\bibitem{NIST} F. W. J. Olver, D. W. Lozier, R. F. Boisvert and C. W. Clark (eds.), \emph{NIST Handbook of Mathematical Functions}, Cambridge University Press, Cambridge, 2010.

\bibitem{Rou25} N. Rougerie, \emph{Free-energy variations for determinantal 2D plasmas with holes}, arXiv:2510.01745.

\bibitem{RV07} B. Rider and B. Vir\'ag, \emph{The noise in the circular law and the Gaussian free field}, Int. Math. Res. Not. \textbf{2007} (2007), Art. ID rnm006, 33 pp.

\bibitem{ST97} E. B. Saff and V. Totik, \emph{Logarithmic Potentials with External Fields}, Grundlehren der Mathematischen Wissenschaften, vol. 316, Springer-Verlag, Berlin, 1997.

\bibitem{Sa91} M. Sakai, \emph{Regularity of a boundary having a Schwarz function}, Acta Math. \textbf{166} (1991), 263--297.

\bibitem{Sa93} M. Sakai, \emph{Regularity of free boundaries in two dimensions}, Ann. Sc. Norm. Super. Pisa Cl. Sci. (4) \textbf{20} (1993), no. 3, 323--339. 

\bibitem{SS15} E. Sandier and S. Serfaty, \emph{2D Coulomb gases and the renormalized energy}, Ann. Probab. \textbf{43} (2015), 2026--2083.
 
\bibitem{SS25} A. Serebryakov and N. Simm, \emph{Schur function expansion in non-Hermitian ensembles and averages of characteristic polynomials}, Ann. Henri Poincaré \textbf{26} (2025), 1927--1974.

\bibitem{Se23} S. Serfaty, \emph{Gaussian fluctuations and free energy expansion for Coulomb gases at any temperature}, Ann. Inst. Henri Poincaré Probab. Stat. \textbf{59} (2023), 1074--1142.

\bibitem{Se26} S. Serfaty, \emph{Lectures on Coulomb and Riesz Gases}, Amer. Math. Soc. Colloq. Publ. \textbf{70}, American Mathematical Society, Providence, RI, 2026.

\bibitem{SS18} S. Serfaty and J. Serra, \emph{Quantitative stability of the free boundary in the obstacle problem}, Anal. PDE \textbf{11} (2018), 1803--1839.

\bibitem{SF26} B.-J. Shen and P. J. Forrester, \emph{Large $N$ expansions of the partition function for Coulomb systems on the surface of a cylinder}, arXiv:2609.12487. 

\bibitem{SY25} S. Shen and J. Yu, \emph{Geometric Zabrodin-Wiegmann conjecture for integer quantum Hall states}, Comm. Math. Phys. \textbf{406} (2025), 298.

\bibitem{SW24} J. Sung and Y. Wang, \emph{Quasiconformal deformation of the chordal Loewner driving function and first variation of the Loewner energy}, Math. Ann. \textbf{390} (2024), 4789--4812. 

\bibitem{TT03} L. A. Takhtajan and L.-P. Teo, \emph{Liouville action and Weil-Petersson metric on deformation spaces, global Kleinian reciprocity and holography}, Comm. Math. Phys. \textbf{239} (2003), 183--240.

\bibitem{TT06} L. A. Takhtajan and L.-P. Teo, \emph{Weil-Petersson metric on the universal Teichmüller space}, Mem. Amer. Math. Soc. \textbf{183} (2006), no. 861, viii+119 pp.

\bibitem{TF99} G. Téllez and P. J. Forrester, \emph{Exact finite-size study of the 2D OCP at $\Gamma=4$ and $\Gamma= 6$}, J. Stat. Phys. \textbf{97} (1999), 489--521.

\bibitem{Wa19b} Y. Wang, \emph{Equivalent descriptions of the Loewner energy}, Invent. Math. \textbf{218} (2019), 573--621.

\bibitem{Wa19c} Y. Wang, \emph{On the Loewner energy of simple planar curves}, Ph.D. Thesis, ETH Zurich, 2019.

\bibitem{WW19} C. Webb and M. D. Wong, \emph{On the moments of the characteristic polynomial of a Ginibre random matrix}, Proc. Lond. Math. Soc. \textbf{118} (2019), 1017--1056.

\bibitem{WZ00} P. Wiegmann and A. Zabrodin, \emph{Conformal maps and integrable hierarchies}, Comm. Math. Phys. \textbf{213} (2000), 523--538.

\bibitem{WZ06} P. Wiegmann and A. Zabrodin, \emph{Large $N$ expansion for normal and complex matrix ensembles}, in \emph{Frontiers in Number Theory, Physics, and Geometry I}, Springer, Berlin, 2006, 213--229.


\bibitem{WZ22} P. Wiegmann and A. Zabrodin, \emph{Dyson gas on a curved contour}, J. Phys. A \textbf{55} (2022), 165202.

\bibitem{ZW06} A. Zabrodin and P. Wiegmann, \emph{Large-$N$ expansion for the 2D Dyson gas}, J. Phys. A \textbf{39} (2006), 8933--8963.
 

\end{thebibliography}
\end{document}